\documentclass[11pt,a4paper]{article}
\pdfoutput=1
\usepackage{jcappub}
\usepackage{rotating}
\usepackage{array}
\usepackage{amsmath}
\usepackage[normalem]{ulem}
\usepackage{cancel}
\usepackage{slashed}
\usepackage{booktabs}
\usepackage[pdftex,table]{xcolor}
\usepackage{units}
\usepackage{xspace}
\usepackage{subcaption}
\usepackage{graphicx}
\usepackage{algorithm}
\usepackage{algpseudocode}
\usepackage{rotating}
\usepackage{adjustbox}
\usepackage{tabularx}
\usepackage{bm}
\usepackage{rotating}
\usepackage{caption}
\usepackage{multirow}
\usepackage{hyperref}

\usepackage{tikz}
\usetikzlibrary{positioning,calc,fit,arrows.meta,backgrounds}
\newif\ifcodemarks \codemarkstrue
\newif\ifcodetags  \codetagstrue
\newcommand{\fcImplName}{in \texttt{ucmhcalc}}
\newcommand{\fcPartName}{partial}
\newcommand{\fcNoneName}{not implemented}
\ifdefined\paperversion \codetagsfalse
  \renewcommand{\fcImplName}{computed in this work}
  \renewcommand{\fcPartName}{partly}
  \renewcommand{\fcNoneName}{not used here}\fi
\definecolor{fcImpl}{HTML}{0072B2}
\definecolor{fcWarnC}{HTML}{E69F00}
\colorlet{fcImplFill}{fcImpl!9}
\colorlet{fcCodeCol}{fcImpl!75!black}
\colorlet{fcMute}{black!58}
\colorlet{fcLane}{black!4}

\newcommand{\fcWarn}[1]{{\color{fcWarnC}\textbf{!}}\,#1}
\newcommand{\fcCode}[1]{\ifcodetags\\[1.5pt]{\ttfamily\fontsize{5.5}{6.5}\selectfont\color{fcCodeCol}#1}\fi}
\newcommand{\fcTtl}[1]{{\footnotesize\bfseries #1}\\[1.5pt]}

\definecolor{fcRec}{HTML}{009E73}

\arxivnumber{IPPP/26/99}

\title{Ultracompact minihalo abundances and their implications for primordial black hole formation}

\author[1]{Djuna Croon,}
\author[2]{Sergio Sevillano Mu\~noz,}
\author[3,4]{and Torsten Bringmann}

\affiliation[1]{Institute for Particle Physics Phenomenology, Department of Physics, Durham University,
Durham DH1 3LE, U.K.}
\affiliation[2]{Center for Particle Cosmology, Department of Physics and Astronomy,
University of Pennsylvania, Philadelphia, Pennsylvania 19104, USA}
\affiliation[3]{Department of Physics, University of Oslo, Box 1048, N-0316 Oslo, Norway}
\affiliation[4]{School of Physical and Chemical Sciences, University of Canterbury,\\ Private Bag 4800, Christchurch 8140, New Zealand}

\emailAdd{djuna.l.croon@durham.ac.uk}
\emailAdd{sergiosm@sas.upenn.edu}
\emailAdd{torsten.bringmann@fys.uio.no}

\abstract{ Ultracompact minihalos (UCMHs) and primordial black holes (PBHs) probe the same primordial density fluctuations, but form from overdensities of vastly different amplitudes. A cosmologically relevant PBH abundance therefore generically implies a large population of UCMHs, strongly constrained by observations on scales $k\lesssim 10^6\,{\rm Mpc}^{-1}$, unless PBHs constitute all of dark matter. We critically review commonly used prescriptions to compute the final abundances of these objects -- single-scale, Press-Schechter, peaks theory,  excursion sets -- and show that they disagree substantially, with a larger ambiguity in UCMH than in PBH formation because the former is both delayed and more scale-dependent. We point out a misconception in the literature in how the collapse criterion should be applied for extended primordial power spectra, and present an improved prescription for converting initial mass functions to final object abundances that can be matched to observational constraints. Taking into account these improvements, which we respectively refer to as collapse scale smoothing and first-collapse constraint evaluation, we demonstrate that much of the aforementioned ambiguity disappears. We quantify in detail how the remaining prescription dependence of the abundance propagates into very robust constraints on small-scale enhancements of the primordial power spectrum. An important conclusion of our analysis is that it is very difficult to accommodate scenarios with PBH mass distributions that contain a non-vanishing abundance of PBHs with masses $m_{\rm PBH}\gtrsim0.1\,M_\odot$. We demonstrate that this conclusion holds for a wide range of spectral shapes of the primordial power spectrum as well as deviations from Gaussianity. Along with our analysis, we release the code \texttt{ucmhcalc} for a model-flexible primordial power spectrum to constraint mapping. }


\begin{document}

\maketitle

\flushbottom

\section{Introduction}
\label{sec:intro}

Ultracompact minihalos (UCMHs) are dense dark matter (DM) halos seeded by enhanced primordial density perturbations on small scales~\cite{Ricotti:2009bs,Scott:2009tu,Bringmann:2011ut,Berezinsky:2013fxa}. Perturbations with a DM overdensity of order $10^{-3}$ at horizon entry during radiation domination, typically corresponding to a curvature power spectrum $\mathcal{P}_\mathcal{R}\sim10^{-6}$ on the relevant scales, can continue growing and collapse at high redshift, well before standard hierarchical structure formation~\cite{Ricotti:2009bs,Bringmann:2011ut}. Their early collapse makes UCMHs much denser than ordinary DM halos, with profiles $\rho\propto r^{-9/4}$ for isolated secondary infall~\cite{Fillmore:1984wk,Bertschinger:1985pd} and closer to $\rho\propto r^{-3/2}$ in simulations when also considering later collapse times~\cite{Delos:2017thv,Gosenca:2017ybi,Delos:2018ueo}. Moreover, their mass is related to the DM contained within the horizon when the perturbation re-entered, establishing a direct connection between the UCMH population and the primordial power spectrum on small scales~\cite{Bringmann:2011ut,Emami:2017fiy,Delos:2018ueo,Bringmann:2025cht,Croon:2026uqm}. An order-unity density contrast at horizon entry (typically $\delta\gtrsim0.4$ depending on the gauge) can lead to direct collapse into a primordial black hole (PBH)~\cite{Zeldovich:1967lct,Hawking:1971ei,Carr:1974nx,Carr:1975qj,Musco:2008hv,Escriva:2019phb}. This typically requires $\mathcal{P}_\mathcal{R}\sim10^{-2}$ on the relevant scales, about seven orders of magnitude above the amplitude measured on CMB scales. PBHs behave as cold, collisionless matter after formation and have been extensively studied both as a DM candidate and as a probe of primordial fluctuations~\cite{Carr:2020gox,Carr:2020xqk,Green:2020jor,Escriva:2022duf,Josan:2009qn,Kalaja:2019uju,Gow:2020bzo}. As UCMHs arise from much smaller perturbations, they are more abundantly produced and generically more sensitive probes of primordial fluctuations. Despite this potential, the connection between a general primordial power spectrum, the resulting UCMH population, and present observational constraints has received comparatively less systematic treatment.

Both compact object populations thus also probe the primordial power spectrum on scales below those accessible to CMB anisotropy and large-scale structure measurements. On these scales, $k\gtrsim1\,{\rm Mpc}^{-1}$, competing constraints on $\mathcal{P}_\mathcal{R}$ come from CMB spectral distortions~\cite{Fixsen:1996nj,Chluba:2012we} and from the scalar-induced gravitational waves that accompany large curvature perturbations~\cite{Ananda:2006af,Baumann:2007zm,Saito:2008jc,Domenech:2021ztg}; the latter have received renewed attention since pulsar timing arrays found evidence for a nanohertz gravitational-wave background~\cite{NANOGrav:2023gor,NANOGrav:2023hvm}. The UCMH constraints in particular are orders of magnitude more stringent than these existing bounds~\cite{Bringmann:2025cht}, and apply unless the PBHs make up essentially all of DM, or DM is not cold. Inflationary scenarios predicting enhanced power on such small scales include hybrid or multi-field dynamics, or from an inflection point in the potential with a transient ultra-slow-roll phase~\cite{Ivanov:1994pa,Garcia-Bellido:1996mdl,Garcia-Bellido:2017mdw,Germani:2017bcs,Motohashi:2017kbs,Ballesteros:2017fsr} (see Ref.~\cite{Ozsoy:2023ryl} for a review). However, the DM density contrast on small scales is also modified by other scenarios, such as  first-order phase transitions~\cite{Liu:2021svg,Baker:2021nyl,Liu:2022lvz,Kawana:2021tde,Gouttenoire:2023naa,Elor:2023xbz}, post-inflationary axion dynamics leading to miniclusters~\cite{Hogan:1988mp,Kolb:1993zz,Kolb:1994fi}, the inflationary production of vector DM~\cite{Graham:2015rva}, and an early matter-dominated era~\cite{Erickcek:2011us}. All these scenarios can hence potentially be tested by, and require a robust calculation of, constraints from the associated UCMH population.

Constraints on UCMHs have traditionally relied on DM annihilation in their dense cores~\cite{Scott:2009tu,Josan:2010vn,Bringmann:2011ut,Delos:2018ueo}. These are contingent on the particle nature of DM and sensitive to the inner density profile. A growing set of purely gravitational probes now offers an alternative that relies only on the one established property of DM. These include microlensing~\cite{Ricotti:2009bs,Li:2012qha,Croon:2020wpr,Croon:2020ouk}, including of highly magnified stars near cluster caustics~\cite{Oguri:2017ock,Diego:2017drh,Croon:2025yfj} and of type Ia supernovae~\cite{Croon:2026uqm}; astrometric lensing~\cite{VanTilburg:2018ykj,Mondino:2020rkn}; pulsar timing~\cite{Clark:2015sha,Dror:2019twh}; the dynamics of wide binaries~\cite{Ramirez:2022mys,Qiu:2024muo,Olea-Romacho:2026pgn} and of stars in ultrafaint dwarf galaxies~\cite{Graham:2024hah}; gravitational-wave observations~\cite{Croon:2022tmr}; and the imprint of accretion onto these objects on the CMB~\cite{Bai:2020jfm,Croon:2024rmw} (see Refs.~\cite{Croon:2024jhd,Sevi2024EDObounds} for a compilation). Such bounds depend only mildly on the inner profile~\cite{Bringmann:2025cht}, and several of them will improve substantially in the coming years, for example with the time-domain survey of the Vera C.~Rubin Observatory and the giant arc observations of JWST.

Translating a bound on the abundance of either population into a bound on $\mathcal{P}_\mathcal{R}$ requires predicting the abundance of collapsed objects from the statistics of the linear density field. For PBHs, the uncertainties in this step have been studied extensively. The collapse threshold depends on the perturbation profile and must be defined consistently with the smoothing window~\cite{Musco:2008hv,Escriva:2019phb,Ando:2018qdb,Young:2019osy,Tokeshi:2020tjq}; the abundance differs between Press-Schechter and peaks-theory estimates and depends on the non-linear relation between curvature and density perturbations~\cite{Young:2014ana,Germani:2019zez,DeLuca:2019qsy,Kalaja:2019uju,Gow:2020bzo,Wu:2020ilx}; and critical collapse broadens the mass function~\cite{Niemeyer:1997mt,Green:1999xm,Gow:2020cou}. Since PBHs form from extremely rare fluctuations, however, these differences translate into comparatively modest shifts in the power spectrum amplitude at which PBHs become cosmologically relevant~\cite{Gow:2020bzo}.

While UCMHs derive from the same primordial spectrum, the uncertainties in their abundance are of a qualitatively different nature. As UCMHs form from only moderately rare fluctuations, the same overdense region typically satisfies the collapse criterion over a range of nested smoothing scales, and the counting prescription that assigns each collapsing region a unique scale (the cloud-in-cloud problem) becomes a leading-order effect rather than a correction. Moreover, UCMH formation is delayed from horizon entry until well after equality. The collapse condition can be imposed at horizon entry, as a scale-dependent barrier, or on the field evolved to the collapse redshift. As we explain and demonstrate, the two are equivalent only for sufficiently narrow spectra. Lastly, the collapse redshift that defines the population is itself a choice, which shifts the abundance exponentially through the tail of the density distribution. Previous UCMH bounds on the power spectrum have relied on a single-scale estimate~\cite{Bringmann:2011ut,Bringmann:2025cht,Croon:2026uqm} or on peaks theory~\cite{Delos:2018ueo,Gouttenoire:2025wxc}, and a systematic comparison of these choices and of the resulting UCMH mass functions has so far been lacking.

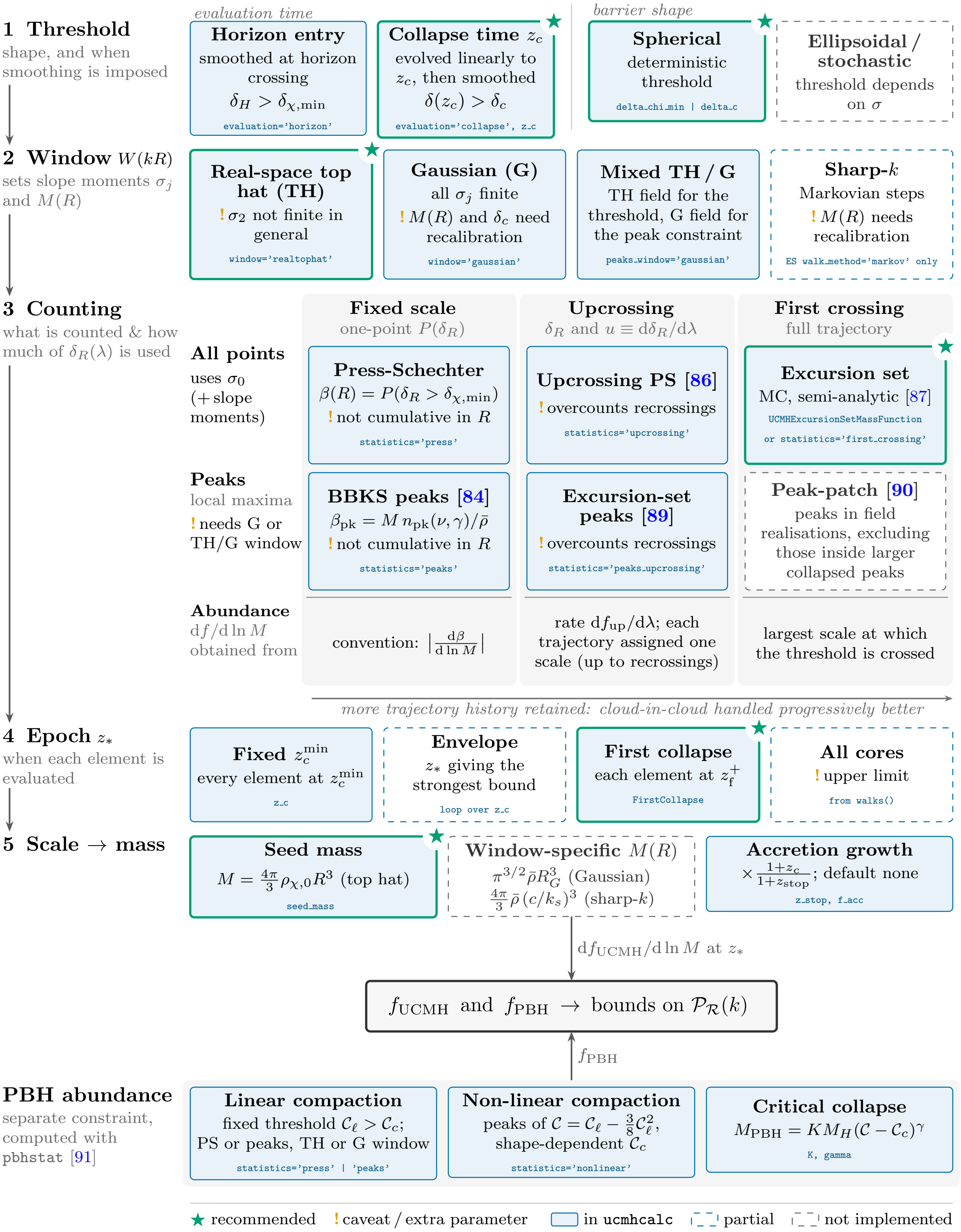
\begin{figure}[t]
\vspace*{-1.5cm}
\hspace*{-0.5cm}\begin{tikzpicture}[
    font=\scriptsize,
    every node/.style={inner sep=0pt, outer sep=0pt},
    opt/.style={rounded corners=2pt, align=flush center, inner sep=3pt,
                line width=0.5pt},
    impl/.style={opt, draw=fcImpl, fill=fcImplFill},
    part/.style={opt, draw=fcImpl, dashed, fill=white},
    noim/.style={opt, draw=fcMute, dashed, fill=white, text=black!80},
    rec/.style={draw=fcRec, line width=1.1pt,
                label={[recmark]north east:$\bigstar$}},
    recmark/.style={anchor=center, circle, fill=white, inner sep=0.6pt,
                    text=fcRec, font=\footnotesize},
    stage/.style={anchor=north west, align=flush left, text width=3.0cm},
    rowh/.style={anchor=north west, align=flush left},
    hdr/.style={align=flush center, inner sep=0pt},
    grp/.style={inner sep=1.5pt, font=\scriptsize\itshape, text=fcMute},
    foot/.style={opt, draw=none, fill=none},
    flow/.style={-{Stealth[length=5pt]}, line width=0.8pt, black!65},
    xarrow/.style={-{Stealth[length=4pt]}, line width=0.7pt},
    w/.style={/utils/exec={\pgfmathsetlengthmacro\boxw{#1cm-6pt}}, text width=\boxw},
]
\ifcodemarks\else
  \tikzset{impl/.style={opt, draw=black!70, fill=white},
           part/.style={opt, draw=black!70, fill=white},
           noim/.style={opt, draw=black!70, fill=white}}
\fi

\def\xL{3.2}
\def\xR{16.2}
\def\gap{0.25}

\node[stage] (s1) at (0,0)
  {{\small\bfseries 1\enspace Threshold}\\[1pt]
   {\color{fcMute}shape, and when smoothing is imposed}};

\node[grp, anchor=south west] at (\xL,0) {evaluation time};

\node[impl, w=3.0, minimum height=1.7cm, anchor=north west] (A1) at (\xL,0)
  {\fcTtl{Horizon entry}
   smoothed at horizon crossing\\[2pt]
   {\footnotesize $\delta_H>\delta_{\chi,\min}$}
   \fcCode{evaluation='horizon'}};
\node[impl, rec, w=3.0, minimum height=1.7cm, anchor=north west] (A2) at ($(A1.north east)+(0.2,0)$)
  {\fcTtl{Collapse time $z_c$}
   evolved linearly to $z_c$, then smoothed\\[2pt]
   {\footnotesize $\delta(z_c)>\delta_c$}
   \fcCode{evaluation='collapse', z\_c}};

\node[impl, rec, w=3.0, minimum height=1.7cm, anchor=north west] (A3) at ($(A2.north east)+(0.6,0)$)
  {\fcTtl{Spherical}
   deterministic threshold
   \fcCode{delta\_chi\_min | delta\_c}};
\node[noim, w=3.0, minimum height=1.7cm, anchor=north west] (A4) at ($(A3.north east)+(0.2,0)$)
  {\fcTtl{Ellipsoidal\,/\\stochastic}
   threshold depends \mbox{on $\sigma$}};

\node[grp, anchor=south west] at (A3.north west) {barrier shape};
\draw[black!25, line width=0.4pt]
  ($(A2.north east)!0.5!(A3.north west)+(0,0.3)$) -- ($(A2.south east)!0.5!(A3.south west)$);

\coordinate (y2) at ($(0,0 |- A1.south)+(0,-\gap)$);
\node[stage] (s2) at (y2)
  {{\small\bfseries 2\enspace Window} $W(kR)$\\[1pt]
   {\color{fcMute}sets  slope moments  $\sigma_j$ and $M(R)$}};

\node[impl, rec, w=3.1, minimum height=2.2cm, anchor=north west] (B1) at (\xL,0 |- y2)
  {\fcTtl{Real-space top hat (TH)}
   \fcWarn{$\sigma_2$ not finite in general}
   \fcCode{window='realtophat'}};
\node[impl, w=3.1, minimum height=2.2cm, anchor=north west] (B2) at ($(B1.north east)+(0.2,0)$)
  {\fcTtl{Gaussian (G)}
   all $\sigma_j$ finite\\[2pt]
   \fcWarn{$M(R)$ and $\delta_c$ need recalibration}
   \fcCode{window='gaussian'}};
\node[impl, w=3.1, minimum height=2.2cm, anchor=north west] (B3) at ($(B2.north east)+(0.2,0)$)
  {\fcTtl{Mixed TH\,/\,G}
   TH field for the threshold, G field for the peak constraint
   \fcCode{peaks\_window='gaussian'}};
\node[part, w=3.1, minimum height=2.2cm, anchor=north west] (B4) at ($(B3.north east)+(0.2,0)$)
  {\fcTtl{Sharp-$k$}
   Markovian steps\\[2pt]
   \fcWarn{$M(R)$ needs recalibration}
   \fcCode{ES walk\_method='markov' only}};

\coordinate (y3) at ($(0,0 |- B1.south)+(0,-1.5*\gap)$);
\node[stage] (s3) at (y3)
  {{\small\bfseries 3\enspace Counting}\\[1pt]
   {\color{fcMute}what is counted
   \& how much of $\delta_R(\lambda)$ is used}};

\def\rh{1.75}
\pgfmathsetmacro{\cw}{(13-\rh-0.27-0.6-0.12)/3}
\pgfmathsetmacro{\xa}{\xL+\rh+0.27}
\pgfmathsetmacro{\xb}{\xa+\cw+0.3}
\pgfmathsetmacro{\xc}{\xb+\cw+0.3}
\def\ch{2.0cm}
\def\fh{1.3cm}

\node[hdr, w=\cw, anchor=north west] (H1) at (\xa,0 |- y3)
  {{\footnotesize\bfseries Fixed scale}\\ {\color{fcMute}one-point $P(\delta_R)$}};
\node[hdr, w=\cw, anchor=north west] (H2) at (\xb,0 |- y3)
  {{\footnotesize\bfseries Upcrossing}\\
   {\color{fcMute}$\delta_R$ and
   $u\equiv\mathrm{d}\delta_R/\mathrm{d}\lambda$}};
\node[hdr, w=\cw, anchor=north west] (H3) at (\xc,0 |- y3)
  {{\footnotesize\bfseries First crossing}\\ {\color{fcMute}full trajectory}};

\coordinate (r1) at ($(0,0 |- H2.south)+(0,-0.15)$);
\node[rowh, text width=\rh cm] (R1) at (\xL,0 |- r1)
  {{\footnotesize\bfseries All points}\\[2pt]
   uses $\sigma_0$ (+\,slope moments)};
\node[impl, w=\cw, minimum height=\ch, anchor=north west] (D11) at (\xa,0 |- r1)
  {\fcTtl{Press-Schechter}
   $\beta(R)=P(\delta_R>\delta_{\chi,\min})$\\[2pt]
   \fcWarn{not cumulative in $R$}
   \fcCode{statistics='press'}};
\node[impl, w=\cw, minimum height=\ch, anchor=north west] (D12) at (\xb,0 |- r1)
  {\fcTtl{Upcrossing PS \cite{Musso:2012qk}}\vspace{2pt}
   \fcWarn{overcounts recrossings}
   \fcCode{statistics='upcrossing'}};
\node[impl, rec, w=\cw, minimum height=\ch, anchor=north west] (D13) at (\xc,0 |- r1)
  {\fcTtl{Excursion set}
   MC, semi-analytic \cite{Musso:2013pha}\vspace{2pt}
   \fcCode{UCMHExcursionSetMassFunction\\ or statistics='first\_crossing'}};

\coordinate (r2) at ($(0,0 |- D11.south)+(0,-0.15)$);
\node[rowh, text width=\rh cm] (R2) at (\xL,0 |- r2)
  {{\footnotesize\bfseries Peaks}\\ {\color{fcMute}local maxima}\\[2pt]
   \fcWarn{needs G or \mbox{TH/G window}}};
\node[impl, w=\cw, minimum height=\ch, anchor=north west] (D21) at (\xa,0 |- r2)
  {\fcTtl{BBKS peaks \cite{bardeen1986statistics}}
   $\beta_{\rm pk}=M\,n_{\rm pk}(\nu,\gamma)/\bar\rho$\\[2pt]
   \fcWarn{not cumulative in $R$}
   \fcCode{statistics='peaks'}};
\node[impl, w=\cw, minimum height=\ch, anchor=north west] (D22) at (\xb,0 |- r2)
  {\fcTtl{Excursion-set peaks \cite{Paranjape:2012jt}}\vspace{2pt}
   \fcWarn{overcounts recrossings}
   \fcCode{statistics='peaks\_upcrossing'}};
\node[noim, w=\cw, minimum height=\ch, anchor=north west] (D23) at (\xc,0 |- r2)
  {\fcTtl{Peak-patch \cite{bond1996peak}}
   peaks in field realisations, excluding those inside larger collapsed peaks};

\coordinate (r3) at ($(0,0 |- D21.south)+(0,-0.25)$);
\node[rowh, text width=\rh cm] (R3) at (\xL,0 |- r3)
  {{\bfseries Abundance}\\ {\color{fcMute}${\rm d}f/{\rm d}\ln M$ \mbox{obtained from}}};
\node[foot, w=\cw, minimum height=\fh, anchor=north west] (F11) at (\xa,0 |- r3)
  {convention: $\bigl|\tfrac{{\rm d}\beta}{{\rm d}\ln M}\bigr|$};
\node[foot, w=\cw, minimum height=\fh, anchor=north west] (F12) at (\xb,0 |- r3)
  {rate ${\rm d}f_{\rm up}/{\rm d}\lambda$; each trajectory assigned one scale (up to recrossings)};
\node[foot, w=\cw, minimum height=\fh, anchor=north west] (F13) at (\xc,0 |- r3)
  {largest scale at which the threshold is crossed};

\node[fit=(H1)(H2)(H3)(F11)(F12)(F13), inner sep=0] (grid) {};
\begin{pgfonlayer}{background}
  \foreach \x in {\xa, \xb, \xc}
    \fill[fcLane, rounded corners=3pt]
      ($(\x,0 |- grid.north)+(-0.12,0.12)$) rectangle ($(\x+\cw,0 |- grid.south)+(0.12,-0.08)$);
\end{pgfonlayer}
\coordinate (d1) at ($(0,0 |- D21.south)!0.5!(0,0 |- F11.north)$);
\foreach \x in {\xa, \xb, \xc}
  \draw[black!45, line width=0.5pt] ($(\x,0 |- d1)+(-0.04,0)$) -- ($(\x+\cw,0 |- d1)+(0.04,0)$);

\coordinate (r5) at ($(0,0 |- F11.south)+(0,-0.3)$);
\draw[xarrow, black!55] ($(\xa,0 |- r5)+(0.05,0)$) -- ($(\xR,0 |- r5)$)
  node[midway, below=2pt, font=\scriptsize\itshape, text=fcMute]
  {more trajectory history retained: cloud-in-cloud handled progressively better};

\coordinate (y4) at ($(0,0 |- r5)+(0,-2*\gap)$);
\node[stage] (s4) at (y4)
  {{\small\bfseries 4\enspace Epoch} $z_\ast$\\[1pt]
   {\color{fcMute}when each element is evaluated}};

\node[impl, w=3.1, minimum height=1.6cm, anchor=north west] (G1) at (\xL,0 |- y4)
  {\fcTtl{Fixed $z_c^{\rm min}$}
   every element at $z_c^{\rm min}$
   \fcCode{z\_c}};
\node[part, w=3.1, minimum height=1.6cm, anchor=north west] (G2) at ($(G1.north east)+(0.2,0)$)
  {\fcTtl{Envelope}
   $z_\ast$ giving the strongest bound
   \fcCode{loop over z\_c}};
\node[impl, rec, w=3.1, minimum height=1.6cm, anchor=north west] (G3) at ($(G2.north east)+(0.2,0)$)
  {\fcTtl{First collapse}
   each element at $z_{\rm f}^+$
   \fcCode{FirstCollapse}};
\node[part, w=3.1, minimum height=1.6cm, anchor=north west] (G4) at ($(G3.north east)+(0.2,0)$)
  {\fcTtl{All cores}
   \fcWarn{upper limit}
   \fcCode{from walks()}};

\coordinate (y5) at ($(0,0 |- G1.south)+(0,-\gap)$);
\node[stage] (s5) at (y5)
  {{\small\bfseries 5\enspace Scale $\to$ mass}};

\node[impl, rec, w=4.2, minimum height=1.15cm, anchor=north west] (E1) at (\xL,0 |- y5)
  {\fcTtl{Seed mass}\vspace{3pt}
   $M=\tfrac{4\pi}{3}\rho_{\chi,0}R^3$ (top hat)\vspace{1pt}
   \fcCode{seed\_mass} \vspace{1pt}};
\node[noim, w=4.2, minimum height=1.15cm, anchor=north west] (E2) at ($(E1.north east)+(0.2,0)$)
  {\fcTtl{Window-specific $M(R)$}
   $\pi^{3/2}\bar\rho R_G^3$ (Gaussian)\\ $\tfrac{4\pi}{3}\bar\rho\,(c/k_s)^3$ (sharp-$k$)};
\node[impl, w=4.2, minimum height=1.15cm, anchor=north west] (E3) at ($(E2.north east)+(0.2,0)$)
  {\fcTtl{Accretion growth}
   $\times
   \frac{1+z_c}{1+z_{\rm stop}}$; default none\vspace{1pt}
   \fcCode{z\_stop, f\_acc}};

\node[opt, draw=black!80, line width=1.1pt, fill=black!3, w=7, anchor=north]
  (OUT) at ($(E2.south)+(0,-1.1)$)
  {\small
  \mbox{ }\\[0.5ex]
  $f_{\rm UCMH}$\enspace and\enspace $f_{\rm PBH}$\enspace$\to$\enspace bounds on $\mathcal{P}_\mathcal{R}(k)$
  \vspace*{1ex}
  };
\draw[flow] (E2.south) -- (OUT.north)
node[midway, right=3pt, font=\scriptsize] {${\rm d}f_{\rm UCMH}/{\rm d}\ln M$ at $z_\ast$};

\coordinate (yP) at ($(0,0 |- OUT.south)+(0,-0.95)$);
\node[stage] (sP) at (yP)
  {{\small\bfseries PBH abundance}\\[1pt]
   {\color{fcMute}separate constraint, computed with \texttt{pbhstat}~\cite{Cole:2025tel}}};

\node[impl, w=4.2, minimum height=1.45cm, anchor=north west] (P1) at (\xL,0 |- yP)
  {\fcTtl{Linear compaction}
   fixed threshold $\mathcal{C}_\ell>\mathcal{C}_c$;\\ PS or peaks, TH or G window
   \fcCode{statistics='press' | 'peaks'}};
\node[impl, w=4.2, minimum height=1.45cm, anchor=north west] (P2) at ($(P1.north east)+(0.2,0)$)
  {\fcTtl{Non-linear compaction}
   peaks of $\mathcal{C}=\mathcal{C}_\ell-\tfrac38\mathcal{C}_\ell^2$,\\ shape-dependent $\mathcal{C}_c$
   \fcCode{statistics='nonlinear'}};
\node[impl, w=4.2, minimum height=1.45cm, anchor=north west] (P3) at ($(P2.north east)+(0.2,0)$)
  {\fcTtl{Critical collapse}
   $M_{\rm PBH}=K M_H(\mathcal{C}-\mathcal{C}_c)^{\gamma}$
   \fcCode{K, gamma}};

\node[fit=(P1)(P2)(P3), inner sep=0] (pbh) {};
\begin{pgfonlayer}{background}
  \fill[fcLane, rounded corners=3pt]
    ($(pbh.north west)+(-0.12,0.12)$) rectangle ($(pbh.south east)+(0.12,-0.12)$);
\end{pgfonlayer}
\draw[flow] ($(P2.north)+(0,0.12)$) -- (OUT.south)
  node[midway, right=3pt, font=\scriptsize] {$f_{\rm PBH}$};

\foreach \a/\b in {s1/s2, s2/s3, s3/s4, s4/s5}
  \draw[flow] ($(\a.south west)+(0.12,-0.08)$) -- ($(\b.north west)+(0.12,0.08)$);

\coordinate (yL) at ($(0,0 |- pbh.south)+(0,-0.4)$);
\draw[black!25, line width=0.4pt] (\xL,0 |- yL) -- (\xR,0 |- yL);
\pgfmathsetlengthmacro\legw{(\xR-\xL)*1cm}
\node[anchor=north west, font=\scriptsize, inner sep=0pt] (LEG) at ($(\xL,0 |- yL)+(0,-0.15)$)
  {\hbox to \legw{{\color{fcRec}$\bigstar$}~recommended\quad
   \fcWarn{caveat\,/\,extra parameter}\hspace{1em plus 1fill}
   \ifcodemarks
   \tikz[baseline=-0.6ex]\draw[draw=fcImpl, fill=fcImplFill, rounded corners=1pt, line width=0.5pt] (0,-0.1) rectangle (0.45,0.12);~\fcImplName\quad
   \tikz[baseline=-0.6ex]\draw[draw=fcImpl, dashed, rounded corners=1pt, line width=0.5pt] (0,-0.1) rectangle (0.45,0.12);~\fcPartName\quad
   \tikz[baseline=-0.6ex]\draw[draw=fcMute, dashed, rounded corners=1pt, line width=0.5pt] (0,-0.1) rectangle (0.45,0.12);~\fcNoneName\fi}};
 \end{tikzpicture}
\caption{The necessary modeling choices in the UCMH abundance calculation, organized into five steps. PBHs are a separate constraint on the same $\mathcal{P}_\mathcal{R}(k)$. Our recommended choices are marked with~{\color{fcRec}$\bigstar$}. See text for a detailed description of the figure. }
\label{fig:flowchart}
\end{figure}

In this work, we compare the prescriptions used to compute the UCMH abundance from a given primordial spectrum: single-scale estimates, Press-Schechter~\cite{Press:1973iz}, peaks theory~\cite{bardeen1986statistics} and the excursion-set formalism~\cite{Bond:1990iw}, together with the upcrossing~\cite{Musso:2012qk} and first-crossing~\cite{Musso:2013pha} approximations to the latter, and excursion-set peaks~\cite{Paranjape:2012ks,Paranjape:2012jt}. Rather than treating these as equally valid alternatives, we organise the choices that enter the calculation (Fig.~\ref{fig:flowchart}), examine the physical assumptions underlying each, and identify the most physically motivated calculation. Since the spherical collapse of pressureless DM depends only on the mass enclosed by each shell, we argue that the collapse condition should be imposed on the linear density field evolved mode by mode to the collapse redshift and smoothed with a real-space top hat. Collapsing regions should then be counted by their first crossing of the threshold, which assigns each region to the largest scale on which it collapses and counts each mass element only once. For the latter, we use a semi-analytic first-crossing calculation~\cite{Musso:2013pha}, which we validate against Monte Carlo realisations of the excursion set. The most appropriate prescription can nonetheless depend on the shape of the power spectrum: the horizon-entry formulation commonly used in the literature is a good approximation for narrow spectra but not for broad ones, while peak-based counting can overcount overlapping regions for narrow spectra at large amplitudes. We specifically highlight how UCMH formation differs from PBH production. For Gaussian fluctuations, we compare the amplitudes required for each, and we then examine how non-Gaussianity modifies these predictions.

This article is organised as follows. In Sec.~\ref{sec:beta} we perform an in-depth and critical discussion of how to calculate the abundance of gravitationally collapsed objects, at a level that assumes some familiarity with the existing prescriptions mentioned in the previous paragraph. We treat in turn the UCMH collapse criterion and its relation to PBH formation (Sec.~\ref{subsec:collapse_thresholds}), the smoothing window (Sec.~\ref{subsec:smoothing}), and the counting prescription (Sec.~\ref{subsec:massfunc}), and argue for a novel, preferred procedure to infer realistic present-day UCMH abundances (Sec.~\ref{subsec:first_collapse}). In Sec.~\ref{sec:constraints} we compare the abundances in the different schemes and translate them to constraints on the primordial power spectrum. We discuss the implications for the PBH fraction in Sec.~\ref{sec:nG}, with particular emphasis on potential non-Gaussianitiy in the power spectrum, and conclude in Sec.~\ref{sec:conc}. App.~\ref{app:collapse} provides a more in-depth overview of collapse frameworks existing in the literature, and in App.~\ref{app:first_collapse} complements the discussion of Sec.~\ref{subsec:first_collapse} with technical details about the first-collapse prescription we introduce here. Along with this paper, we release the Python code \texttt{\href{https://github.com/DjunaCroon/ucmhcalc}{ucmhcalc}}, described in App.~\ref{app:code}. \texttt{ucmhcalc} computes UCMH mass functions for arbitrary input spectra with all of the prescriptions discussed here, and interfaces with \texttt{pbhstat}~\cite{Cole:2025tel} for the corresponding PBH abundance and with \texttt{EDObounds}~\cite{Croon:2024jhd,Sevi2024EDObounds} for the observational constraints.

\section{Predicting the abundance of gravitationally collapsed objects}
\label{sec:beta}
We are interested in enhanced density fluctuations at small cosmological scales, and in calculating the resulting abundance $f$ of gravitationally collapsed objects  as a function of their mass $M$. Starting from the primordial curvature power spectrum,  $\mathcal P_{\mathcal R}(k)$, the common structure of the calculation is
\begin{equation}
  \mathcal P_{\mathcal R}(k)
  \;\longrightarrow\;
  \sigma_{i}^2(R,z)
  \;\longrightarrow\;
  \beta(R)
  \;\longrightarrow\;
  f(M)\,,
  \label{eq:pipeline}
\end{equation}
where $\sigma_{0}^2(R,z)$ is the variance of the density field at redshift $z$ and smoothed on some co-moving scale $R$, $i>0$ are the higher spectral moments, and  $\beta$ is the fraction of regions (in space) satisfying the collapse criterion. We always state abundances in terms of the observed CDM abundance, i.e.~$f_{\rm UCMH}\equiv \Omega_{\rm UCMH}/\Omega_{\rm CDM}$ and $f_{\rm PBH}\equiv \Omega_{\rm PBH}/\Omega_{\rm CDM}$. The prescriptions for the calculations of $f(M)$ that exist in the literature differ in all of these steps: how the smoothing related to the collapse condition is formulated, how the collapse condition itself is imposed, and how the smoothing scale $R$ is associated with the abundance of physical objects. In Appendix \ref{app:collapse}, we briefly review some of the main strategies that have been followed  in the past: Press-Schechter (based on the one-point probability distribution), peaks theory (counting spatial maxima of the smoothed field), the excursion set formalism (assigning scales through first crossings of a collapse barrier) and  simulation-based approaches. We do not consider Sheth--Tormen~\cite{Sheth:1999mn} or Tinker mass-function fits~\cite{Tinker:2008ff}, since these are calibrated  for the ordinary late-time halo population and therefore are not suitable for addressing the scale-assignment problem for PBHs or  exceptionally early-forming UCMHs.

Throughout this work, we assume some familiarity with the various prescriptions for computing halo abundances. While we refer to Appendix~\ref{app:collapse}. for most technical details, let us briefly establish some basic notation and fiducial choices that  we will adopt in the following. For convenience, we also collect symbols that will be important for  the discussion in Tab.~\ref{tab:symbols}. We typically assume a Gaussian and statistically homogeneous distribution for  the primordial curvature perturbations $\mathcal R(\mathbf k)$, with the dimensionless power spectrum defined by\footnote{We use the Fourier transform convention $\mathcal R (x) = \int d^{3}k/(2\pi)^{3} e^{i k x} \mathcal R (k) $ such that $\langle\mathcal R^2(\mathbf x)\rangle=\int d\ln k\,\mathcal P_{\mathcal R}(k)$. Note that Ref.~\cite{Bringmann:2011ut} instead uses the symmetric convention, for which the leading $(2\pi)^3$ is absent in Eq.~\eqref{eq:powerspectrumdef}. }
\begin{equation}
  \langle \mathcal R(\mathbf k)\mathcal R(\mathbf k')\rangle
  \equiv
  (2\pi)^3 \delta^{(3)}(\mathbf k+\mathbf k')
  \frac{2\pi^2}{k^3}
  \mathcal P_{\mathcal R}(k)\,.
  \label{eq:powerspectrumdef}
\end{equation}
In section~\ref{sec:nG}, we will return to the assumption of Gaussianity, and comment on its impact. The curvature perturbations can be related to the linear density contrast $\delta_X$,
\begin{equation}
  \delta_X(\mathbf{k},z)
  \equiv
  \mathcal{K}_X(k,z)\mathcal R(\mathbf{k}),
  \qquad
  \mathcal P_{\delta_X}(k,z)
  =
  \mathcal{K}_X^2(k,z)\mathcal P_{\mathcal R}(k),
  \label{eq:density_transfer}
\end{equation}
where $X=r$ denotes the radiation density relevant for PBH formation, $X=\chi$ the cold-dark matter density relevant for UCMH formation,  and $\mathcal{K}_X(k,z)$ is a (gauge-dependent) density transfer kernel. The spectral moments of the density field smoothed on a comoving scale $R$ are thus given by\footnote{For $j=0$ this is the mass variance, $\sigma^2_{X,0}=\langle\delta_{X,R}^2\rangle$, the variance of the density contrast smoothed on the scale $R$; see App.~\ref{app:collapse} for details about the smoothing in terms of a window function.}
\begin{equation}
  \sigma_{X,j}^2(R,z)
  \equiv
  \int d\ln k\,
  k^{2j}
  W^2(kR)\,
  \mathcal{K}_X^2(k,z)\,
  \mathcal P_{\mathcal R}(k),
  \qquad j=0,1,2.
  \label{eq:spectral_moments_general}
\end{equation}
Common choices for the smoothing window function $W(kR)$ are a Gaussian or real-space top hat, and we will explicitly get back to the physical significance and impact of these choices in section~\ref{subsec:smoothing}. Furthermore, we often characterise the perturbation associated with a smoothing scale $R$ at its horizon-entry time $z_R$, defined by $a(z_R)H(z_R)=R^{-1}\equiv k_R$; we denote the corresponding quantities with a subscript $H$, e.g.~$\sigma_{X,H,j}^2(R)\equiv \sigma_{X,j}^2(R,z_R)$.

\begin{table}[t]
\centering
\small
\renewcommand{\arraystretch}{1.3}
\begin{tabularx}{\textwidth}{@{}l X l@{}}
\toprule
Symbol & Meaning & Defined in \\
\midrule
$f_{\rm UCMH}$, $f_{\rm PBH}$
  & Fraction of  DM density in UCMHs collapsed by $z_c^{\rm min}$, and in PBHs; ${\rm d}f/{\rm d}\ln M$ is this fraction per logarithmic mass interval
  & Sec.~\ref{sec:beta} (intro) \\
$z_c$, $z_c^{\rm min}$
  & A region collapses by $z_c$, and we consider all $z_c>z_c^{\rm min}$ when deriving constraints
  (fiducially $z_c^{\rm min}=200$)
  & Sec.~\ref{sec:beta} (intro) \\
$M_H$
  & Horizon mass when $R$ enters the horizon; sets PBH mass scale
  & \eqref{eq:pbh_mass_mapping} \\
  $M_{\rm seed}$
  & Seed mass to set UCMH mass
  & \eqref{eq:lagrangian_mass}\\
$T_\chi$
  & Radiation-era CDM transfer function;
  & \eqref{eq:radiation_era_transfer_functions} \\
  $\mathcal K_\chi,K_\chi$
  & Transfer kernels, relating curvature perturbations $\mathcal{R}$ to
  CDM overdensity ($\mathcal{K}$) or smoothed  CDM overdensity (${K}$)
  & \eqref{eq:radiation_density_transfer}, \eqref{eq:kernel_general}\\
$\delta_{\rm th}$: $\delta_c$, $\delta_{\chi,\min}(R,z_c)$
  & Minimal overdensity for collapse: $\delta_c\simeq1.686$ at collapse time;  $\delta_{\chi,\min}(R,z_c)$ at horizon entry of
  mode $k_R$ \mbox{(growing to $\delta_c$ by $z_c$)}
  & \eqref{eq:1.68}, \eqref{eq:dmin} \\
$\delta_R$, $\sigma_0(R)$
  & Smoothed CDM density contrast tested for collapse, and its rms: $\delta_\chi(R,z_c)$, $\sigma_c(R,z_c)$ if all modes are evolved to $z_c$ before smoothing;
  $\delta_H(R)$, $\sigma_H(R)$ if evaluated at time of horizon entry
  & \eqref{eq:sigmac}, \eqref{eq:sigmaR} \\
$\sigma_j$
& Higher (for $j>0$) spectral moments of smoothened or unsmoothened density field
& \eqref{eq:spectral_moments_general}, \eqref{eq:horizon_spectral_moments}\\
$\beta_{\rm UCMH}(R,z_c)$, $\nu$
  & One-point (Press-Schechter) probability that $\delta_R\geq\delta_{\rm th}$ at fixed $R$; $\beta_{\rm UCMH}=\tfrac12\operatorname{erfc}(\nu/\sqrt2)$ for Gaussian $\delta_R$, with peak height $\nu\equiv\delta_{\rm th}/\sigma_0$
  & \eqref{eq:beta_definition} \\
$\lambda$, $u$
  & Smoothing-scale coordinate $\lambda\equiv-\ln R$ along an excursion-set trajectory $\delta_R(\lambda)$, and its slope $u\equiv{\rm d}\delta_R/{\rm d}\lambda$
  & \eqref{eq:upcrossing_lambda} \\
$\gamma$, $R_*$
  & Peak parameters: $\gamma\equiv\sigma_1^2/(\sigma_0\sigma_2)$ correlates peak height with curvature ($\gamma\to1$ for a narrow spectrum); $R_*\equiv\sqrt3\,\sigma_1/\sigma_2$ sets the number density of peaks, $\propto R_*^{-3}$
  & \eqref{eq:bbks_definitions_prescriptions} \\
\bottomrule
\end{tabularx}
\caption{Recurring symbols used in the discussion of the main text, along with where they are defined or discussed in more detail. }
\label{tab:symbols}
\end{table}

The central challenge for the calculation flow \eqref{eq:pipeline} is that the primordial power spectrum describes a continuous linear density field, whereas the desired prediction concerns a population of distinct nonlinear objects. The same overdense region may satisfy a collapse criterion over several neighbouring scales. Consequently, the probability of exceeding a certain threshold at fixed scale $R$ cannot, by itself, be uniquely translated to an abundance or a differential mass function. An additional prescription is required to identify independent collapsing regions, to assign each region a characteristic scale, and to relate that scale and perturbation amplitude to the final object mass. As we will demonstrate in the following, these choices are particularly consequential when comparing PBHs and UCMHs. PBH formation is tied to horizon entry, but critical collapse introduces an amplitude-dependent mass. UCMH formation is delayed, so the perturbation amplitude primarily determines when collapse occurs, while subsequent accretion and evolution further modify the relation between the initial scale and the observed mass.

Figure~\ref{fig:flowchart} summarises the main choices that enter the calculation of the abundance, organised into five steps. First, one must specify \emph{when} the collapse criterion is evaluated: at horizon entry of a given scale $R$ or at a later collapse redshift. One must also define the shape of the barrier determining the collapse threshold, including the criterion for UCMH  formation and the exclusion of regions that instead form PBHs. We expand on this first set of choices in the following subsection (Sec.~\ref{subsec:collapse_thresholds}). Second, a smoothing window must be chosen to relate the primordial power spectrum to the variance and higher spectral moments of the density field. Care must be taken here, in particular in calculations which use the higher moments of the power spectrum; we discuss this in Sec.~\ref{subsec:smoothing}. Next, one needs a counting prescription that identifies collapsing regions and assigns them a characteristic scale. These range from fixed-scale approaches, such as Press-Schechter and peaks theory, to methods that account for the evolution of the smoothed density contrast with smoothing scale, such as upcrossing and excursion-set approaches. These approaches are discussed in Sec.~\ref{subsec:massfunc}, with key details reviewed in appendix~\ref{app:collapse}. In step four, an evaluation epoch should be chosen which is most appropriate for the phenomenological probe considered. This is discussed in Sec.~\ref{subsec:first_collapse}, with more technical detail in appendix~\ref{app:first_collapse}. In step five, finally, the assigned scale must be mapped to a physical mass, accounting where appropriate for subsequent accretion and growth.

The choices that one needs to make in calculating the UCMH abundance are not entirely independent: for example, the smoothing window determines which spectral moments are well-defined and influences the applicability of different counting prescriptions. In the following subsections, we therefore carefully examine the physical assumptions underlying each step, assess their impact on the predicted abundance by means of examples, and motivate the most physically accurate prescriptions.

For our comparisons throughout this paper we take as our fiducial primordial spectrum a log-normal peak in the curvature power spectrum,
\begin{equation}
  \mathcal{P}_\mathcal{R}(k) = A \exp\!\left[-\frac{\ln^2(k/k_\star)}{2\sigma_{\ln}^2}\right],
  \label{eq:lognormal_ps}
\end{equation}
with peak amplitude $A$ at scale $k_\star$, and we scan over both these parameters. For definiteness, we will use a width\footnote{This value is motivated by another common choice that has been used in the past for single-scale computations (see, e.g., Refs.~\cite{Josan:2010vn,Bringmann:2011ut,Clark:2015tha,Sato-Polito:2019hws,Bringmann:2025cht}), namely a locally flat spectrum with $\mathcal{P}_\mathcal{R}=A$ for $k_\star/3 \le k \le 3k_\star$ and zero otherwise. The numerical value in Eq.~\eqref{eq:fiducialsigmaln} is chosen such that Eq.~\eqref{eq:lognormal_ps} carries the same integrated power as that spectrum, at equal amplitude $A$. We note that the (unphysically) sharp edges of the locally flat spectrum make $\sigma^2(R)$ and the derived mass functions oscillate as a function of scale. }
\begin{equation}
  \sigma_{\ln} = \frac{2\ln 3}{\sqrt{2\pi}} \simeq 0.877
  \label{eq:fiducialsigmaln}
\end{equation}
when we refer to our fiducial {\it log-normal} power spectrum. As a second point of comparison, we will also consider the case of a {\it sharp peak}, for which we choose
\begin{equation}
  \sigma_{\ln} = 0.05\,.
  \label{eq:fiducialsigmapeak}
\end{equation}

Our calculation treats each UCMH as an isolated overdensity that collapses in an otherwise smooth DM background. This assumption fixes the threshold $\delta_{\chi,\min}(R,z_c)$ and underlies the radial-infall picture of the resulting profile~\cite{Bringmann:2011ut}, but it cannot be extended to arbitrarily late collapse. In our calculations, we therefore do not take into account any potential collapse beyond a fiducial minimum redshift $z_c^{\rm min}$. This is a conservative choice as later collapse will occur, in general, but the assumptions underlying our treatments become  increasingly less reliable for later collapse, and gravitational signatures become increasingly less relevant. In particular, lowering $z_c^{\rm min}$ reduces the required overdensity. Collapsing regions thus become less exceptional relative to their surroundings, their neighbours collapse too, and haloes grow by mergers rather than by isolated infall. For spectra enhanced enough to produce rare haloes at $z\simeq 1000$, simulations find the Universe densely populated with haloes by $z\simeq 100$~\cite{Delos:2017thv}. Even without an enhancement, the first DM haloes collapse at $z\sim 60$ and merge hierarchically thereafter~\cite{Diemand:2005vz,Ishiyama:2014uoa,Angulo:2016qof}.\footnote{We note that the collapse redshift in $\Lambda$CDM depends logarithmically on the assumed minimal protohalo  mass, which is dictated by the underlying DM microphysics. For standard weakly interacting massive particles, e.g., the expected range is roughly $(10^{-11}-10^{-3})\,M_\odot$~\cite{Profumo:2006bv, Bringmann:2009vf},  but the cutoff can be as large as  $10^9\, M_\odot$ in the presence of light mediators~\cite{vandenAarssen:2012vpm}. In {\it simulations}, the value of this  cutoff has for historical reasons (see, e.g., Refs.~\cite{Green:2005fa,Loeb:2005pm, Bertschinger:2006nq}) almost  exclusively been set to Earth's mass, $M\sim10^{-6}\,M_\odot$,  as a fiducial value. } Later-forming objects are also more diffuse, $\rho\propto(1+z_c)^3$, which limits their gravitational signatures and makes them more prone to being disrupted during the subsequent stages of nonlinear structure formation. Different works in the literature handle this differently: Ref.~\cite{Bringmann:2011ut} required collapse by $z_c^{\rm min}=1000$ and stopped accretion at $z\sim 10$, when hierarchical structure formation makes accretion from the smooth background inefficient; Ref.~\cite{Bringmann:2025cht} required $z_c^{\rm min}=1200$ to avoid changes in the inner profile and tidal disruption at later times, and for the CMB constraints to be relevant; Ref.~\cite{Delos:2018ueo} instead included later-forming minihaloes, with the shallower profiles found in simulations; and Ref.~\cite{Croon:2026uqm} adopted $z_c^{\rm min}=200$. We follow the latter and take $z_c^{\rm min}=200$ as our fiducial value, which is still well before the onset of standard hierarchical structure formation.

Bounds on UCMHs depend on their mass, size, and density profile. As will be justified in detail below, for a comoving scale $R=k_R^{-1}$ entering the horizon during radiation domination, we associate the UCMH mass with the cold-dark matter mass contained within the horizon at that time,
\begin{equation}
M_{\rm UCMH}\simeq\frac{4\pi}{3}\left[\rho_\chi H^{-3}\right]_{aH=1/R}=\frac{H_0^2\Omega_\chi}{2G}R^3\,.
\label{eq:Mucmh_observational}
\end{equation}
We thus conservatively neglect any subsequent increase in the UCMH mass due to accretion, since the large post-equality growth originally proposed for these objects has not been consistently reproduced in numerical simulations~\cite{Delos:2017thv}. For the density profile we adopt
\begin{equation}\label{eq:rho alpha}
\rho_{\rm UCMH}(r)\propto r^{-\alpha}\,.
\end{equation}
Self-similar spherical infall predicts $\alpha=9/4$~\cite{Fillmore:1984wk,Bertschinger:1985pd,Vogelsberger:2009bn,Ludlow:2010sy}, while numerical simulations generally favour somewhat shallower profiles, including values around $\alpha=3/2$~\cite{Diemand:2005vz,Angulo:2016qof,Ishiyama:2014uoa,Delos:2017thv,Gosenca:2017ybi,Delos:2018ueo}. We therefore take $\alpha=3/2$ as our reference profile. In contrast to those resting on the assumption of DM annihilation, gravitational constraints on the power spectrum are not very sensitive to the value for $\alpha$~\cite{Bringmann:2025cht}. Following Ref.~\cite{Bringmann:2025cht} (based on Refs.~\cite{Ricotti:2007au,Bringmann:2011ut}), we use
\begin{equation}
R_{\rm UCMH}^{(90)}\simeq17.9(1+z_c)^{-1}\left(\frac{M_{\rm UCMH}}{M_\odot}\right)^{1/3}{\rm pc}
\label{eq:R90_ucmh}
\end{equation}
for the radius enclosing $90\%$ of the mass, such that  the profile can be written as
\begin{equation}
\rho_{\rm UCMH}(r)=\rho_{90}\left(\frac{r}{R_{\rm UCMH}^{(90)}}\right)^{-3/2}\,,\qquad \rho_{90}\simeq1.4\times10^{-5}(1+z_c)^3\,M_\odot\,{\rm pc}^{-3}\,.
\label{eq:rho90_ucmh}
\end{equation}

\subsection{UCMH collapse}
\label{subsec:collapse_thresholds}

\subsubsection{Threshold condition: imposed at horizon-entry or collapse redshift}
\label{subsec:thresholdcondition}

A UCMH-forming perturbation must be sufficiently overdense at horizon entry to collapse much later, at a specified redshift $z_c$ after equality. Quantitatively, its linearly extrapolated density contrast must reach the spherical-collapse value
\begin{equation}
    \delta_c = \frac{3(12\pi)^{2/3}}{20} \simeq 1.686
    \label{eq:1.68}
\end{equation}
by $z_c$. Since the linear evolution of each Fourier mode between horizon entry and $z_c$ is deterministic, this condition can be transported exactly to horizon entry: $\delta_{\chi,\min}(k,z_c)$ in \eqref{eq:dmin} is by construction the horizon-entry amplitude of a mode $k$ that grows to $\delta_c$ by $z_c$. For a single mode, imposing the collapse condition at horizon entry or at $z_c$ is therefore equivalent. Once scales are mixed, however, the two formulations differ. The spherical-collapse criterion applies to the density contrast $\delta_R$ of a real-space region of radius $R$, which superposes modes that entered the horizon at different times. Since linear subhorizon CDM perturbations grow only logarithmically during radiation domination, and independently of scale after equality, modes that entered earlier have grown by more between horizon entry and $z_c$. The growth factor therefore cannot be taken outside the smoothing integral.

In the formulation most frequently adopted in the literature however,  as e.g.~in Ref.~\cite{Bringmann:2011ut}, each smoothing scale $R$ is evaluated at its own horizon-entry time $t_R$, with all modes in the smoothing integral taken at that common time, so that $\delta_H(R)$ refers to a different time for each $R$, and the collapse condition becomes a scale-dependent barrier,
\begin{equation}
  \delta_{H}
  >
  \delta_{\chi,\min}(R,z_c)\,,
  \label{eq:ucmh_threshold}
\end{equation}
evaluated at the characteristic wavenumber $k_R=1/R$, i.e. $\delta_{\chi,\min}(R,z_c)\equiv\delta_{\chi,\min}(k_R,z_c)$. All modes in the window are thus assigned the growth of $k_R$. The variance entering this conventional horizon-entry prescription is hence evaluated at the common time $t_R$ at which the smoothing scale $R$ enters the horizon,
\begin{equation}
    \sigma_H^2(R)
    =
    \int d\ln k\,
    W^2(kR)\,
    {\cal K}_{\chi,H}^2(k;R)\,
    {\cal P}_{\cal R}(k)\,,
    \label{eq:sigmaR}
\end{equation}
where the horizon-entry density-transfer kernel is given in App.~\ref{app:collapse}. The corresponding horizon-entry threshold is obtained by requiring the characteristic mode $k_R$ to evolve from $t_R$ to the spherical-collapse threshold $\delta_c$ at $z_c$, and hence satisfies
\begin{equation}
    \delta_{\chi,\min}(R,z_c)
    =
    \delta_c\,
    \frac{{\cal K}_{\chi,H}(k_R;R)}
         {{\cal K}_\chi(k_R,z_c)}\,.
\label{eq:dmin_ratio}
\end{equation}
The typically adopted transfer kernel at the common collapse epoch can therefore be expressed as
\begin{equation}
    {\cal K}_{\chi}(k_R,z_c)
    =
    \frac{\delta_c}
         {\delta_{\chi,\min}(R,z_c)}
    {\cal K}_{\chi,H}(k_R;R)
    =
    \frac{\delta_c}
         {\delta_{\chi,\min}(R,z_c)}
    \frac{1}{3}
    T_\chi\left(\frac{1}{\sqrt{3}}\right),
    \label{eq:Mc_from_dmin}
\end{equation}
where we used the explicit expression for ${{\cal K}_{\chi,H}(k_R;R)}$ from Eq.~\eqref{eq:horizon_density_kernel} in the last step.

A physically more adequate approach is to instead evolve each Fourier mode to the common epoch $z_c$ \emph{before smoothing}. Evaluating the field at $z_c$ gives the collapse-time variance
\begin{equation}
    \sigma_c^2(R,z_c)
    =
    \int d\ln k\,
    W^2(kR)\,
    {\cal K}_\chi^2(k,z_c)\,
    {\cal P}_{\cal R}(k) \,,
    \label{eq:sigmac}
\end{equation}
where ${\cal K}_\chi(k,z)$ is the linear transfer from the primordial curvature perturbation to the CDM density contrast. The density field is then smoothed at this common epoch, after which the usual spherical-collapse condition is applied:
\begin{equation}
    \delta_\chi(R,z_c) > \delta_c \,.
    \label{eq:ucmh_threshold_zc}
\end{equation}

For Gaussian fluctuations, the probability of exceeding a collapse threshold depends only on the dimensionless peak height $\nu\equiv\delta_{\rm th}/\sigma$, where $\delta_{\rm th}$ is the threshold and $\sigma$ the standard deviation. The two prescriptions thus only give the same collapse probability at a given $R$ if
\begin{equation}
    \frac{\delta_{\chi,\min}(R,z_c)}{\sigma_H(R)}
    \stackrel{?}{=}
    \frac{\delta_c}{\sigma_c(R,z_c)} \,.
    \label{eq:horizon_zc_equivalence}
\end{equation}
Defining the growth factor of a Fourier mode between $t_R$ and $z_c$ as
\begin{equation}
\label{def:growthG}
    G(k;t_R,z_c)
    \equiv
    \frac{{\cal K}_{\chi}(k,z_c)}
         {{\cal K}_{\chi,H}(k;R)} \,,
\end{equation}
the equivalence condition \eqref{eq:horizon_zc_equivalence} can alternatively be expressed as
\begin{equation}
    \sigma_c(R,z_c)
    \stackrel{?}{=}
    G(k_R;t_R,z_c)\,
    \sigma_H(R)\,.
    \label{eq:horizon_zc_growth_equivalence}
\end{equation}
The conventional horizon-entry treatment is in other words only reliable when the modes contributing appreciably to the smoothed variance evolve by approximately the same amount as the characteristic mode $k_R$, $ G(k;t_R,z_c) \simeq G(k_R;t_R,z_c), $ over the relevant support of the smoothing integral. For a monochromatic spectrum at $k_\star$, this correspondence is exact when $k_\star=k_R=1/R$. For a narrow but finite feature it remains approximate when $k_\star\simeq k_R$ and the transfer-function ratio varies little across the width of the feature. Importantly, however, the smoothing scale that maximises the collapse probability, or equivalently minimises the peak height $\nu\equiv\delta_{\rm th}/\sigma$, need not satisfy $k_\star R=1$. It is determined by the combined scale dependence of the window function, transfer function and, in the horizon-entry treatment, the moving collapse barrier. Thus, even for a sharply peaked primordial spectrum, the scale that dominates the predicted halo abundance needs not be the scale for which the horizon-entry prescription is formally equivalent to thresholding at $z_c$.

In the following, we will show results both based on the smoothing being done at the horizon scale (which has been the conventional choice in the literature) and based on smoothing at the collapse scale (which is the physically more appropriate choice in general). As described in Appendix~\ref{app:code}, collapse scale smoothing is the default choice in the code release.

\subsubsection{Differences with PBH formation and implications}
\label{sec:collapsediffs}
PBHs and UCMHs form through different processes, in different eras. As a result, not only quantitatively but also qualitatively distinct collapse criteria need to be imposed. The PBH threshold $\delta_{\rm PBH}$ determines whether a perturbation collapses almost promptly at horizon entry, during radiation domination. Its numerical value depends on the density variable, window function, and perturbation profile, as well as the choice of gauge.

Numerical simulations show that the formation threshold is most robustly expressed in terms of what is known as the compaction function~\cite{Shibata:1999zs,Harada:2013epa,Musco:2018rwt,Escriva:2019phb}, and that the resulting masses follow a critical scaling behaviour~\cite{Niemeyer:1997mt,Musco:2012au}. A PBH forms, if at all, within roughly a Hubble time of horizon re-entry: gravity competes with radiation pressure, and a radiation overdensity that does not collapse by then is dispersed by pressure gradients and never forms a black hole. The PBH threshold therefore separates two distinct end states. Near it, the evolution approaches a self-similar critical solution with a single unstable mode~\cite{Choptuik:1992jv,Evans:1994pj,Koike:1995jm}. The distance of the initial perturbation from this solution sets the BH mass~\cite{Niemeyer:1997mt,Musco:2008hv},
\begin{equation}
    M_{\rm PBH}=K\,M_H\left({\cal C}_m-{\cal C}_{m,\rm crit}\right)^{\gamma_{\rm PBH}}
    \qquad\Longrightarrow\qquad
    M_{\rm PBH}\to0 \quad\text{as}\quad {\cal C}_m\to{\cal C}_{m,\rm crit}^{+},
    \label{eq:critical_collapse}
\end{equation}
where ${\cal C}_{m}$ is the compaction function at its maximum, ${\cal C}_{m,\rm crit}$ the critical value for collapse, $K$ a non-universal coefficient and $\gamma_{\rm PBH}\simeq0.36$ for a radiation fluid. See App.~\ref{app:critcollapse} for further details, where we also review the statistics of the compaction function.

UCMHs on the other hand form on scales far inside the horizon, with $\mathcal C \ll 1$ even at collapse, and of pressureless CDM. The UCMH criterion $\delta_\chi(R,z_c)>\delta_c$, the spherical-collapse criterion applied to a shell of radius $R$, is the analogue of the compaction test. This is reasonable because for pressureless CDM (before shell-crossing) during matter domination, the evolution of a spherical shell depends only on the mass enclosed within it, whereas for PBHs pressure gradients make the collapse threshold sensitive to the full perturbation profile. As discussed in section~\ref{subsec:smoothing}, this is also directly related to the choice of window function.

A region satisfying the condition \eqref{eq:ucmh_threshold_zc} is identified with a UCMH seed whose mass is the DM mass it encloses (as well as additional contributions from baryonic accretion). For a top-hat window of comoving Lagrangian radius $R$, this means
\begin{equation}
    M_{\rm seed}(R) = \frac{4\pi}{3}\,\bar\rho_{\chi,0}R^3 .
    \label{eq:lagrangian_mass}
\end{equation}
At fixed $R$, this seed mass does not depend on the amplitude of the perturbation: since the mass interior to each shell of a pressureless region is conserved until shell crossing, the amplitude can only set \emph{when} the region collapses.\footnote{\label{foot:lagrangian} This is exactly why we associated $R$ with the {\it Lagrangian radius} here, the standard convention in Press-Schechter, excursion-set and peak-theory treatments of halo formation~\cite{Press:1973iz,Bond:1990iw}. Each CDM element is labelled by its comoving position at early times, when the density is still uniform to high accuracy, and the Lagrangian sphere of radius $R$ consists of the elements whose labels lie within $R$ of the centre. Because it always contains the same matter, its mass is fixed by the background density. The comoving radius this matter actually occupies (the Eulerian radius), on the other hand, shrinks as the region collapses, to $R/(1+\bar\delta)^{1/3}$ with $\bar\delta$ the mean overdensity inside it, or $\simeq0.18\,R$ at virialisation ($\bar\delta\simeq178$) \cite{Mo:1995cs}. At linear order the two radii coincide, because the displacement of each element is itself first order in $\delta$. The smoothed linear field $\delta_R$ can therefore be computed with a comoving window of radius $R$ and interpreted in Lagrangian terms. The mass within a fixed Eulerian comoving radius would instead be $(4\pi/3)\bar\rho_{\chi,0}R^3(1+\bar\delta)$, which grows as matter falls in. } After equality the growth of sub-horizon CDM perturbations is scale independent, $\delta_\chi(R,z)=\delta_\chi(R,z_c)\,D(z)/D(z_c)$, with $D$ the linear growing mode, $D\propto(t/a)^2\propto a$ in the matter-dominated limit (see appendix~\ref{app:collapse} for the more general expression we employ in our transfer functions). Well after equality every sub-horizon mode grows by the same factor, ${\cal K}_\chi(k,z)/{\cal K}_\chi(k,z_c)=D(z)/D(z_c)$, so this growth commutes with smoothing.\footnote{Here $\delta_\chi(R,z)$ is the linearly evolved field, so it obeys this scaling by construction, also after modes with $k\gg1/R$ inside the window have become nonlinear. The assumption, standard in hierarchical, excursion-set treatments~\cite{Bond:1990iw}, is that this linear field still determines whether the region collapses: the nonlinear modes only rearrange the mass within $R$ without changing it, and the shell at $R$ responds only to the enclosed mass. This is exact for a spherical shell as long as no shells cross $R$, and approximate once tidal fields and non-spherical substructure matter. } The region therefore collapses at the redshift $z_{\rm coll}$ for which $D(z_{\rm coll}) /D(z_c)={\delta_c}/{\delta_\chi(R,z_c)}$, i.e.
\begin{equation}
    1+z_{\rm coll}\simeq(1+z_c)\,\frac{\delta_\chi(R,z_c)}{\delta_c}
    \label{eq:ucmh_collapse_redshift}
\end{equation}
if collapse occurs well after matter-radiation equality. The collapse redshift is thus a smooth, monotonic function of the amplitude, and nothing special happens at the threshold: as $\delta_\chi(R,z_c)\to\delta_c^{+}$, $z_{\rm coll}\to z_c^{+}$, while the mass of the region remains $M_{\rm seed}(R)$. A region falling just short of the threshold collapses slightly later, unless it is first disrupted or absorbed into a larger collapsing region. In contrast to the PBH case, the threshold is therefore a deadline that defines the population rather than a dynamical boundary.

Around a density peak the inner shells have the highest mean overdensity and collapse first, so the mass in Eq.~\eqref{eq:lagrangian_mass} that is assigned to an object at $z_c$ is that of the shells that have collapsed by then. Near threshold this produces a scaling worth making explicit. For a field with a density maximum of height $\delta_{\rm pk}$ that is smooth on the scales of interest, the mean linear overdensity within a top-hat of comoving Lagrangian radius $R$ is~\cite{Delos:2022yhn}
\begin{equation}
  \delta_\chi(R,z_c)\simeq\delta_{\rm pk}
  \left[1-\frac{1}{10}\left(\frac{R}{R_{\rm pk}}\right)^{2}\right],
  \qquad
  R_{\rm pk}\equiv\left|\frac{\delta_\chi}{\nabla^2\delta_\chi}\right|^{1/2}\,.
  \label{eq:peak_profile}
\end{equation}
This holds while the collapsed region is small compared with $R_{\rm pk}$. We thus obtain
\begin{equation}
  M_{\rm seed}(z)\simeq\frac{4\pi}{3}\,\bar\rho_{\chi,0}R_{\rm pk}^3
  \left[10\left(1-\frac{D(z_0)}{D(z)}\right)\right]^{3/2},
  \qquad
  D(z_0)=\frac{\delta_c}{\delta_{\rm pk}}\,D(z_c),
  \label{eq:ucmh_mass_growth}
\end{equation}
where $z_0$ is the redshift at which the centre starts to collapse, and we used $\delta_\chi(R,z)=\delta_\chi(R,z_c)\,D(z)/D(z_c)$. One dynamical time after the central collapse, $D(z)\simeq1.17\,D(z_0)$, Eq.~\eqref{eq:ucmh_mass_growth} gives $M_{\rm seed}\simeq7.3\,\bar\rho_{\chi,0}R_{\rm pk}^3$, the prompt-cusp mass of Ref.~\cite{Delos:2022yhn}. At the reference redshift, $D(z_0)/D(z_c)=\delta_c/\delta_{\rm pk}$, so the seed mass vanishes at threshold as
\begin{equation}
  M_{\rm seed}(z_c)\propto\left(\delta_{\rm pk}-\delta_c\right)^{3/2}.
  \label{eq:ucmh_near_threshold}
\end{equation}
We note that this only holds for isolated objects, and is thus no longer valid below a redshift at which they can no longer be considered isolated. As explained above, the fiducial lowest collapse redshift that we consider in this work is $z_c^{\rm min}=200$. The UCMH near-threshold scaling, Eq.~\eqref{eq:ucmh_near_threshold}, has the same form as the PBH scaling of Eq.~\eqref{eq:critical_collapse}, but differs from it in origin and in meaning. Its exponent is geometric rather than dynamical: it follows from the quadratic profile of Eq.~\eqref{eq:peak_profile} and from $M\propto R^3$, not from an unstable mode of the dynamics. A different window function would only change the coefficient in Eq.~\eqref{eq:peak_profile}, not the exponent, while a profile that is not smooth at its centre, $\delta_\chi(R)\simeq\delta_{\rm pk}-cR^{\alpha}$, would give $M_{\rm seed}(z_c)\propto(\delta_{\rm pk}-\delta_c)^{3/\alpha}$.\footnote{\label{foot:peak_low_m_scaling} The low-mass tail of the mass function then scales as ${\rm d}f/{\rm d}\ln M\propto M^{\alpha/3}$ for point counting and $M^{1+\alpha/3}$ for peak counting, which weights each object by its mass. Since $\alpha=2$ whenever the spectral moment $\sigma_2$ is finite, the condition for peaks to be defined, the $M^{5/3}$ tail is generic for peak-based counting. }

\begin{figure}[t]
\begin{center}
\includegraphics[width=.85\textwidth]{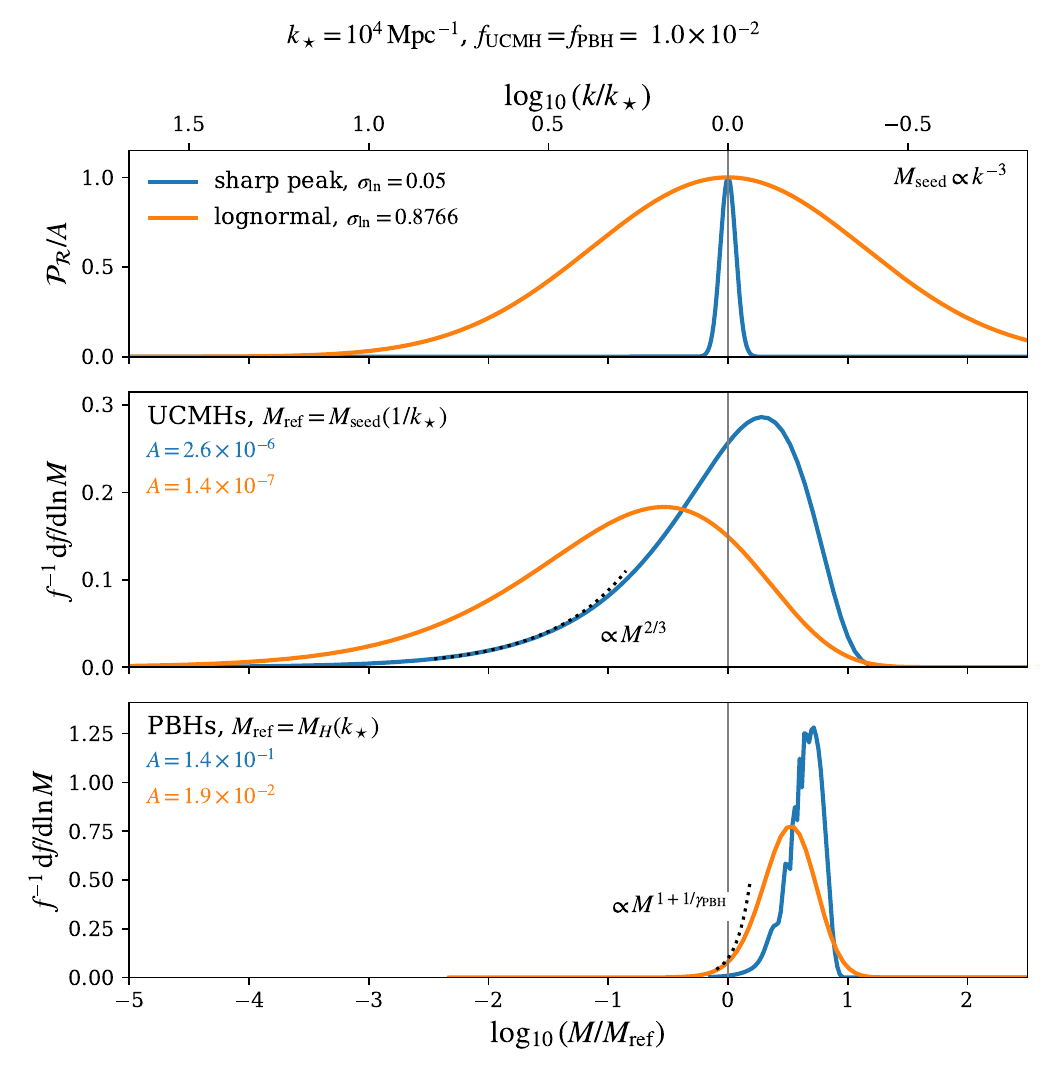}
\caption{In the top panel we show a sharply peaked and a broader power spectrum, cf.~Eqs.~(\ref{eq:lognormal_ps} -- \ref{eq:fiducialsigmapeak}), at fixed integrated abundance. The remaining panels show the resulting differences in the mass functions for UCMHs (middle panel) and PBHs (bottom panel), respectively. Note that the reference masses are very different in these two panels, with $M_{\rm seed}(1/k_\star)=0.14\,M_\odot$ for UCMHs and $M_H(1/k_\star)=3.0\times10^5\,M_\odot$ for PBHs. The UCMH abundance is calculated with \texttt{ucmhcalc} (this work) through its recommended ``first-crossing'' counting at the collapse redshift, and the PBH abundance is calculated with \texttt{pbhstat}~\cite{Cole:2025tel} and its compaction-function calculation \cite{Germani:2019zez}. }
\label{fig:compPBH}
\end{center}
\end{figure}

Equation~\eqref{eq:ucmh_near_threshold} also sets the low-mass tail of the mass function for a narrow spectrum. In Press-Schechter-type counting, every point with $\nabla^2\delta_\chi<0$ behaves like a maximum. The volume fraction  within ${\rm d}\delta$ of the threshold is $p(\delta_c)\,{\rm d}\delta$, with $p(\delta)$ the probability to encounter an overdensity, so ${\rm d}f/{\rm d}\ln M\propto\delta-\delta_c\propto M^{2/3}$. For a truncated spectrum this is the known small-scale limit of top-hat filtering, which overpredicts the abundance of low-mass haloes compared to warm DM simulations~\cite{Schneider:2013ria}. However, we stress that the low-mass tail is a property of the snapshot at $z_c$ rather than of a population of permanently small objects. For UCMHs, the small mass is not in principle permanent, as it is for PBHs. The outer shells have not failed to collapse (and disperse through radiation pressure) but instead can collapse later, and Eq.~\eqref{eq:ucmh_mass_growth} shows that $\delta_{\rm pk}-\delta_c$ simply measures how long before $z_c$ the centre collapsed. If the population is selected at $z_c$ but its mass is evaluated at a later redshift $z$, Eq.~\eqref{eq:ucmh_mass_growth} bounds every selected peak from below by $\tfrac{4\pi}{3}\bar\rho_{\chi,0}R_{\rm pk}^3[10(1-D(z_c)/D(z))]^{3/2}$, which one dynamical time after $z_c$ is approximately the prompt-cusp mass \cite{Delos:2022yhn}. A near-threshold UCMH is thus young rather than small, whereas a near- critical PBH remains small, because the matter it does not capture is dispersed by pressure.

To demonstrate the difference explicitly, Figure~\ref{fig:compPBH} compares the shapes of the two mass functions at equal integrated abundance, for the fiducial narrow and broad spectra introduced in Eqs.~(\ref{eq:lognormal_ps}--\ref{eq:fiducialsigmapeak}), peaked at the same $k_\star$. Note that the amplitudes, $A$, of these distributions have to be very  different in order to produce the same abundance of UCMHs and PBHs, respectively. For the narrow spectrum, the UCMH distribution peaks close to $M_{\rm seed}(1/k_\star)$, is cut off sharply at high masses, and has the expected long $M^{2/3}$ tail towards low masses. The PBH distribution is much narrower and falls off more quickly towards low masses: Eq.~\eqref{eq:critical_collapse} gives ${\rm d}f_{\rm PBH}/{\rm d}\ln M\propto M^{1+1/\gamma_{\rm PBH}}$. Broadening the spectrum moves the UCMH distribution to lower masses. The PBH abundance depends exponentially on the variance of the compaction function at horizon entry, which is largest for scales near $k_\star$ even for a broad spectrum, so PBHs form from a narrow range of scales, with masses set by critical collapse. The variance of the collapse-evaluated density contrast, in contrast, keeps growing towards smaller $R$ as long as the spectrum has power there, so UCMHs form across the whole spectrum, preferentially on its small-scale side.

\subsubsection{PBH/UCMH competition}
\label{sec:pbh_ucmh}
In calculations where PBHs and UCMHs are considered simultaneously, the same perturbation should not be counted once as a PBH and again as a UCMH: a region that collapses into a PBH at horizon entry is no longer available to form a UCMH by $z_c$. It is easy to see, however, that this correction is negligible unless PBHs are overproduced.

A PBH forms when a horizon patch of mass $M_H$ collapses during radiation domination, and a fraction $ \left. \rho_{\rm PBH} / \rho_{\rm tot} \right|_{\rm formation}$ of the energy density at that time ends up in PBHs with $M_{\rm PBH}\simeq M_H$ (with corrections due to critical collapse, cf.~Eq.~\eqref{eq:critical_collapse}). Because this mass thereafter redshifts like matter, its relative contribution grows in proportion to $a_{\rm eq}/a_H\simeq(M_{\rm eq}/M_H)^{1/2}$ until matter--radiation equality. Up to an order-unity factor, then~\cite{Carr:1975qj}
\begin{equation}
  f_{\rm PBH}\equiv\frac{\Omega_{\rm PBH}}{\Omega_{\rm CDM}}
  \simeq\frac{\Omega_m}{\Omega_{\rm CDM}}\,\left. \frac{\rho_{\rm PBH}}{ \rho_{\rm tot}} \right|_{\rm formation}
  \left(\frac{M_{\rm eq}}{M_H}\right)^{1/2},
  \label{eq:fpbh_beta}
\end{equation}
where $M_{\rm eq}\simeq2.8\times10^{17}\,M_\odot$ is the horizon mass at equality. Numerically, since $M_{\rm PBH}\simeq M_H$, the fraction of horizon patches undergoing PBH collapse is hence of order
\begin{equation}
  \left. \frac{\rho_{\rm PBH}}{ \rho_{\rm tot}} \right|_{\rm formation}
  \approx2\times10^{-5}f_{\rm PBH}\left(\frac{M_H}{10^{8}\,M_\odot}\right)^{1/2}\,.
  \label{eq:beta_fpbh1}
\end{equation}
Assuming that the CDM initially occupies these regions in approximately the same proportion, excluding them from the UCMH calculation therefore removes the above fraction of the initially available CDM.

This fraction can only be non-negligible if there is a significant PBH abundance, $f_{\rm PBH}\gtrsim\mathcal{O}(0.1)$. The power-spectrum amplitude at which this is reached, however, lies several orders of magnitude above the amplitudes at which UCMHs would make up essentially all of the (remaining) DM. For the fiducial log-normal spectrum of Eq.~\eqref{eq:lognormal_ps} with $k_\star=10^4$--$10^6\,{\rm Mpc}^{-1}$, for instance, $f_{\rm PBH}=0.5$ requires $A\simeq0.016$--$0.020$, at which we find $f_{\rm UCMH}\geq 0.49$ with first-crossing statistics in both evaluation schemes (for $z_c=z_c^{\rm min}=200$).\footnote{The particle DM available to form UCMHs is  $(1-f_{\rm PBH})\,\Omega_{\rm CDM}$. Since $f_{\rm PBH}$ grows exponentially with $A$, the factor $(1-f_{\rm PBH})$ departs  appreciably from unity only in a narrow band of amplitudes just below $f_{\rm PBH}=1$. Nevertheless, we explicitly take this effect into account in our numerical calculations. } The PBH-forming regions, on the other hand, contain only a fraction $\left. \rho_{\rm PBH} / \rho_{\rm tot} \right|_{\rm formation}\simeq10^{-8}$--$10^{-6}$ of the particle DM: PBHs reach $f_{\rm PBH}=0.5$ because they form out of the radiation and their abundance relative to the DM then grows $\propto a$ until matter-radiation equality. Moreover, a PBH-forming region nested within a larger region that crosses $\delta_{\chi,\min}$ need not prevent the latter from collapsing, but simply ends up at its centre. Excluding  PBH-forming regions would hence change $f_{\rm UCMH}$ by a relative amount $\lesssim\left. \rho_{\rm PBH} / \rho_{\rm tot} \right|_{\rm formation}$. We  therefore treat PBH overproduction as a separate constraint on $\mathcal{P}_\mathcal{R}(k)$, which we fiducially  evaluate with the non-linear compaction-function statistics of Refs.~\cite{Germani:2019zez,Escriva:2019phb} as  implemented in \texttt{pbhstat}~\cite{Cole:2025tel}.

\subsection{The smoothing window}
\label{subsec:smoothing}
The choice of smoothing window is closely related to the physical collapse criterion. As extensively discussed in the context of PBH formation, different window functions can lead to substantially different inferred abundances, and the collapse threshold must be defined consistently with the smoothing prescription~\cite{Ando:2018qdb,Young:2019osy,Gow:2020bzo}. As discussed in the previous subsection, the spherical-collapse threshold for UCMHs is defined in terms of the mean overdensity within a spherical region. This is because the evolution of a spherical shell depends only on the mass enclosed within it \footnote{For pressureless CDM during matter domination this is an exact statement in general relativity: until shell crossing, each shell of a spherically symmetric dust configuration evolves as an FLRW universe fixed by the mass it encloses, independently of the matter outside it~\cite{doi:10.1073/pnas.20.3.169,Gunn:1972sv}. A region of uniform overdensity is therefore exactly a closed ($k>0$) FLRW patch, and its collapse corresponds to a linearly extrapolated density contrast given by Eq.~\eqref{eq:1.68}, $\delta_c\simeq1.686$, as in the separate-universe picture. } whereas for PBHs pressure gradients make the collapse threshold sensitive to the full perturbation profile.  This is also why a real-space top-hat window is the natural choice for the UCMH collapse test \cite{Dai:2015jaa}, for which the smoothed density contrast is precisely the volume-averaged overdensity enclosed within a radius $R$ (e.g.~Refs.~\cite{Young:2019osy,Escriva:2019phb}). A Gaussian window, in contrast, would assign a continuous weight to the density field without a sharp boundary, and has no equally direct correspondence to the spherical region considered in the collapse calculation. We therefore regard the real-space top-hat as the physically preferred choice for evaluating the collapse condition.

The window used to identify and count collapsing regions, however, need not be the same as the one used to test collapse. This distinction is particularly relevant for peaks theory, where the identification of spatial maxima requires derivatives of the smoothed density field. For this identification a Gaussian filter is a more natural choice.  In particular, Gaussian smoothing defines a smooth local field with well-behaved gradient and curvature moments, whereas the Fourier-space oscillations of the real-space top-hat can cause an unphysical sensitivity of those higher spectral moments to its sharp real-space edges. We therefore also consider a mixed-window prescription, as in Ref.~\cite{Paranjape:2012ks,Paranjape:2012jt} (see also Ref.~\cite{Chan:2015zjt}).  We thus distinguish the field used to test collapse, $\delta_{\rm coll}(\mathbf{x};R)$, smoothed with a real-space top-hat, from the field used to identify peaks, $ \delta_{\rm pk}(\mathbf{x};R)$, smoothed with a Gaussian window.  A candidate object is required to lie at a local maximum of $\delta_{\rm pk}$, while its collapse is determined by the top-hat-smoothed overdensity $\delta_{\rm coll}$ at the same position.  Thus the peak condition and the collapse condition are imposed on two correlated linear functionals of the same underlying density field. Correspondingly, the zeroth spectral moment entering the peak height is
\begin{equation}
    \sigma_{0,\rm coll}^2
    =
    \left\langle\delta_{\rm coll}^2\right\rangle ,
\end{equation}
while the derivative moments which determine the peak abundance are
\begin{equation}
    \sigma_{1,\rm pk}^2
    =
    \left\langle |\nabla\delta_{\rm pk}|^2\right\rangle,
    \qquad
    \sigma_{2,\rm pk}^2
    =
    \left\langle(\nabla^2\delta_{\rm pk})^2\right\rangle .
\end{equation}
The correlation between peak height and curvature is then replaced by the mixed quantity
\begin{equation}
    \gamma_\times
    =
    \frac{
    \left\langle
    \delta_{\rm coll}(-\nabla^2\delta_{\rm pk})
    \right\rangle
    }{
    \sigma_{0,\rm coll}\sigma_{2,\rm pk}
    } ,
    \label{eq:gamma_mixed}
\end{equation}
whose spectral integral contains the product $W_{\rm TH}(kR)W_{\rm G}(kR)$.  The usual BBKS peak calculation may then be applied with $\nu=\delta_{\rm coll}/\sigma_{0,\rm coll}$ and $\gamma\rightarrow\gamma_\times$.  In this formulation one first identifies locations which are peaks of the Gaussian-smoothed field and then asks, conditional on that peak constraint, whether the top-hat smoothed overdensity of the same region exceeds the collapse threshold.

\subsection{UCMH counting and mass function}
\label{subsec:massfunc}

In this subsection we compare different counting prescriptions for the UCMH population, more specifically the snapshot of the mass function that a hypothetical observer would see at a given redshift $z_c$. The population of UCMHs at this redshift contains objects which initially collapsed at any $z>z_{c}$, along with additional mass which collapsed onto it later.

\subsubsection{Press-Schechter, upcrossing, and first crossing}
At a fixed smoothing scale, the UCMH collapse probability $\beta_{\rm UCMH}(R,z_c)$ in Press-Schechter is a one-point statistic of the smoothed density field, not generally the fraction of matter contained in distinct UCMHs of mass  $M(R)$. The same perturbation can satisfy the collapse condition at several smoothing scales,  corresponding to nested regions that are all predicted to collapse by $z_c$. Treating these scales independently  therefore counts the same matter more than once: this is the famous cloud-in-cloud ambiguity. For the same  reason, $d\beta_{\rm UCMH}/d\ln R$ can not directly be associated with a differential mass function. Instead, it measures the change in the marginal  probability above the barrier and does not distinguish first crossings of that barrier from repeated  crossings (as $R$ is varied).

If each smoothing scale is evaluated at its own horizon entry -- which has been the default in the literature, but which we argued to be unphysical in section~\ref{subsec:collapse_thresholds} -- $d\beta_{\rm UCMH}/d\ln R$ is in general not even non-negative. This is because in that case the filtering kernel $\tilde W(kR)=W(kR)\,(kR)^2\,T_\chi(kR/\sqrt3)/3$ scales as $\tilde W\propto(kR)^2$ for $kR\to0$. It hence selects modes with $kR\sim\mathcal O(1)$, rather than averaging over all modes with $kR\lesssim1$, and thus rises and falls as the band passes over the enhanced power. Correctly performing the smoothing at $z_c$ instead, the kernel to calculate $\sigma$ factorises as $W(kR)\,{\cal K}_\chi(k,z_c)$ and picks out the $kR \lesssim 1$ modes. $\sigma(R)$ then decreases with $R$ and, since the barrier $\delta_c$ is constant, $\beta_{\rm UCMH}$ grows monotonically towards small $R$ (and saturates as $R\to0$ instead of turning over). Even in that case, however, $d\beta_{\rm UCMH}/d\ln R$ is still not a differential mass function counting first-crossings.

The excursion-set formalism addresses the underlying ambiguity by considering a set of `trajectories' of the smoothed   density contrast across the full hierarchy of scales, with each trajectory $\{\delta_{\chi,R_i}\}$ constructed by sampling the power spectrum  for an ordered set of smoothing scales $R_1>R_2>\cdots$. The fraction  of trajectories first  crossing the critical density barrier $\delta_{{\rm min}}$ at $R_i$ is determined by the joint probability
\begin{equation}
{\cal F}_i
=
{\rm P}\!\left[
\delta_{\chi,R_i}\geq \delta_{{\rm min}, R_{i}}~\land~
\delta_{\chi,R_j}<\delta_{{\rm min}, R_{j}}\ \forall j<i
\right],
\label{eq:discrete_first_crossing}
\end{equation}
with all density contrasts evaluated at horizon crossing or collapse, depending on the prescription. Each trajectory of decreasing $R_i$ is thereby assigned to the largest enclosing scale that  satisfies the collapse criterion. The (discrete) first-crossing distribution directly follows from the set of trajectories. Unlike $\beta_{\rm UCMH}(R,z_c)$, this first-crossing distribution then depends on the correlations of the density field between different smoothing scales.

A computationally simpler approximation to the full first-crossing problem is provided by the {\it upcrossing prescription} of Musso and Sheth~\cite{Musso:2012qk}. Rather than following the complete trajectories, it keeps the joint statistics of the smoothed density contrast and its derivative with smoothing scale and counts only crossings of the barrier in the direction of decreasing $R$. This yields a manifestly non-negative differential abundance and incorporates correlations between neighbouring smoothing scales. It is not, however, an exact first-crossing construction: trajectories that crossed the barrier previously and subsequently recross it are not explicitly removed. The approximation is expected to be most accurate when the walks are sufficiently correlated such that repeated crossings are rare. We provide the corresponding expression for the UCMH abundance in App.~\ref{app:uPS}. A further improved {\it first-crossing approximation} accounts for repeated crossings, still without requiring complete trajectories (also by Musso and Sheth~\cite{Musso:2013pha}, reviewed in App.~\ref{app:fcPS}). This approach exploits the fact that the probability of lying above the collapse barrier at a given scale can be decomposed according to the scale at which the barrier was first crossed. This yields an integral equation for the first-crossing distribution, whose exact kernel depends  on the preceding trajectory history. We implement this prescription for the UCMH collapse barrier, with the PBH exclusion imposed at the assigned crossing scale. Because it avoids double counting without an ad hoc correction factor and still only needs the two-point statistics of the smoothed field (making evaluation fast even for small DM fractions), first-crossing is the prescription we recommend.

\begin{figure}[t]
\begin{center}
\includegraphics[width=.95\textwidth]{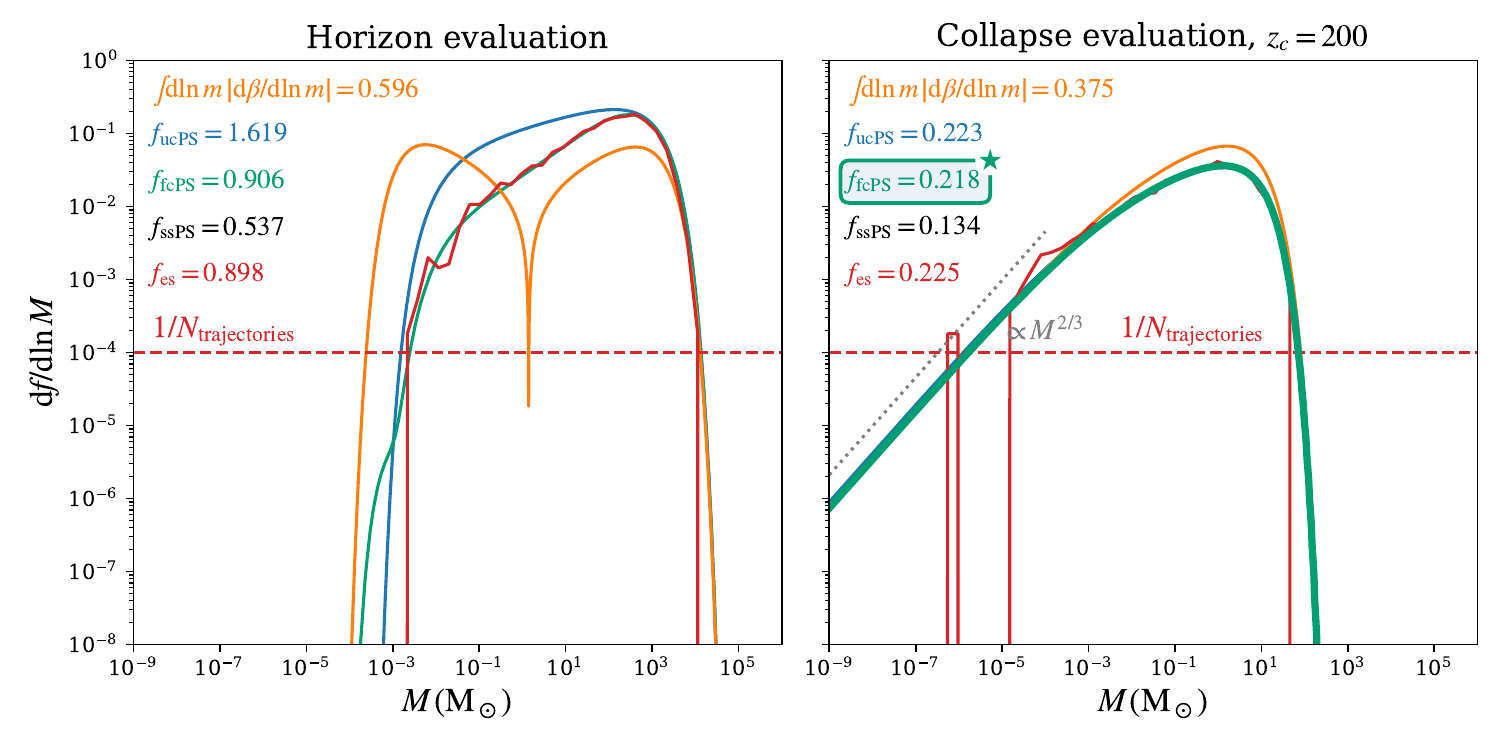}
\caption{Comparison between the different methodologies to compute UCMH mass functions ${\rm d}f/{\rm d}\ln M$ described in the text, for both horizon and collapse evaluation. These figures are a snapshot of the mass function of objects collapsed by $z_c=z_{c}^{\rm min} =200$. We adopt for illustration a log-normal power spectrum with $k_\star = 10^4 \rm Mpc^{-1}$, width $\sigma_{\rm ln} = 0.8766$ (i.e.~the same as in figure~\ref{fig:compPBH}), and amplitude $A = 10^{-6}$. ``ucPS'' indicates the upcrossing Press-Schechter calculation~\cite{Musso:2012qk} (see App.~\ref{app:uPS}), ``fcPS'' the first-crossing calculation~\cite{Musso:2013pha} (see App.~\ref{app:fcPS}), and ``ssPS'' indicates the single-scale estimate employed in, e.g., Refs.~\cite{Bringmann:2011ut,Bringmann:2025cht,Croon:2026uqm}. ``es'' denotes the result of the excursion set formalism, based on a full MC simulation with \texttt{ucmhcalc}. We also indicate the low-mass scaling of the mass function as anticipated in Sec.~\ref{sec:collapsediffs}, ${\rm d}f/{\rm d}\ln M\propto M^{2/3}$ (black dotted lines). Lastly, the top left corner shows the integrated abundance in the different prescriptions. }
\label{fig:upcrossingPS}
\end{center}
\end{figure}

The difference between the various prescriptions to compute the mass function is illustrated in Fig.~\ref{fig:upcrossingPS}. For the localised primordial spectrum shown here, the one-point collapse probability $\beta_{\rm UCMH}(R,z_c)$ is non-monotonic as the smoothing scale passes through the scale with enhanced power. Consequently, $\mathrm{d}\beta_{\rm UCMH}/\mathrm{d}\ln M$ changes sign as anticipated above, and taking its absolute value produces the artificial two-lobed structure shown in orange. The upcrossing prescription instead assigns weight only to trajectories crossing into the collapse region and therefore gives the smooth,  positive definite distribution shown in blue. It does, however, count a trajectory again each time it re-crosses the barrier on a smaller scale, which is most important in horizon evaluation. It agrees well with the excursion-set prediction shown in red for a  Monte-Carlo with $10^{4}$ trajectories in collapse evaluation, where re-crossings are rare. The first-crossing distribution counts each trajectory only once, at the largest scale at which it crosses the barrier. It is shown in  green and reproduces the Monte-Carlo over the whole mass range in both evaluation schemes.

\begin{figure}[t]
\begin{center}
\includegraphics[width=.9\textwidth]{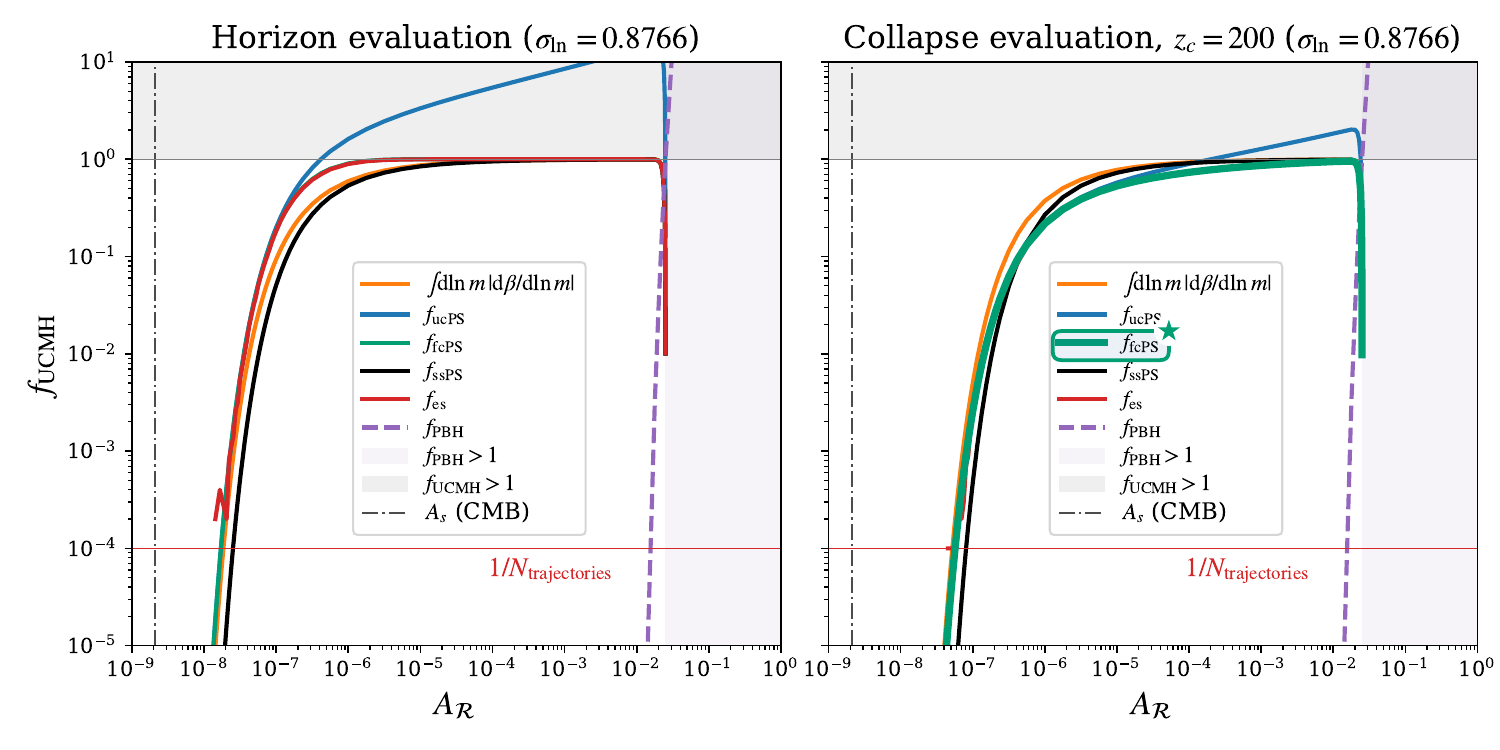}
\includegraphics[width=.9\textwidth]{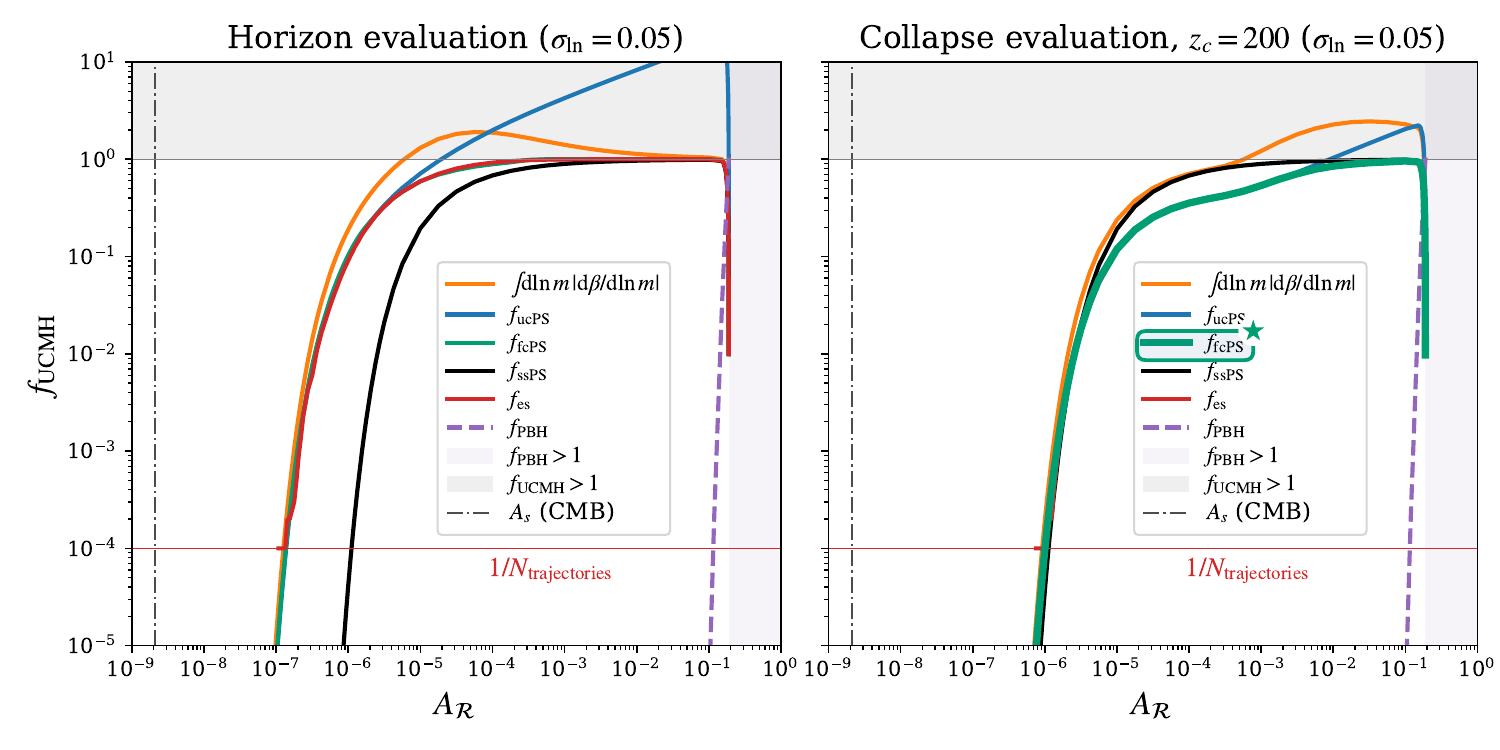}
\caption{Same as figure~\ref{fig:upcrossingPS}, but now expressed in terms of the total DM fraction in UCMH, $f_{\rm UCMH}$, and the amplitude $A_\mathcal{R}$ by which the curvature power spectrum is enhanced around $k_\star = 10^4 \rm Mpc^{-1}$. In the top (bottom) row, the width is fixed to $\sigma_{\rm ln} = 0.8766 $ ($\sigma_{\rm ln} = 0.05 $). In the left column the collapse condition is enforced at horizon entry, while in the right column it is enforced at the redshift of collapse, $z_c$. The vertical dash-dotted line indicates, for comparison, the amplitude of the power spectrum at CMB scales. The area to the right of the dashed line is excluded because the resulting PBH abundance would exceed the total DM abundance (calculated with \texttt{pbhstat}~\cite{Cole:2025tel}, using the compaction-function of Ref.~\cite{Germani:2019zez}). The shaded area with $f_{\rm UCMH}>1$ formally predicts an overproduction of UCMHS, indicating the limited validity of the respective methodology for such large amplitudes. }
\label{fig:PScomp}
\end{center}
\end{figure}

We further illustrate the difference in methodologies in Fig.~\ref{fig:PScomp}, showing the DM fraction in UCMHs as a  function of the amplitude of the power spectrum enhancement. We first focus on our fiducial broad power spectrum, in the upper panels, for which all methods place the minimal amplitude to trigger UCMH formation at $A_\mathcal{R}\sim10^{-8}$--$10^{-7}$. The reason for this uniform expectation is that $f_{\rm UCMH}$ depends steeply on $A_\mathcal{R}$. Let us stress, however, that this steep dependence also means that predictions of  $f_{\rm UCMH}$ strongly depend on the adopted method in this regime. Related, also the corresponding density profiles may differ, as perturbations can reach the collapse threshold at different redshifts. We observe that the first-crossing fraction $f_{\rm fcPS}$ reproduces the Monte Carlo excursion set, $f_{\rm es}$, over the full range of amplitudes both when evaluating the collapsing condition at Horizon crossing and at $z_c$, respectively. It effectively extends the excursion set results below the Monte Carlo floor of $1/N_{\rm trajectories}$. The naive Press-Schechter implementation ($\int{\rm d}\ln m\,|{\rm d}\beta/{\rm d}\ln m|$) on the other hand overestimates the first-crossing fraction  for evaluation at collapse, where the trajectories are strongly correlated and the imposed factor of two, exact only for Markovian trajectories, overcorrects for cloud-in-cloud. By contrast, it underestimates the first-crossing fraction for evaluation at horizon entry, where different smoothing scales probe nearly independent modes and a trajectory has many chances to cross. The single-scale estimate $f_{\rm ssPS}$ lies below $f_{\rm es}$ in the rare-object regime in both cases, as it ignores crossings on other scales.

We note that the upcrossing result $f_{\rm ucPS}$ exceeds unity for large amplitudes. This is because integrated over $\lambda=-\ln R$, the upcrossing rate counts the mean number of times a trajectory crosses $\delta_{\chi,\min}$ from below, $\langle N_{\rm up}\rangle$, rather than the fraction of trajectories that cross at least once, $P(N_{\rm up}\geq1)\leq\langle N_{\rm up}\rangle$. The two coincide only when recrossings are rare. The effect is strongest for evaluation at horizon entry. There the kernel $W(kR)\,(kR)^2\,T_\chi(kR/\sqrt3)/3$ picks out $k r \sim 1$, so trajectories decorrelate over large distances in $R$. For evaluation at collapse, every mode is evolved to $z_c$ before smoothing, the kernel focuses on all modes $k R \lesssim 1$, the trajectories are smoother, and the excess is more mild.

For even larger amplitudes, all methods become unreliable, because the PBH abundance can exceed 1 before the UCMH abundance significantly declines. Here we calculated the UCMH abundance without a corresponding veto for $\delta>\delta_{\rm max}$, and simply indicate in the figure the regime for which $f_{\rm {PBH}} > 1$ (shaded region the right). We do, however, take into account that only $(1-f_{\rm PBH})\,\Omega_{\rm CDM}$ of DM is available to form UCMHs: this explains the sharp down-turn of the UCMH abundance very close to $f_{\rm PBH} = 1$. Observational constraints typically exclude both $f_{\rm PBH} = 1$ and $f_{\rm UCMH} = 1$ at the relevant masses, so exact calculations of $f_{\rm UCMH}$ in the shaded areas are phenomenologically less important.

The lower panels show the same comparison for a narrow spectrum, $\sigma_{\ln}=0.05$. The onset of UCMH formation moves to slightly larger amplitudes, $A_\mathcal{R}\sim10^{-7}$, which is as expected because the broad spectrum has more power on scales away from the peak. This includes smaller scales which enter the horizon earlier and need a smaller $\delta_{\chi,\min}$. The first-crossing fraction $f_{\rm fcPS}$ again reproduces $f_{\rm es}$ in both evaluations. The clearest difference from the broad case (shown in the top panels) is in the single-scale estimate: for evaluation at collapse, the narrow spectrum makes the trajectories almost perfectly correlated across smoothing scales. Any crossing then happens near $R\sim1/k_\star$, and $f_{\rm ssPS}$ coincides with $f_{\rm es}$. For evaluation at horizon entry, however, the kernel still decorrelates neighbouring smoothing scales. Even for a narrow spectrum, a trajectory therefore has several nearly independent chances to cross, and $f_{\rm ssPS}$ places the onset later by a factor of a few in $A_\mathcal{R}$. For the same reason, the upcrossing excess is again large at horizon entry and more mild at collapse. The naive $\int{\rm d}\ln m\,|{\rm d}\beta/{\rm d}\ln m|$ follows $f_{\rm es}$ closely in the rare-object regime. At large amplitudes, however, it exceeds unity in both schemes, by up to a factor of $\sim2$. Finally, for evaluation at collapse $f_{\rm es}$ flattens out at $f_{\rm UCMH}\sim0.3$--$0.5$ for $10^{-6}\lesssim A_\mathcal{R}\lesssim10^{-3}$. Once the overdense regions on the scale $1/k_\star$ have collapsed, further growth needs crossings on larger scales, where the window function strongly suppresses the variance of a narrow spectrum.

\subsubsection{Peaks theory and upcrossing peaks theory}

Peaks theory~\cite{bardeen1986statistics} provides the analogous one-point statistic for local maxima compared to what we discussed above for (modified) Press-Schechter calculations of the collapse probability. At a fixed filter scale $R$, the comoving number density of maxima with height $\nu=\delta_R/\sigma_0$ is
\begin{equation}
  \frac{{\rm d}n_{\rm pk}}{{\rm d}\nu}(\nu,R)=\frac{e^{-\nu^2/2}}{(2\pi)^2R_*^3}\, G(\gamma,\gamma\nu),
  \label{eq:npk_differential}
\end{equation}
with $\sigma_j(R)$, $\gamma =\sigma_1^2/(\sigma_0\sigma_2)$ and $R_*\equiv\sqrt3\,\sigma_1/\sigma_2$ all evaluated at that same $R$. The number density of peaks above the barrier,
\begin{equation}
  n_{\rm pk}(R)=\int_{\nu_c(R)}^{\infty}{\rm d}\nu\;\frac{{\rm d}n_{\rm pk}}{{\rm d}\nu}(\nu,R),
  \qquad
  \nu_c(R)=\frac{\delta_c}{\sigma_0(R)},
  \label{eq:npk_cumulative}
\end{equation}
(with $\delta_c\to\delta_{\chi,\min}(R,z_c)$ in horizon evaluation) is therefore a census of maxima at a given scale, not a mass function. Turning it into one requires two ingredients that peaks theory does not supply, as already noted in Ref.~\cite{bardeen1986statistics}: a map from $R$ to mass, for which we again use $M_{\rm seed}(R)$, and a rule for which peaks belong to which scale.

The second ingredient is the peaks analogue of the cloud-in-cloud problem. As $R$ changes, maxima of the smoothed field can both shift, merge  and disappear, so the set of peaks above a barrier at $R$ is not a subset of the set at a smaller $R$. Therefore $n_{\rm pk}(R)$ is  not the tail of a cumulative distribution in mass, and no derivative of it counts each object exactly once. Choices that would be equivalent for a cumulative distribution are not equivalent in this case: one can differentiate the number density, $n_{\rm pk}(R)$, or the mass-weighted fraction,
\begin{equation}
  \beta_{\rm pk}(R)=\frac{M_{\rm seed}(R)\,n_{\rm pk}(R)}{\bar\rho_{\chi,0}}\,.
  \label{eq:beta_pk}
\end{equation}
Similarly, one could differentiate the full $R$-dependence of $n_{\rm pk}$, including that of $R_*^{-3}(R)$ and of $\gamma(R)$, or only that of the threshold $\nu_c(R)$. However, for a general spectrum the $R$-dependence of $R_*^{-3}(R)$ measures peaks appearing and disappearing under smoothing rather than crossing the barrier.

The correct choice to be made is more clear in the narrow-spectrum limit, where smoothing only rescales the field $\delta_R(\mathbf{x})\simeq W(k_\star R)\,\delta(\mathbf{x})$. Peaks then do not move, $R_*$ and $\gamma$ are constant, and the selected sets are nested: each peak enters the set once, at the scale where $W(k_\star R)\,\delta_{\rm pk}=\delta_c$. The threshold derivative weighted by mass, $M_{\rm seed}\,|{\rm d}n_{\rm pk}/{\rm d}\ln M|/\bar\rho_{\chi,0}$, then gives the physically correct mass distribution. Differentiating the full $\beta_{\rm pk}$ would instead give
\begin{equation}
  \frac{{\rm d}\beta_{\rm pk}}{{\rm d}\ln M}
  =\frac{M_{\rm seed}}{\bar\rho_{\chi,0}}
   \left(n_{\rm pk}+\frac{{\rm d}n_{\rm pk}}{{\rm d}\ln M}\right),
  \label{eq:dbeta_pk}
\end{equation}
where the first term, from the Jacobian of the mass weight, counts again at every scale all peaks already selected at larger scales. Since the two terms in Eq.~\eqref{eq:dbeta_pk} have opposite signs, ${\rm d}\beta_{\rm pk}/{\rm d}\ln M$ changes sign -- as for Press-Schechter in horizon evaluation. Unlike for Press-Schechter, however, evolving all modes to $z_c$ does not remove this feature. In collapse evaluation, both the Press-Schechter fraction and the peak density $n_{\rm pk}$ saturate to a non-zero constant as $R\to0$. However, as $\beta_{\rm pk}$ multiplies $n_{\rm pk}$ by  $M_{\rm seed}\propto R^3$, it vanishes in this limit, as it does at large $R$. This implies that $\beta_{\rm pk}$ must rise and then fall with $M$, resulting in a zero crossing for ${\rm d}\beta_{\rm pk}/{\rm d}\ln M$. The modulus $|{\rm d}\beta_{\rm pk}/{\rm d}\ln M|$, instead, is positive but counts both flanks, integrating to $2\max_R\beta_{\rm pk}$. On the small-$R$ flank it is dominated by the Jacobian term and scales as $\propto M$, independently of the barrier. The clipped $[-{\rm d}\beta_{\rm pk}/{\rm d}\ln M]_+$ keeps only the large-$R$ flank and integrates to $\max_R\beta_{\rm pk}$, but it subtracts the Jacobian term from the threshold count, and there is no counterpart of the Markovian argument that would fix the Press-Schechter factor of two.

Following the upcrossing approximation for Press-Schechter, the counting can instead be done at the scale where each peak crosses the barrier. The upcrossing-peaks prescription of Paranjape and Sheth~\cite{Paranjape:2012ks,Paranjape:2012jt} (``excursion-set peaks'') requires a point to be a local maximum in space and to upcross the barrier in scale, and assigns each peak the mass $M_{\rm seed}(R_{\rm cross})$ of its crossing scale [Eq.~\eqref{eq:peak_upcrossing_rate} in App.~\ref{app:PT}]. In the narrow-spectrum limit, where every peak crosses exactly once, this reduces to the exact threshold count above. In general, it shares the limitation of ucPS: a peak that recrosses the barrier is counted again, so the result is an upper bound on the abundance of distinct peaks and can exceed 1 when recrossings are common (for large amplitudes).

\begin{figure}[t]
\begin{center}
\includegraphics[width=.95\textwidth]{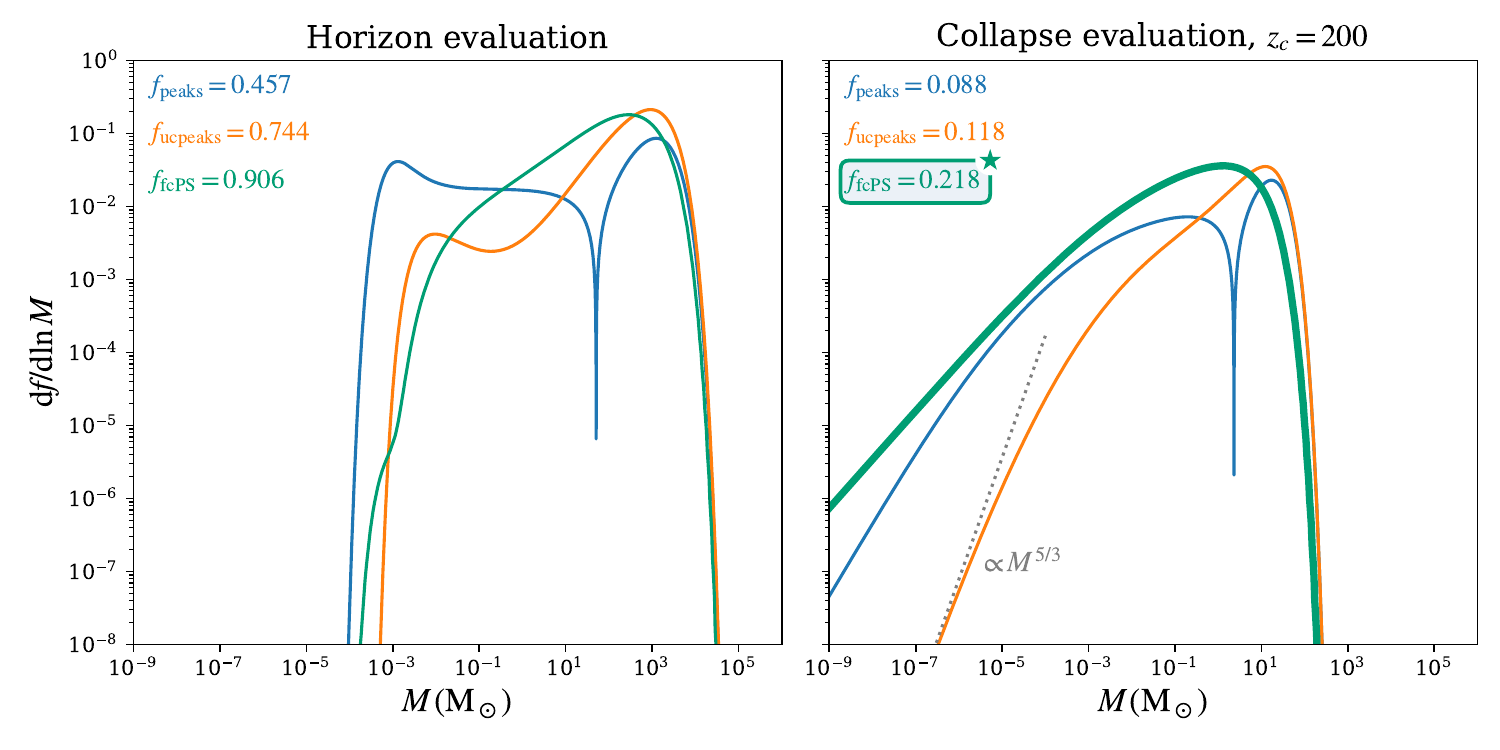}
\caption{Comparison between the different methodologies described in text, for both horizon and collapse evaluation. Here (as in figure~\ref{fig:upcrossingPS}) we consider objects collapsed by $z_c=z_{c}^{\rm min} = 200$ and use a log-normal power spectrum with $k_\star = 10^4 \rm Mpc^{-1}$, width $\sigma_{\rm ln} = 0.8766 $, and amplitude $A = 10^{-6}$. ``peaks'' indicates the standard peaks theory calculation , ``ucpeaks''  the upcrossing BBKS peaks theory calculation \cite{Paranjape:2012ks,Paranjape:2012jt} (see App.~\ref{sec:ucpeaks}), and ``fcPS'' is the first-crossing Press-Schechter counting prescription we recommend. We also show the low-mass scaling of the mass function as anticipated in Sec.~\ref{sec:collapsediffs} (footnote~\ref{foot:peak_low_m_scaling}), and the integrated abundance in the different prescriptions. }
\label{fig:upcrossingBBKS}
\end{center}
\end{figure}

Figure~\ref{fig:upcrossingBBKS} compares these prescriptions. Since $\beta_{\rm pk}(R)$ is single-peaked, ${\rm d}\beta_{\rm pk}/{\rm d}\ln M$ changes sign at its maximum, which appears as the sharp dip of $|{\rm d}\beta_{\rm pk}/{\rm d}\ln M|$ in the figure, near $M\simeq5\,M_\odot$ in collapse evaluation. Above this mass the threshold term of Eq.~\eqref{eq:dbeta_pk} dominates, and the distribution follows the high-mass peak of the upcrossing-peaks distribution. Below it the Jacobian term dominates, which approaches $\propto M$ at low masses. The upcrossing-peaks distribution instead approaches the expected $M^{5/3}$ tail of near-threshold peaks, cf.~Eq.~\eqref{eq:ucmh_near_threshold}. In horizon evaluation the peak statistics inherit the non-monotonic $\sigma_0(R)$ and the moving barrier discussed above, and both distributions acquire additional structure below $\sim1\,M_\odot$.

\begin{figure}[t]
\begin{center}
\includegraphics[width=.95\textwidth]{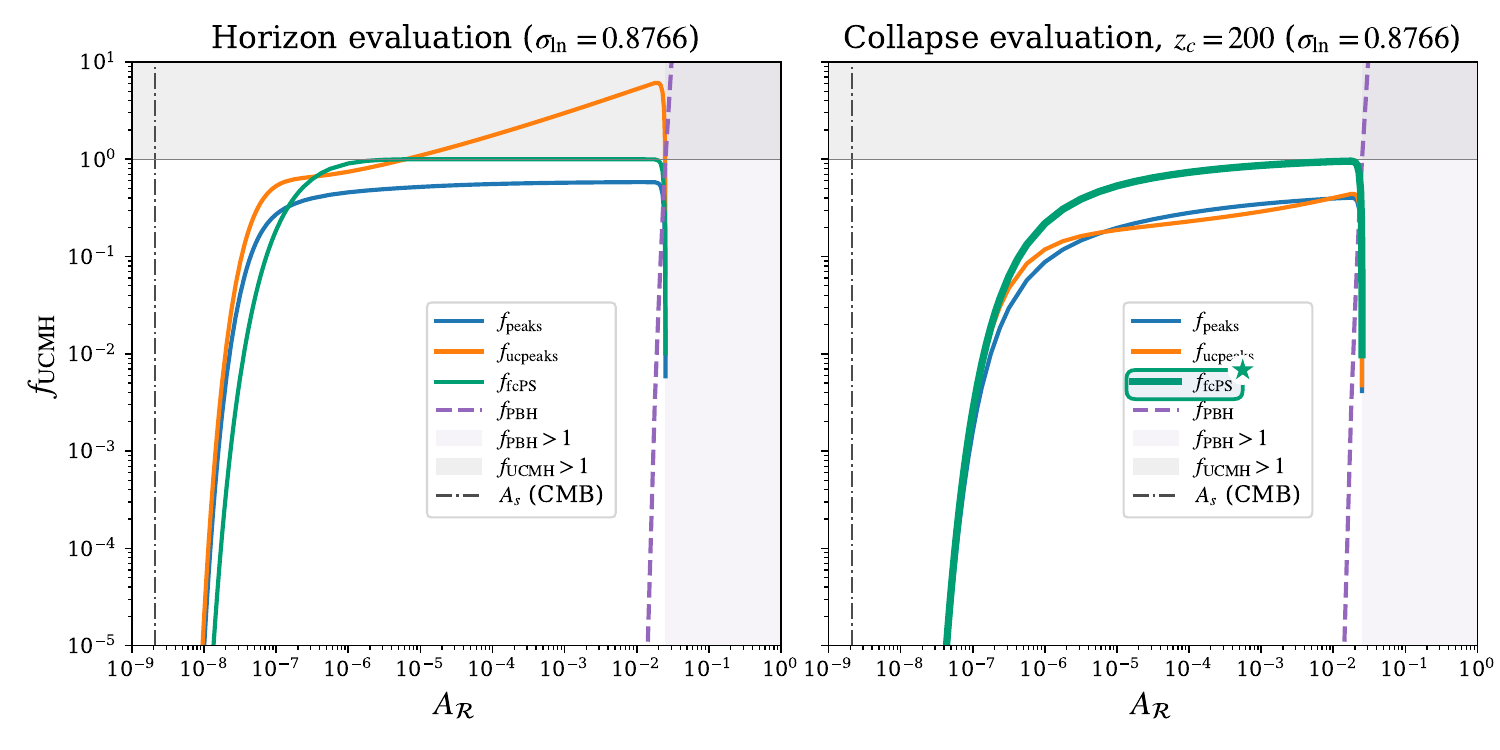}
\includegraphics[width=.95\textwidth]{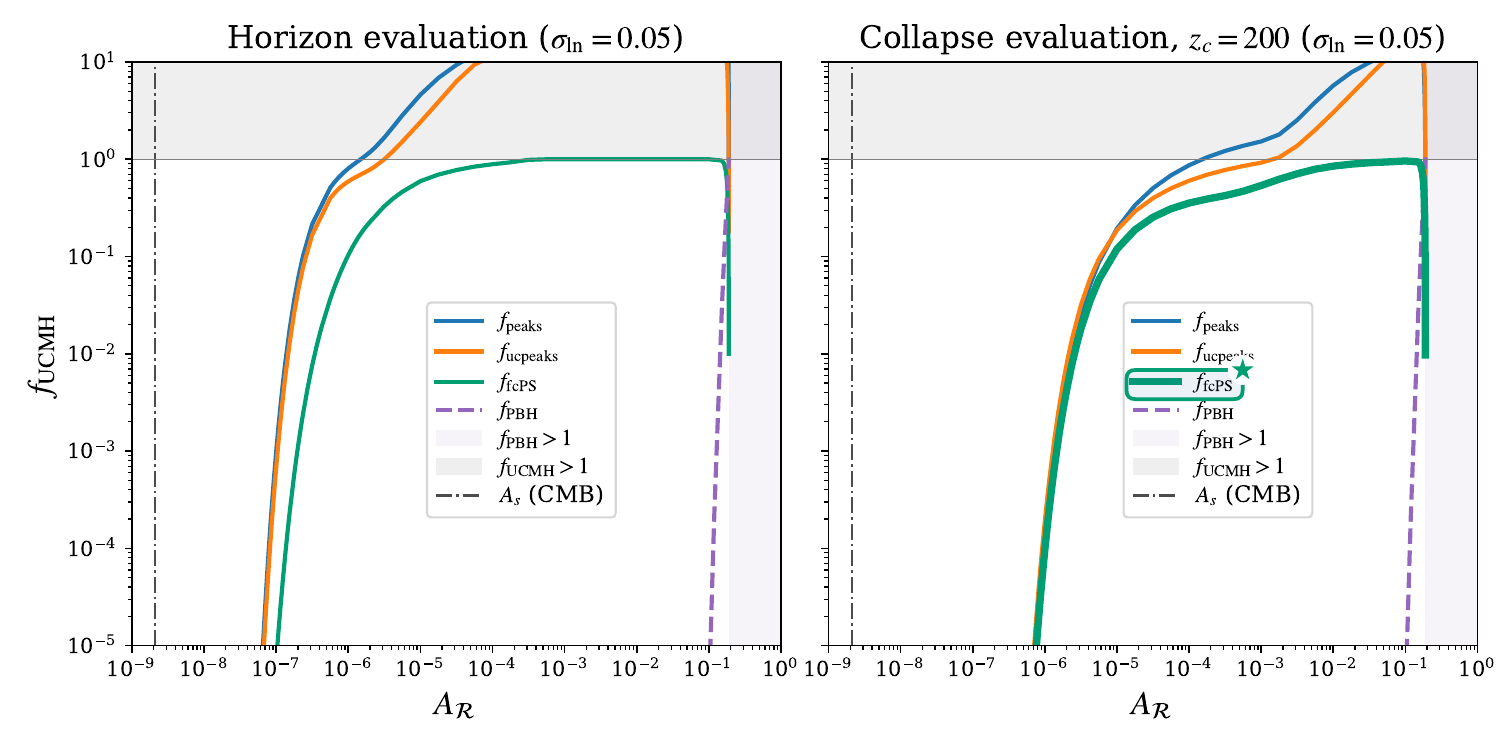}
\caption{Total DM fraction in UCMHs, as Fig.~\ref{fig:PScomp}, but comparing the different peaks theory-like methodologies described in the text, for both horizon and collapse evaluation. }
\label{fig:BBKScomp}
\end{center}
\end{figure}

Figure~\ref{fig:BBKScomp} shows the integrated peak-based UCMH fractions as a function of amplitude, for our usual set of fiducial spectra introduced in Eqs.~(\ref{eq:lognormal_ps}--\ref{eq:fiducialsigmapeak}). As for the Press-Schechter-type estimates, UCMH formation sets in at $A_\mathcal{R}\sim10^{-8}$--$10^{-6}$, up to six orders of magnitude below the amplitude at which $f_{\rm PBH}$ formally exceeds unity. We will discuss the broad log-normal power  spectrum in the upper panels first. In the rare-object regime and in horizon evaluation, the peak-based fractions lie above the first-crossing Press-Schechter fractions. This is because each rare peak is assigned the full  mass  $M_{\rm seed}(R)$ of the filter, whereas $f_{\rm fcPS}$ only counts the volume around it that lies above threshold. The first crossing mass fraction overtakes the peaks-based fractions in both collapse and horizon evaluation. At larger amplitudes neither  peak-based estimate tends to unity, for different reasons. Once all maxima lie above the barrier, $n_{\rm pk}^C$ saturates at the total density of maxima, $\simeq0.016\,R_*^{-3}$~\cite{bardeen1986statistics}, so $\beta_{\rm pk}$ tends to a value set by $(R/R_*)^3$ rather than by the amplitude. Equivalently, peak counting does not conserve mass. As a result $f_{\rm peaks}$ saturates at $\approx0.6$ in horizon evaluation, and approaches $\approx0.4$ only slowly in collapse evaluation. The upcrossing-peaks fraction instead exceeds unity at $A_\mathcal{R}\approx3\times10^{-6}$ in horizon evaluation. As noted above and for ucPS, the upcrossing rate counts a peak again each time it recrosses the barrier, each time with the mass of the crossing scale. Recrossings are frequent for the weakly correlated trajectories of horizon evaluation and rare for the smoother trajectories of collapse evaluation.

For narrow spectra (lower panels) the peak-based estimates always exceed unity at large amplitude, unlike the Press-Schechter estimates in the previous subsection. Press-Schechter variants compute a volume fraction, so their overcounting is limited to repeated crossings by the same trajectory, which first-crossing statistics remove. Peak-based estimates instead convert a number density into a mass fraction, $f = n_{\rm pk}M(R)/\bar\rho$. For a narrow spectrum the peak density is fixed by $k_R$ and does not depend on the smoothing scale, so the assigned patches overlap with a filling factor $\propto (k_R)^3$. The oscillations of the top-hat window make each peak upcross once per lobe, which multiplies this further. The upcrossing condition of excursion-set peaks removes repeated crossings only when trajectories are monotonic, and it does not address spatial overlap between peaks. That requires explicit exclusion, which to our knowledge is available only through Monte Carlo realisations (peak-patch \cite{bond1996peak}), not as a semi-analytic first-crossing treatment analogous to the Press-Schechter case.

As argued in this section, we recommend first-crossing Press-Schechter for counting UCMHs. It is a computationally inexpensive way of evaluating the UCMH abundance which does not double-count collapsing regions and provides a good match to the Monte-Carlo excursion set predictions in regions of parameter space where the latter gives predictions. In the following, we adopt it as the default where appropriate.

\subsection{Present-day mass functions}
\label{subsec:first_collapse}

The counting prescriptions of section~\ref{subsec:massfunc} all describe the population as snapshots at a single redshift $z_c$: each mass element is assigned to the largest region around it that has collapsed by then. While this is the halo population at $z_c$, it is not necessarily the population that (non-)observations of UCMH today constrain, as the population is not static. For example (as anticipated in Sec.~\ref{sec:collapsediffs}), even a UCMH that is small at the smallest considered value of $z_c$, $z_c^{\rm min}$, may rather be young than permanently small, while an element that collapsed earlier may already be part of a larger halo by $z_c$. Since both the mass and the density determine whether a UCMH is detectable, the bounds depend on the epoch at which each element is evaluated.

\begin{figure}[t]
\begin{center}
\includegraphics[width=\textwidth]{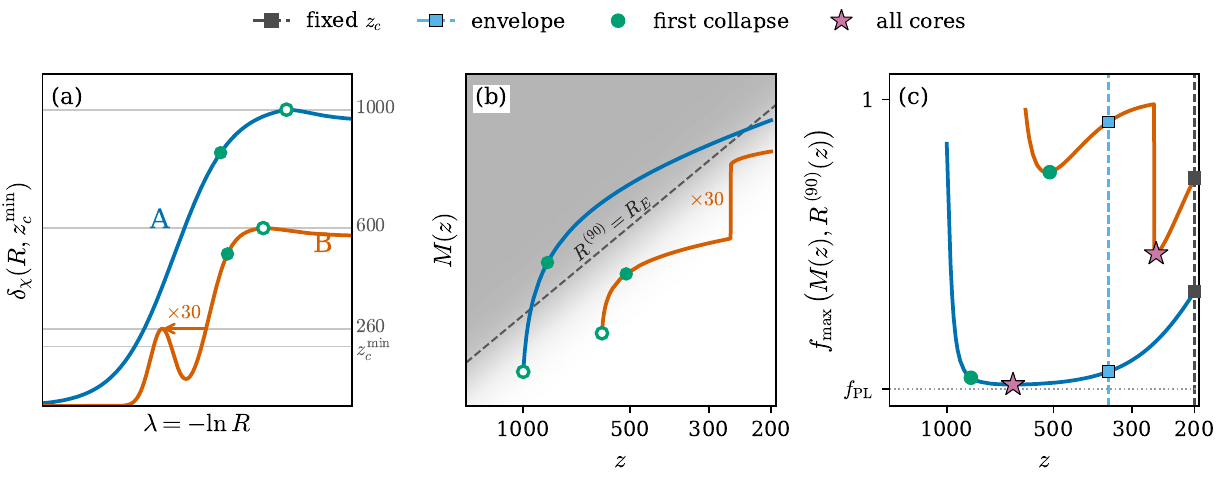}
\caption{Schematic collapse histories of two different mass elements, A and B, and the epoch at which the various  prescriptions evaluate them as being bounded. Open circles mark first collapse, at the maximum of the trajectory; filled circles mark the first halo one dynamical time later, Eq.~\eqref{eq:zfplus}, where first collapse evaluates it. \emph{Left:}~linear density contrast within $R$ around each element, evolved to $z_c^{\rm min}$. The mass element is part of a collapsed region by $z$ once its trajectory exceeds $\delta_c\,D(z_c^{\rm min})/D(z)$ (grey lines, labelled by $z$) on some scale, and belongs to the halo of the largest such $R$. The arrow marks a merger, where this scale jumps by some factor (labelled by the cmass ratio). \emph{Middle:}~the corresponding mass $M(z)$ of the halo that the mass element belongs to, as a function of redshift. The shading shows a toy constraint $f_{\max}$: a mass-independent bound $f_{\rm PL}$ on point-like lenses, weakened once $R^{(90)}$ \eqref{eq:R90_ucmh} exceeds the Einstein radius $R_E\propto M^{1/2}$ (dashed line). \emph{Right:}~the resulting $f_{\max}$ along each history, and the values that the four prescriptions indicated by the different markers assign to each element. Fixed $z_c$ and the envelope evaluate all elements at one common epoch (dashed vertical lines), for the envelope the one that maximises the sensitivity to the whole population rather than for A and B alone. }
\label{fig:first_collapse_schematic}
\end{center}
\end{figure}

Let us first describe how we can use the excursion set method to follow the collapse history of each element. As we saw in section~\ref{sec:collapsediffs}, after matter-radiation equality every subhorizon mode grows by the same factor, $\delta_\chi(R,z)=\delta_\chi(R,z_c)\, D(z)/D(z_c)$. A single trajectory $\delta_\chi(R,z_c^{\rm min})$ therefore contains the full history of the element at its centre, such that at redshift $z$ it belongs to the halo of mass
\begin{equation}
  M(z)=M_{\rm seed}\big(R(z)\big)\,,\qquad
  R(z)=\max\Big\{R:\ \delta_\chi(R,z_c^{\rm min})\geq\delta_c\,\frac{D(z_c^{\rm min})}{D(z)}\Big\}\,,
  \label{eq:collapse_history}
\end{equation}
where the element has collapsed by $z=z_c$ if the trajectory exceeds $\delta_c\,D(z_c^{\rm min})/D(z_c)$ on some scale. This is equivalent to the first-crossing scale of Sec.~\ref{subsec:massfunc} with a threshold that decreases with time. Fig.~\ref{fig:first_collapse_schematic} illustrates this for two mass elements, A and B. As the threshold decreases, $R(z)$ generally grows continuously while successive shells collapse onto the halo (left panel, element A). Where a trajectory has a local maximum at larger $R$, as in the case of element B, $R(z)$ instead jumps once the threshold falls below it. This can be interpreted as the halo merging into a larger one that collapses around it~\cite{Lacey:1993fec}. The threshold $\delta_c\,D(z_c^{\rm min})/D(z)$ decreases monotonically with time. The element therefore first becomes part of a collapsed region at redshift $z_{\rm f}$, well after equality, when the threshold reaches the maximum of its trajectory:
\begin{equation}
  D(z_{\rm f})=\frac{\delta_c\,D(z_c^{\rm min})}{\max_R\delta_\chi(R,z_c^{\rm min})}\,,
  \qquad\text{i.e.}\qquad
  1+z_{\rm f}\simeq\left(1+z_c^{\rm min}\right)\frac{\max_R\delta_\chi(R,z_c^{\rm min})}{\delta_c}\,.
  \label{eq:first_collapse_z}
\end{equation}
This is Eq.~\eqref{eq:ucmh_collapse_redshift} applied to the scale of the (proto-)halo on which the element collapses first. Each element is thus part of a sequence of halos, from its first collapse at $z_{\rm f}$ until $z_c^{\rm min}$.

A prescription for the {\it physical}, evolved UCMH population -- as opposed to the mass distribution snapshots discussed in section~\ref{subsec:massfunc}   -- must specify at which epoch $z_\ast$ along this history each element is counted, with the mass $M(z_\ast)$ of its halo and the density of a halo collapsed at $z_\ast$. In general, which prescription is most suitable will depend on the type of observational test that one wants to perform. Among the different choices, the closest approximation to the population of UCMHs which can be detected through present-day probes such as gravitational lensing is what we will call \emph{first collapse},  which counts each element at the start of its own history, shortly after it first collapses. Therefore, although later on it would be part  of a larger halo, it is counted as a UCMH with the mass and density it had at first collapse. This first-collapse prescription is motivated by simulations: the dense central cusp that forms at first collapse is expected to survive subsequent accretion and mergers~\cite{Delos:2022yhn} -- at least if it forms early enough to neglect tidal stripping and other host contributions, motivating our choice of $z_c^{\rm min}$ --  and continues to act as an object with the mass and radius it had shortly after formation. First collapse counts each element exactly once, at the earliest epoch at which it is part of a collapsed object. It can hence be thought of as the counterpart in time of the first crossing prescription (which counts each element once, on the largest scale of collapse).

We stress that first collapse does not change the total abundance $f_{\rm UCMH}$ that we described in Sec.~\ref{subsec:massfunc}, only the mass and epoch assigned to each element differ.\footnote{In fact, the distribution of first-collapse redshifts follows directly from the amplitude dependence shown in Sec.~\ref{subsec:massfunc}. The condition for collapse by $z$ is the same as that for collapse by $z_c$ of the density field rescaled by $D(z)/D(z_c)$, and the field is proportional to $\sqrt A$. Therefore,
\begin{equation}
  f_{\rm UCMH}(z;A)=f_{\rm UCMH}\Big(z_c;\,A\,\frac{D^2(z)}{D^2(z_c^{\rm min})}\Big)\,,
  \qquad
  \frac{\partial f_{\rm UCMH}}{\partial\ln D(z)}=2\,\frac{\partial f_{\rm UCMH}}{\partial\ln A}
  \label{eq:amplitude_identity}
\end{equation}
in either horizon or collapse evaluation. The rate of first collapses is thus the slope of the curves in Figs.~\ref{fig:PScomp} and~\ref{fig:BBKScomp}, at the rescaled amplitude, and the comparison of counting prescriptions carries over unchanged. } It evaluates each object at the epoch at which the isolated-collapse description that underlies $\delta_c$ and the UCMH profile of Eq.~\eqref{eq:rho90_ucmh} applies, rather than after its neighbours have collapsed too. In other words, first collapse is the choice that assigns each element to the object it physically forms. In comparison to the \emph{fixed $z_c^{\rm min}$} prescription, which counts each element at the end of its history, first collapse leads to a final effective population of UCMHs that is denser but less massive. Both these prescriptions are illustrated in the right panel of Fig.~\ref{fig:first_collapse_schematic}, along with the \emph{envelope} prescription adopted in Ref.~\cite{Bringmann:2025cht,Croon:2026uqm}, which evaluates all elements at one common redshift, taking the strongest bound among them. Lastly, \emph{all cores} evaluates each element at whichever stage of its history is most easily detected, as if every stage survived as a separate object.

To implement the first-collapse framework we have to re-consider the mass assignment, because at the instant the first-collapse criterium is met, the by then already collapsed mass vanishes by definition (see the discussion around Eq.~\eqref{eq:ucmh_mass_growth}). We therefore choose to evaluate the mass of the the first halo one dynamical time later, indicated by the filled circles in Fig.~\ref{fig:first_collapse_schematic}. For an isolated peak, the halo has then reached the prompt-cusp mass~\cite{Delos:2022yhn},
\begin{equation}
  D(z_{\rm f}^+)=\min\big[\,1.17\,D(z_{\rm f}),\,D(z_c^{\rm min})\big]\,,
  \qquad
  M_{\rm f}=M(z_{\rm f}^+)\,.
  \label{eq:zfplus}
\end{equation}
We also evaluate the radius of the first halo at this redshift $z_{\rm f}^+$, rather than at $z_f$ (where it would formally vanish). The cap at $z_c^{\rm min}$ applies to elements that first collapse less than one dynamical time before $z_c^{\rm min}$. Varying this choice between $D(z_{\rm f}^+)/D(z_{\rm f})=1.1$ and $1.3$ (i.e. between about half and twice the prompt-cusp mass, roughly $0.6$ to $2$ dynamical times), relative to $1.17$, the bound on $A_{\mathcal{R}}$ changes by at most about $5\%$ for CMB accretion and at most $15\%$ for DES supernova lensing. It only moves the low-$k_\star$ edge of the Icarus bound, by about a factor of $1.5$ in $k_\star$.

The first-collapse prescription can naturally be implemented in the excursion set formalism and approximated in the other counting prescriptions. Each collapsed element is characterised by its first-collapse epoch $z_{\rm f}$, Eq.~\eqref{eq:first_collapse_z}, and its first-halo mass $M_{\rm f}$, Eq.~\eqref{eq:zfplus}. We denote by $\psi_{\rm f}(z_{\rm f},M_{\rm f})$ the fraction of DM in elements belonging to a halo with a particular $M_{\rm f}$ and $z_{\rm f}$, per unit $\ln D(z_{\rm f})$ (i.e. per e-fold of linear growth, with ${\rm d}\ln D\simeq-{\rm d}\ln(1+z)$ well after equality) and $\ln M_{\rm f}$. Since an element has collapsed by $z$ if and only if $z_{\rm f}\geq z$, $f_{\rm UCMH}(z)$ is the cumulative distribution of first-collapse epochs, and
\begin{equation}
  \psi_{\rm f}(z_{\rm f},M_{\rm f})
  =\frac{\partial f_{\rm UCMH}(z)}{\partial\ln D(z)}\bigg|_{z=z_{\rm f}}\;
   p\big(\ln M_{\rm f}\,\big|\,z_{\rm f}\big)\,,
  \label{eq:first_collapse_factorisation}
\end{equation}
where $p(\ln M_{\rm f}|z_{\rm f})$, normalised to $\int p\,{\rm d}\ln M_{\rm f}=1$, is the distribution of first-halo masses among the elements that first collapse at $z_{\rm f}$. Computing the rate ${\partial f_{\rm UCMH}(z)}/{\partial\ln D(z)}$ only requires the abundance at each $z$, Eq.~\eqref{eq:amplitude_identity}, which every counting prescription can provide. On the other hand, the mass distribution  requires the history of the trajectory around its maximum. This is where the counting prescriptions differ:
\begin{itemize}
\item \emph{Monte Carlo excursion set}: the trajectories of App.~\ref{app:ES} give $z_{\rm f}$ and $M_{\rm f}$ for every element directly, from Eqs.~\eqref{eq:collapse_history}--\eqref{eq:zfplus}, with the same set of walks that is used at $z_c^{\rm min}$.
\item \emph{First-crossing Press-Schechter}: the rate follows from Eq.~\eqref{eq:amplitude_identity}. The mass distribution can also be worked out semi-analytically. The smoothed field at a fixed position, $\delta_\lambda$ as a function of $\lambda=-\ln R$, is a Gaussian process whose statistics are fixed by the single- and two-scale covariances already used in the first-crossing calculation. From these we obtain the density of maxima of $\delta_\lambda$ at each height, and the mean of $\delta_\lambda$ on larger scales given such a maximum, which gives the first-halo mass. App.~\ref{app:first_collapse} gives the details of the first-collapse calculation in first-crossing Press-Schechter.
\item \emph{Other prescriptions}: Press-Schechter and upcrossing are statistics of the same Gaussian process, so the mass distribution can in principle be calculated in the same way and combined with their own rates. Peaks theory instead selects positions by the spatial derivatives of the field at a fixed smoothing scale. These positions move, merge and disappear as the smoothing scale changes, so no single position has a $\delta_\lambda$ that describes the history of a peak. With peaks one can therefore only approximate first collapse, by subtracting the populations at successive redshifts with an assumed growth law for the halos already present. Compared with the Monte Carlo, this assigns mass that grows through mergers to newly formed objects. In practise, we therefore approximate the conditional first-halo mass distribution by that obtained from the Gaussian trajectories of App.~\ref{app:first_collapse}, while retaining the rate ${\partial f_{\rm UCMH}(z)}/{\partial\ln D(z)}$ predicted by the respective peaks prescription.
\end{itemize}
In the next section we will investigate in more detail how these different counting prescriptions translate into present UCMH abundances from first collapse, and we compare the resulting bounds on the power spectrum.

\section{From UCMH abundance to power spectrum constraints}
\label{sec:constraints}

UCMHs can affect a range of cosmological and astrophysical observables, which can thus be used to probe their abundance. Some proposed signatures rely on assumptions about the microscopic nature of DM,  such as via annihilation or decay. However, since the only experimentally established interaction of DM is gravitational, we restrict our analysis to probes that do not require additional non-gravitational DM couplings. Current constraints on extended DM objects include gravitational-wave production~\cite{Croon:2022tmr}, the evaporation of wide binaries~\cite{Ramirez:2022mys,Qiu:2024muo,Olea-Romacho:2026pgn},  dynamical heating of dwarf galaxies~\cite{Graham:2024hah}, CMB heating from baryonic accretion~\cite{Bai:2020jfm, Croon:2024rmw}, and gravitational (micro-) lensing~\cite{Croon:2020ouk,Croon:2020wpr,Oguri:2017ock,Diego:2017drh,Croon:2025yfj,Croon:2026uqm}. A repository containing all such constraints on generic extended DM objects is provided in \verb|EDObounds|~\cite{Croon:2024jhd,Sevi2024EDObounds}.

\begin{figure}[t]
\begin{center}
\includegraphics[width=\textwidth]{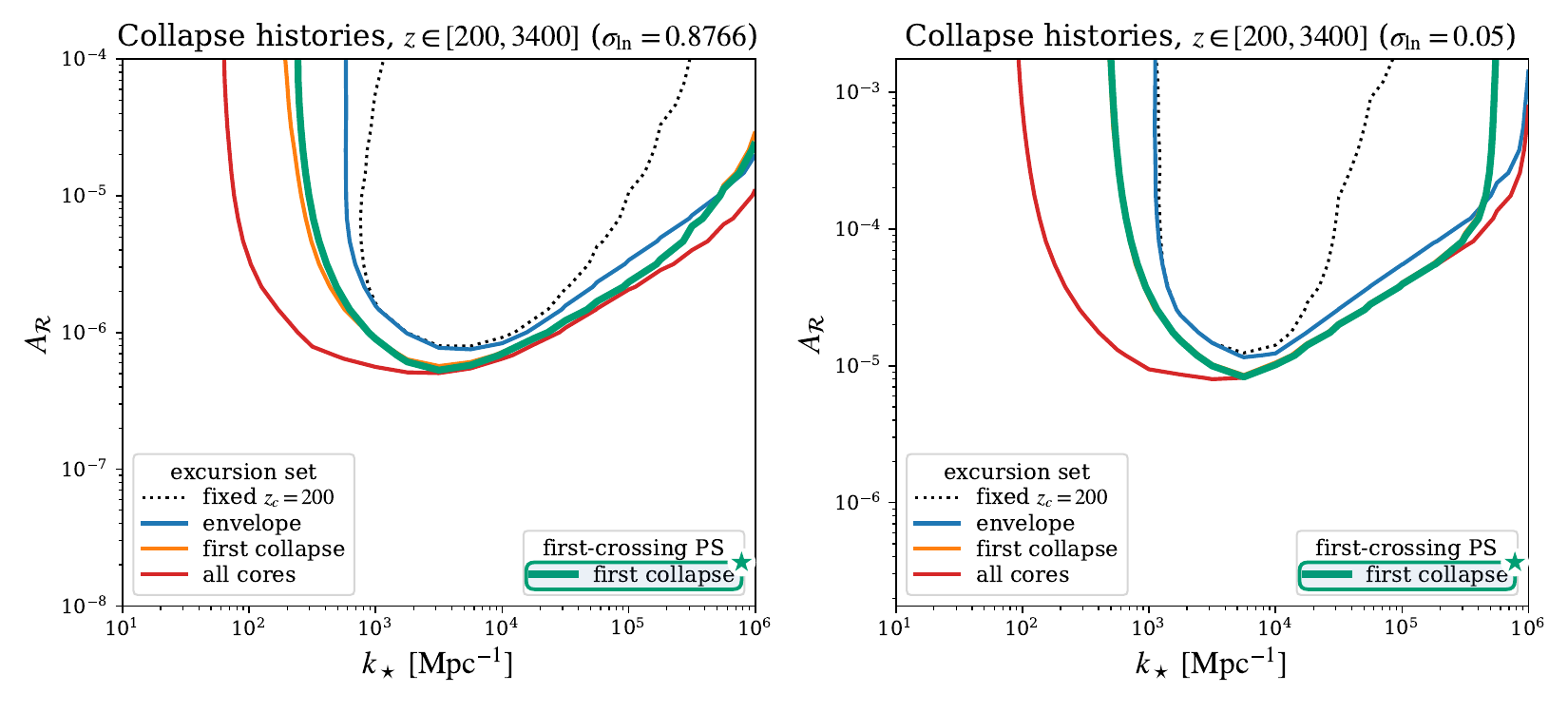}
\caption{Icarus caustic-crossing bound \cite{Croon:2025yfj} on the amplitude $A_\mathcal{R}$ of a lognormal curvature power spectrum from the collapse histories of UCMHs, for a broad ($\sigma_{\ln} = 0.8766$, left) and a narrow ($\sigma_{\ln} = 0.05$, right) spectrum. Each curve is the contour $I = 1$ of Eq.~\eqref{eq:I_star} as described in the text. The halos follow from 5000 walks per $k_R$, on a $21 \times 25$ grid in $(k_R, A_\mathcal{R})$ in our fiducial excursion set procedure. We show the recommended \emph{first collapse} from first-crossing Press-Schechter constraint (green); the simplest \emph{fixed $z_c = 200$} constraint (dotted); the \emph{envelope} of constraints (blue);  and the least conservative \emph{all cores} constraint (red). The orange curve (which sits almost fully behind the green curve) is first collapse from the excursion set random walks rather than from Press-Schechter. }
\label{fig:boundshistories}
\end{center}
\end{figure}

We will first demonstrate the importance of an appropriate treatment of the epoch $z_\ast\geq z_c^{\rm min}$ at which each DM element is evaluated (discussed in Sec.~\ref{subsec:first_collapse}), by comparing the constraints that would be derived using different assumptions about how to compute the relevant UCMH distribution. Let us consider an observable that excludes a monochromatic population of UCMHs of mass $M$ and radius $R^{(90)}(M,z)$ above a given DM fraction, $f(M,z)>f_{\max}(M,z)$. Assuming that the excluded signal is linear in the abundance and adds up over halos, an extended UCMH population can then be constrained if \cite{Carr:2017jsz}
\begin{equation}
    {\cal I}
    \equiv \Big\langle
        \frac{1}{f_{\max}\big(M(z_\ast),z_\ast\big)}
      \Big\rangle
    = \sum_h \frac{f_h}{f_{\max}(M_h,z_h)}
    > 1\,,
    \label{eq:I_star}
\end{equation}
where $\langle\cdot\rangle$ denotes an average over all DM mass elements that are parts of halos of mass $M(z_\ast)$ at redshift $z_\ast\geq z_c^{\rm min}$, cf.~Eq.~\eqref{eq:collapse_history}. Equivalently, the sum runs over all halos $h$ evaluated at redshifts $z_h$, with $f_h$ denoting the fraction of DM assigned to each halo under the adopted prescription. In Fig.~\ref{fig:boundshistories}, we use the Icarus microlensing limit~\cite{Croon:2025yfj} on the DM fraction in objects with density profiles $\rho\propto r^{-3/2}$ to compare our recommended \emph{first collapse} constraint with those obtained using the fixed $z_c^{\rm min}=200$ prescription, the envelope of constraints obtained for $z_c\geq z_c^{\rm min}$, and the least conservative \emph{all cores} prescription, which assigns each element to the stage of its collapse history that is most strongly constrained (effectively assuming that the corresponding structure survives intact). The figure shows that the envelope, which was used in prior treatments (e.g.~Refs.~\cite{Bringmann:2025cht,Croon:2026uqm}) and evaluates all elements at a common epoch, is more conservative, since different elements may be most strongly constrained at different epochs (e.g.~element A early and element B late in Fig.~\ref{fig:first_collapse_schematic}). Thus, by construction, ${\cal I}^{\rm fixed}\leq{\cal I}^{\rm env}\leq{\cal I}^{\rm all}$ and ${\cal I}^{\rm first}\leq{\cal I}^{\rm all}$.

\begin{figure}[t]
    \centering
    \includegraphics[width=1\linewidth]{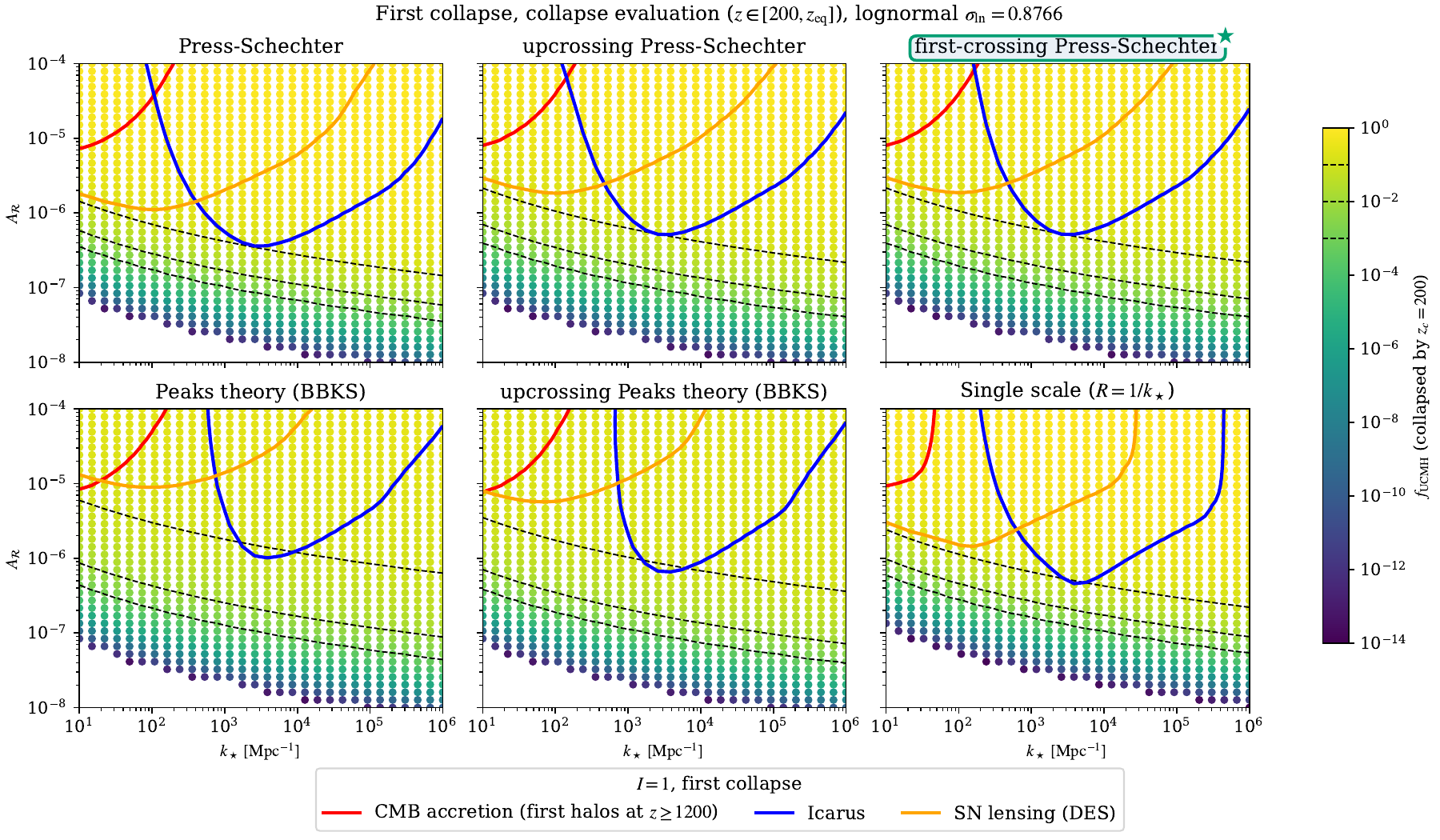}
\caption{Bounds on the amplitude $A_\mathcal{R}$ and peak scale $k_\star$ of the fiducial log-normal power spectrum, Eq.~\eqref{eq:lognormal_ps} with $\sigma_{\ln} = 0.8766$, from UCMHs counted in the different statistical frameworks: Press-Schechter, upcrossing and first-crossing Press-Schechter (top); fixed-scale and upcrossing peaks theory (BBKS), and the single- scale estimate at $R = 1/k_\star$ (bottom). The colour scale shows $f_{\rm UCMH}$, the DM fraction collapsed by $z_c^{\rm min} = 200$, with black dashed contours at $f_{\rm UCMH} = 10^{-3}, 10^{-2}, 10^{-1}$. The bounds are evaluated using the first-collapse method described in Sec.~\ref{subsec:first_collapse}, using Eq.~\eqref{eq:I_star}, where $f_{\max}$ is the limit on the DM fraction in UCMHs from CMB accretion~\cite{Croon:2024rmw} (red; first halos at $z_+ \ge 1200$ only), the Icarus caustic crossing~\cite{Croon:2025yfj}  (blue) and supernova microlensing in DES~\cite{Croon:2026uqm} (orange) . The excursion set (not shown) follows first-crossing Press-Schechter closely. PBHs are neglected at these amplitudes. }
\label{fig:powerspctrum_scan_bounds}
\end{figure}

We next compare the DM subfractions and constraints on the primordial power spectrum resulting from the first-collapse prescription of Sec.~\ref{subsec:first_collapse}, calculated through the different counting prescriptions described in Sec.~\ref{subsec:massfunc}. In this comparison we always evaluate the density field at the collapse redshift, and we adopt a fixed minimal collapse redshift $z_c^{\rm min}=200$. Where relevant, we impose the PBH criterion $\delta_{\chi,R} < \delta_{\chi,\max}$ at horizon entry. We smooth with a real-space top hat, but adopt Gaussian smoothing to determine the spectral moments $\sigma_1$ and $\sigma_2$ for the identification of peaks. In Fig.~\ref{fig:powerspctrum_scan_bounds} we show the result of a scan over $A_{\mathcal{R}}$ and $k_{\star}$ of our fiducial log-normal power spectrum. We find that the total DM fractions (indicated by the color scale, and dashed lines showing $f_{\rm UCMH} = 10^{-3}, 10^{-2}, 10^{-1}$) that are predicted in the different counting prescriptions are very similar, despite the rather different collapse treatments. At fixed $k_{\star}$ and $f_{\rm UCMH}$, the inferred amplitude of the primordial power spectrum typically varies only by a factor of a few between the different prescriptions.  This is in contrast with claims of strong model dependence in the literature. In more detail, we can see that the single-scale estimate employed throughout the UCMH literature is conservative compared to Press-Schechter-based counting methods, in the sense that it generally predicts a smaller UCMH DM fraction at fixed $A$ and $k_\star$. Interestingly, peaks theory also predicts a smaller $f_{\rm UCMH}$ at fixed power spectrum amplitude than Press-Schechter based counting methods, which is in contrast to results in the literature (e.g. \cite{Delos:2018ueo,DeLuca:2019qsy,Wu:2020ilx}).\footnote{We stress that this conclusion only holds true for the physically more accurate evaluation of the collapse criterium at $z_c$; the same scan with horizon mode evaluation reproduces the larger peaks theory abundances found in the literature. The difference arises because peaks theory assigns each peak the full mass of the smoothing sphere, whereas Press-Schechter counts only the (typically smaller) volume above threshold. At a fixed smoothing scale, peaks theory therefore predicts the larger abundance. Horizon-entry smoothing fixes this scale, since both methods are dominated by the maximum of the variance at $R\sim1/k_\star$. With collapse smoothing, the variance instead saturates at small $R$. Press-Schechter is dominated by this plateau, but peaks theory by larger $R$, where the reduced variance makes peaks rarer, canceling the larger mass assignment. }

For the power spectrum constraints in Fig.~\ref{fig:powerspctrum_scan_bounds}, we limit ourselves to those gravitational probes of UCMHs that give the strongest constraints, namely from CMB accretion (as in Ref.~\cite{Croon:2024rmw}), Icarus (as in Ref.~\cite{Croon:2025yfj}), and supernova microlensing (as in Ref.~\cite{Croon:2026uqm}). Each prescription provides its own rate of first collapses, from its collapsed fraction at every redshift between $z_{\rm eq}$ and $z_c^{\rm min}$, Eq.~\eqref{eq:amplitude_identity}. For the masses of the first halos we use the maxima of the Gaussian trajectory $\delta_\lambda$ (App.~\ref{app:first_collapse}) in all prescriptions: this is most accurate for first-crossing Press-Schechter, using the same Gaussian process for Press-Schechter and upcrossing, and an approximation for the peaks prescriptions. In the single-scale prescription all collapsed DM is in halos of mass $M(R=1/k_\star)$, and the fraction that newly collapses at each redshift is evaluated at its own $z_+$. Every first halo is evaluated at $z_+$, Eq.~\eqref{eq:zfplus}, against the $f_{\max}(M,z)$ of each observable for the $\rho\propto r^{-3/2}$ profile, and each observable is tested separately: a point is excluded if ${\cal I}>1$, Eq.~\eqref{eq:I_star}, for that observable alone. For CMB accretion we only count halos with $z_+\geq1200$. We perform this calculation using the interface between {\tt ucmhcalc} and {\tt EDObounds}~\cite{Croon:2024jhd}, as described in Appendix~\ref{app:code}. As expected from the abundances, also the constraints are remarkably stable against changes in counting statistics, a statement which crucially relies on the first collapse prescription being used. The Icarus constraint (where the first-crossing Press-Schechter constraint matches the same constraint in the left panel of Fig.~\ref{fig:boundshistories}), for example, is always strongest close to the $f_{\rm UCMH}=10^{-1}$ contour. Press-Schechter, with its larger collapsed fraction, gives as expected a slightly stronger and wider constraint, and peaks theory, with its smaller collapsed fraction, a slightly weaker and narrower one.\footnote{Note that for a monochromatic, point-like population with $10^{-5} \lesssim M /M_{\odot} \lesssim 1$ the Icarus constraint would lie below the $f_{\rm DM}= 10^{-1}$ line; the extended mass function and finite size of UCMHs weaken this, as they imply that the entire population may not be constrainable. }

\begin{figure}[t]
    \centering
    \includegraphics[width=1\linewidth]{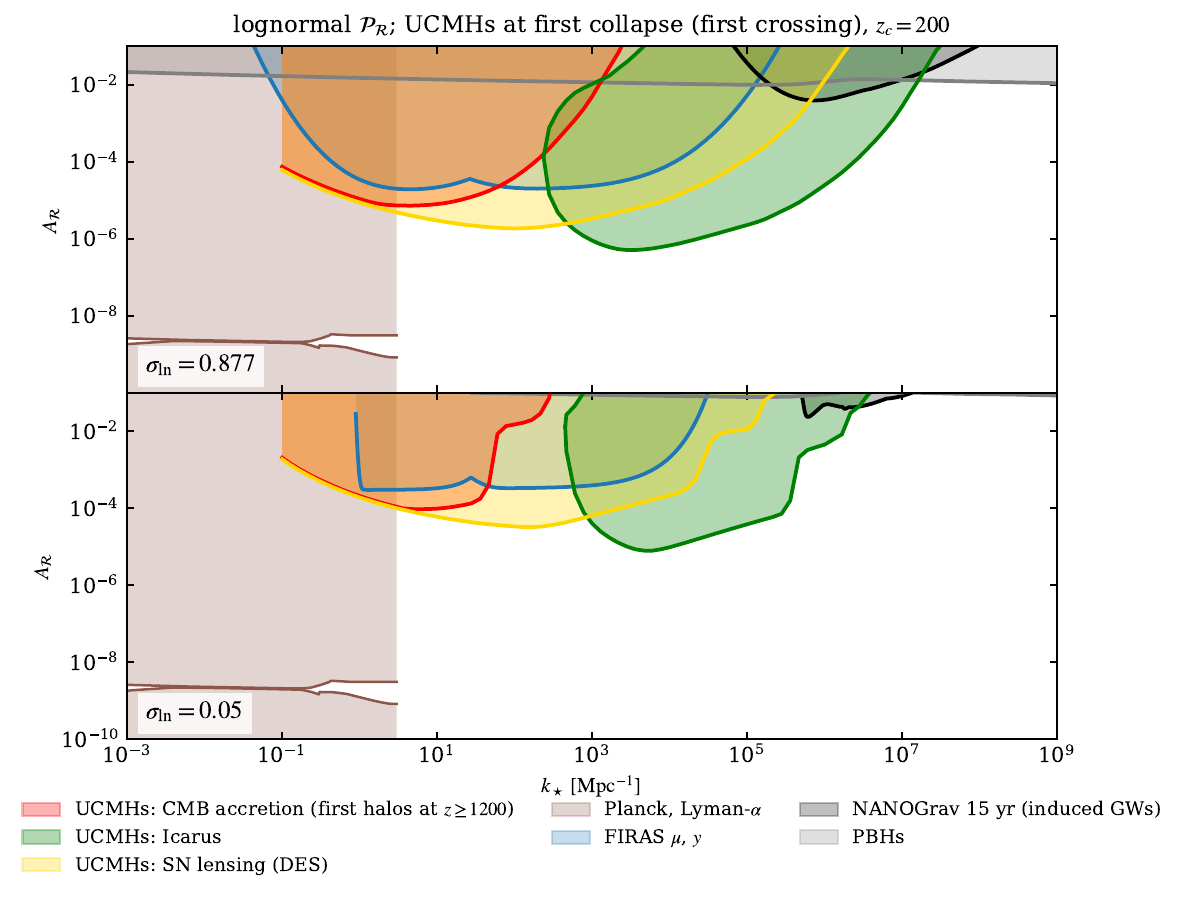}
    \caption{Comparison of UCMH and complementary constraints on the peak amplitude of a lognormal primordial power spectrum with $\sigma_{\ln}=0.877$ (top) and $\sigma_{\ln}=0.05$ (bottom) in the first crossings prescription that we recommend here. UCMH constraints assume $z_c^{\rm min}=200$, except for CMB accretion ($z_c^{\rm min}=1200$). The UCMH bounds are compared with those from CMB and Lyman-$\alpha$ observations~\cite{Planck:2018jri,Fernandez:2023grg,Green:2020jor}, spectral distortions~\cite{Fixsen:1996nj,Chluba:2015bqa}, PTA~\cite{NANOGrav:2023hvm,Ananda:2006af,Baumann:2007zm,Kohri:2018awv} and PBHs~\cite{Green:2020jor,Macho:2000nvd,Niikura:2019kqi,Oguri:2017ock,Zumalacarregui:2017qqd,Kavanagh:2018ggo,LIGOScientific:2019kan,Chen:2019irf,Brandt:2016aco,Monroy_Rodr_guez_2014,Serpico:2020ehh,Hektor:2018qqw,Manshanden:2018tze,Lu:2020bmd}. Shaded regions are excluded. }
    \label{fig:comparison_with_other_constraints}
\end{figure}

These constraints can be compared with complementary bounds on the primordial power spectrum from Planck CMB anisotropy measurements and Lyman-$\alpha$ forest observations~\cite{Planck:2018jri,Fernandez:2023grg,Green:2020jor}, CMB spectral distortions~\cite{Chluba:2015bqa}, and scalar-induced gravitational waves constrained by pulsar timing arrays~\cite{Ananda:2006af,Baumann:2007zm,Kohri:2018awv}. For spectral distortions, we adopt the COBE/FIRAS $2\sigma$ limits $|\mu|<9\times10^{-5}$ and $|y|<1.5\times10^{-5}$~\cite{Fixsen:1996nj}. For gravitational waves, we require the predicted signal not to exceed the NANOGrav 15-year observations~\cite{NANOGrav:2023hvm} at 99\% confidence level in either frequency bin. We also include constraints from primordial black hole formation as compiled in Ref.~\cite{Carr:2020gox}. We present the comparison of those bounds between our two fiducial choices of a narrow and broad primordial power spectrum obtained with first-crossing Press-Schechter in Fig.~\ref{fig:comparison_with_other_constraints}. For the broad power spectrum, the excluded regions tend to be more extended and, in some cases, more inclined towards smaller $k$. The latter occurs as increasing the amplitude shifts the peak of the halo mass distribution outside the constrained mass range, as for Icarus. For the narrow spectrum, the step-like features along the low-$k$ edges of the UCMH bounds are an artefact of the Fourier-space oscillations of the real-space top-hat window, which a broad spectrum averages out. This figure demonstrates that UCMH and complementary bounds on the power spectrum provide much stronger constraints on the primordial power spectrum than PBHs, over a large range of scales reaching up to almost $k\sim10^7\,{\rm Mpc}^{-1}$. Turning this around, it is very challenging to produce PBHs at these scales (corresponding to PBH masses above $M_{\rm PBH}\sim 0.05\,M_\odot$) in even tiny abundances without violating these constraints. Notably, this conclusion is to a very large degree independent of the shape of the power spectrum.

\section{{Implications of non-Gaussianity}}
\label{sec:nG}

So far, we have only considered Gaussian primordial fluctuations. Non-Gaussianity can significantly modify the abundance of collapsed objects by changing the tails of the density distribution. This effect has been widely studied in the context of PBHs, where even small departures from Gaussianity can strongly affect their exponentially suppressed abundance~\cite{Bullock:1996at,Ivanov:1997ia,Green:1997sz,Byrnes:2012yx}. However, modifications to the high-density tail relevant for PBH formation will generally also affect the smaller overdensities responsible for UCMHs. The abundance of both populations has previously been considered as a probe of primordial non-Gaussianity~\cite{Shandera:2012ke}. Here, we revisit this connection and quantify the relative importance of UCMHs with respect to PBHs, by comparing the fractions of DM produced in both populations.

Explicitly exploring all different parametrisations of primordial non-Gaussianity considered in the literature, including local-type non-Gaussianities~\cite{Byrnes:2012yx,Young:2013oia}, cumulant expansions~\cite{Shandera:2012ke} and non-perturbative modifications to the tails of the PDF~\cite{Ezquiaga:2019ftu,Gow:2022jfb}, is beyond the scope of this article. For illustration we thus restrict ourselves here to adopting the generalised Gaussian distribution considered in Refs.~\cite{Nakama:2016gzw,Nakama:2016kfq,Nakama:2017xvq,Hooper:2023nnl,Dave:2026gsd} as a phenomenological benchmark. It extends the usual Gaussian case in a straightforward manner through a single additional parameter, $n$, via
\begin{equation}
p_\delta^{(n)}(\delta)\equiv\frac{1}{2\sqrt{2}\sigma_0\Gamma(1+1/n)}\exp\left[-\left(\frac{|\delta|}{\sqrt{2}\sigma_0}\right)^n\right],
\label{eq:NGfamily}
\end{equation}
where $n=2$ recovers the Gaussian case. Here $\sigma_0$ is the scale parameter of the distribution and is related to the physical variance through
\begin{equation}
\sigma_\delta^2\equiv\langle\delta^2\rangle=\int_{-\infty}^{\infty}d\delta\,\delta^2p_\delta^{(n)}(\delta)=\frac{2\sigma_0^2\Gamma(1+3/n)}{3\Gamma(1+1/n)}\,.
\end{equation}
For $n=2$, this reduces to $\sigma_0=\sigma_\delta$. For $n\neq2$, $\sigma_0$ is instead fixed by matching the variance of the chosen non-Gaussian distribution to that predicted by the primordial power spectrum.

Furthermore, in order to compare the UCMH constraints with those from PBHs, we will for simplicity use a monochromatic power spectrum in a single-scale Press-Schechter prescription, which leads to a monochromatic formation of both PBHs and UCMHs, as we will show below.\footnote{Ideally, one would employ a physically better motivated extended power spectrum and first-crossing statistics for both populations, as motivated previously in the text. However, extending this formalism to non-Gaussian fluctuations requires additional assumptions about unequal-scale correlations~\cite{DeSimone:2011dn,Musso:2013pja}, which are not specified by our choice of PDF. We therefore restrict ourselves to single-scale statistics for this comparison, but note that going beyond this would be an interesting future direction. } We thus take the  power spectrum to be
\begin{equation}
\mathcal{P}_{\mathcal R}(k)=A_{\mathcal R}\,k\,\delta_D(k-k_R)\,,
\end{equation}
such that the integrated curvature variance is simply $A_{\mathcal R}=\sigma_{\mathcal R}^2$. It is then straightforward to obtain the probabilities of collapse of both PBHs and UCMHs:
\begin{itemize}
    \item \textbf{PBHs}: The variance of the comoving density contrast at horizon entry during radiation domination is approximately
    \begin{equation}
        \sigma_{\delta,{\rm PBH}}^2\simeq\frac{16}{81}A_{\mathcal R}\,,
        \label{eq:sigma_pbh_ng}
    \end{equation}
    and the single scale Press-Schechter probability of collapse is
    \begin{equation}
        \beta_{\rm PBH}=2\int_{\delta_{c,{\rm PBH}}}^{\infty}p_\delta^{(n)}(\delta)\,d\delta\,,
    \end{equation}
    with $\delta_{c,{\rm PBH}}=0.414$~\cite{Harada:2013epa}. Given a scale $R$, the collapse of a perturbation into a PBH produces an object with a mass of order the horizon mass,
\begin{equation}
M_{\rm PBH}\simeq0.2\times\frac{4\pi}{3}\left[\rho H^{-3}\right]_{aH=1/R}\,,
\label{eq:MPBH_observational}
\end{equation}
where the prefactor of $\simeq0.2$ accounts for the efficiency of the collapse~\cite{Carr:1975qj}. The present-day PBH fraction corresponding to a monochromatic probability of collapse $\beta_{\rm PBH}$ is therefore
\begin{equation}
f_{\rm PBH}(M_{\rm PBH})\simeq0.2\times\beta_{\rm PBH}(M_{\rm PBH})\frac{\Omega_m}{\Omega_\chi}\frac{T_H(M_{\rm PBH})}{T_{\rm eq}}.
\label{eq:fbh_relation}
\end{equation}

    \item \textbf{UCMHs}:    Following Refs.~\cite{Bringmann:2011ut,Bringmann:2025cht}, but replacing the locally flat curvature power spectrum by the monochromatic spectrum above, the horizon-entry variance\footnote{In the monochromatic single-scale limit, the collapse- and horizon-entry formulations are equivalent. We therefore work at horizon entry, which also allows for a direct comparison with PBH formation. } becomes
    \begin{equation}
        \sigma_{\chi,H}^2=\frac{1}{9}A_{\mathcal R}\,W^2(1)T_\chi^2\left(\frac{1}{\sqrt{3}}\right)\simeq0.09A_{\mathcal R}.
    \end{equation}
    The corresponding Press-Schechter probability of collapse is
    \begin{equation}
        \beta_{\rm UCMH}(k,z_c)=2\int_{\delta_{\chi,\min}(k,z_c)}^{\delta_{\chi,\max}}p_\delta^{(n)}(\delta)\,d\delta,
    \end{equation}
    where $\delta_{\chi,\max}=\delta_{c,{\rm PBH}}\sigma_{\chi,H}/\sigma_{\delta,{\rm PBH}}\approx 0.25$ and the minimum horizon-entry overdensity required for collapse by $z_c$ is given in Eq.~\eqref{eq:dmin}. Once part of the DM has collapsed into PBHs, it is no longer available to form UCMHs. The correspondingly PBH-corrected UCMH DM fraction is therefore
\begin{equation}
f_{\rm UCMH}(M_{\rm UCMH})\simeq\beta_{\rm UCMH}(M_{\rm UCMH})\left(1-f_{\rm PBH}(M_{\rm PBH})\right).
\label{eq:fucmh_relation}
\end{equation}
\end{itemize}

\begin{figure}[t]
    \centering
    \includegraphics[width=1\linewidth]{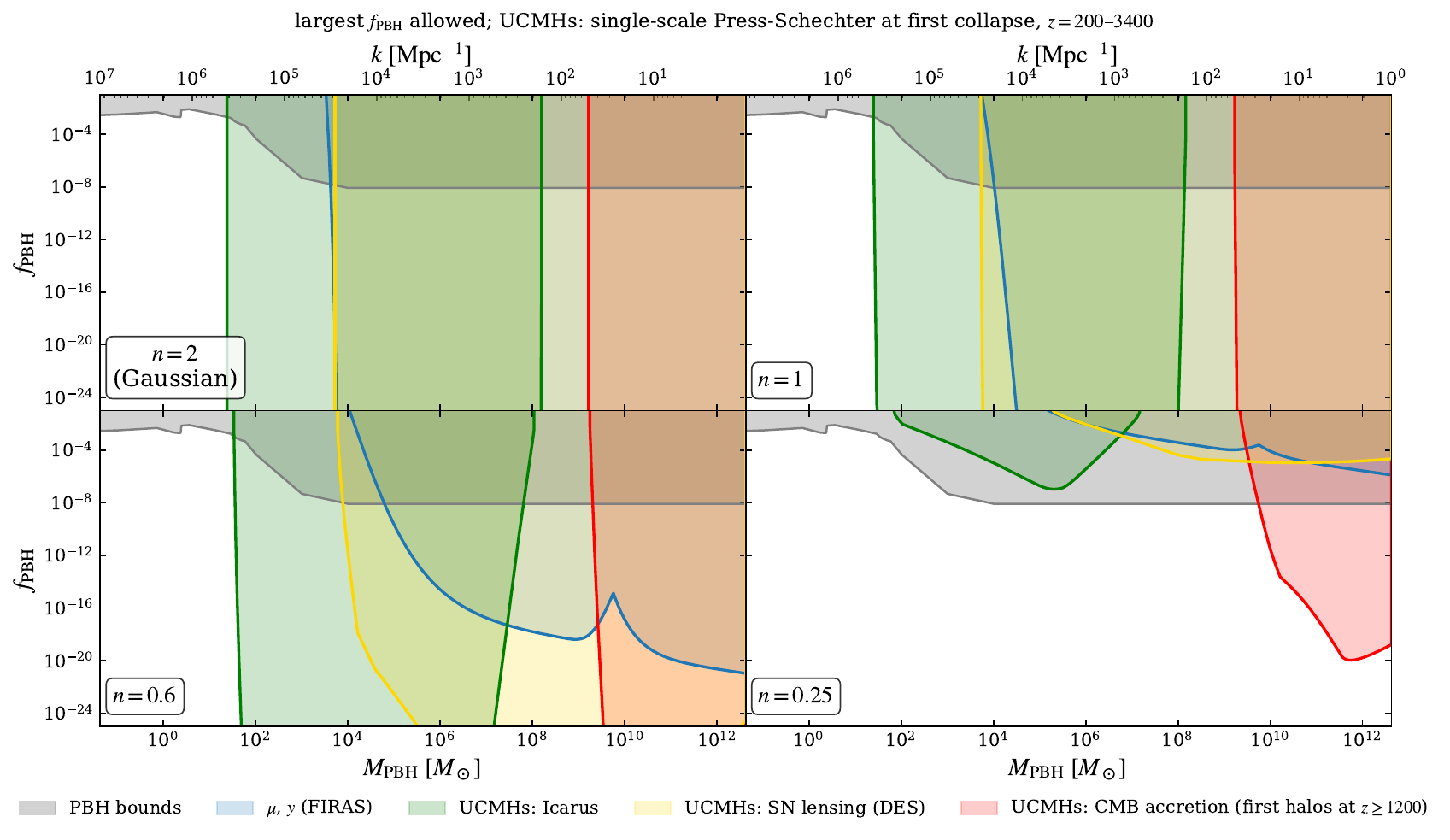}
  \caption{UCMHs and COBE/FIRAS $\mu$- and $y$-distortion constraints recast as bounds on the abundance of primordially formed PBHs, assuming a monochromatic power spectrum with a non-Gaussian probability distribution as parameterized by Eq.~\eqref{eq:NGfamily}. $n=2$ corresponds to the Gaussian case. We separately show UCMH bounds from CMB accretion~\cite{Croon:2024rmw}, Icarus~\cite{Croon:2025yfj}, and supernova microlensing~\cite{Croon:2026uqm}. The gray area, for comparison, shows the corresponding observational constraints on a monochromatic PBH distribution, as compiled in Refs.~\cite{Green:2020jor,Macho:2000nvd,Niikura:2019kqi,Oguri:2017ock,Zumalacarregui:2017qqd,Kavanagh:2018ggo,LIGOScientific:2019kan,Chen:2019irf,Brandt:2016aco,Monroy_Rodr_guez_2014,Serpico:2020ehh,Hektor:2018qqw,Manshanden:2018tze,Lu:2020bmd}. }
    \label{fig: pbh_vs_ucmh}
\end{figure}

To compare the two populations for different non-Gaussian distributions, we extend the analysis of Ref.~\cite{Hooper:2023nnl}, where the authors evaluate the largest PBH abundances compatible with the COBE/FIRAS limits on $\mu$- and $y$-type spectral distortions~\cite{Fixsen:1996nj,Chluba:2015bqa}. Here, we will first calculate the power spectrum constraints from spectral distortions and UCMHs based on Eq.~\eqref{eq:fucmh_relation}, and then calculate what is the equivalent $f_{\rm PBH}$ at those limits. This allows us to directly translate spectral distortion and UCMH bounds to $f_{\rm PBH}$ constraints, based on the same underlying power spectrum with its non-Gaussian statistics. For the spectral distortions, we follow the same procedure as in Ref.~\cite{Chluba:2015bqa}, calculating $\mu$ and $y$ distortions from a monochromatic curvature power spectrum and then applying the  COBE/FIRAS $2\sigma$ limits $|\mu|<9\times10^{-5}$ and $|y|<1.5\times10^{-5}$~\cite{Fixsen:1996nj}.

We show the result of this comparison in Fig.~\ref{fig: pbh_vs_ucmh}, for different choices of $n$. For distributions with enhanced high-density tails, $n<2$, the PBH abundance compatible with the spectral distortion constraints can be increased by many orders of magnitude, as also pointed out in Ref.~\cite{Hooper:2023nnl}. However, the same modification of the power spectrum generally also enhances the much less extreme fluctuations that collapse into UCMHs. As a result, obtaining an appreciable PBH abundance while simultaneously avoiding a large UCMH population is intrinsically much harder, and requires an extreme shape for the primordial probability distribution that is far away from the Gaussian case. To put this into perspective, for $n=0.25$ the probability of a fluctuation exceeding $5\sigma$ in $\delta$ is enhanced by approximately four orders of magnitude relative to the Gaussian case ($n=2$) at fixed variance. Within the family of non-Gaussian spectra considered here, Eq.~\eqref{eq:NGfamily}, the only other way of suppressing UCMHs sufficiently to avoid severely constraining $f_{\rm PBH}$ only becomes possible in the limit $f_{\rm PBH}\to1$, since the PBH population then removes most of the DM that would otherwise be available to form UCMHs. We conclude that our general take-home message from the discussion of Fig.~\ref{fig:comparison_with_other_constraints} extends to the case of non-Gaussianities: whenever a non-negligible population of PBHs is produced on the relevant scales, this will {\it generically} produce an even much larger population of UCMHs -- which is heavily constrained by various probes that only rest on the gravitational interactions of these objects. Unless one considers extreme versions of primordial non-Gaussianities, which are not typically expected in inflationary models~\cite{Ezquiaga:2019ftu,Hooper:2023nnl}, power spectrum constraints from CMB spectral distortions or UCMHs will thus generally by far dominate over those from PBHs.

\section{Conclusions}
\label{sec:conc}
In this work, we revisited the formation of ultracompact minihalos (UCMHs) and how robustly these objects can be used as probes of the primordial power spectrum. We have considered a large range of prescriptions for gravitational collapse that exist in the literature, applied them to the case of UCMHs and discussed in detail the physical validity of the underlying assumptions. In this context we pointed out an existing misconception as to when the respective collapse condition should be imposed. We also developed an improved method of how to turn the snapshot of the mass distribution at a given redshift $z$, which is what the standard prescriptions compute, into the present-day distribution of fully collapsed objects that is probed by, e.g., microlensing surveys. We summarised the various existing and newly proposed prescriptions in Fig.~\ref{fig:flowchart}, marking clearly our recommended procedure, and studied the impact of the different prescriptions on the predicted UCMH mass distribution throughout Sec.~\ref{sec:beta}. While we found that the expected mass distributions at a given redshift can depend quite strongly on the adopted collapse prescription, we demonstrated in Sec.~\ref{sec:constraints} that the resulting {\it integrated} abundance for a given primordial power spectrum is considerably more stable with respect to scheme variations. We stress that this conclusion crucially depends on adopting the corrected collapse prescription that we advocate here. Our main conclusion is that the constraints on the primordial power spectrum deriving from the non-observation of UCMHs in this regime must hence be considered very robust, severely restricting for example the formation of PBHs from the collapse of primordial curvature perturbations over a large range of length and mass scales.

Concretely, we considered in some detail various Press-Schechter methods, including improved up-crossing and first-crossing versions and thus beyond the wide-spread single-scale evaluation mode. We confronted this with excursion set and peak theory approaches, again exploring also more sophisticated variants of the collapse statistics that are closer to a physically realistic description. As previously pointed out, these methods can lead to apparently very different results for the predicted initial object distribution. What we demonstrated here, however,  is that this conclusion is, at least partially, the consequence of a misconception as to when the {\it collapse condition} should be evaluated: while for monochromatic power spectra one can re-express the condition for collapse well inside matter domination as a condition on the density perturbation at horizon entry during radiation domination, this common practice is no longer correct for the more realistic case of extended power spectra. Implementing the collapse condition correctly significantly reduces the scheme dependence of the initial mass functions, at least for abundances $f_{\rm UCMH}\lesssim10^{-1}$ (Figs.~\ref{fig:PScomp} and \ref{fig:BBKScomp}).

A second important observation that we made here is that it is not the initial mass functions that should be confronted with observations like microlensing, but the distribution of {\it actual} UCMHs today, with their characteristic mass-to-radius relation. The statistics of this population is related to the {\it first collapse} of these objects rather than a snapshot at a given redshift (conceptually illustrated in Fig.~\ref{fig:first_collapse_schematic}). We developed the mapping from the latter to the former in some detail (section~\ref{subsec:first_collapse} and appendix~\ref{app:first_collapse}), and demonstrated that a correct application of this prescription further reduces the intrinsic differences between the various collapse frameworks significantly (Fig.~\ref{fig:powerspctrum_scan_bounds}). We stress that we neglect objects collapsing at redshifts later than $z_c^{\rm min}=200$ in our analysis, making our constraints not only robust but also conservative. Lowering this lower redshift significantly, however, would require full numerical simulations to take into account the effects of gravitational encounters, merger events and tidal stripping.

Finally, the same primordial perturbations responsible for UCMH formation can also generate primordial black holes. Since PBHs require much larger overdensities, producing a significant PBH abundance {\it generically} also implies the presence of a large UCMH population. Avoiding this connection requires a very specific distribution of primordial perturbations, even when non-Gaussianity is allowed to enhance the high-density tail (as we discuss explicitly in Sec.~\ref{sec:nG}). UCMHs therefore provide an additional and reliable probe of the primordial power spectrum while extending sensitivity to primordial fluctuations well below the amplitudes required for PBH formation.

Alongside this work we release a public code  \texttt{ucmhcalc} with which we carried out the most important calculations presented here. This code allows the user to compute UCMH mass distributions for arbitrary primordial power spectra in a straightforward way, based on the different collapse frameworks considered here. For full flexibility, it is linked to \texttt{pbhstat}~\cite{Cole:2025tel} and \texttt{EDObounds}~\cite{Croon:2024jhd,Sevi2024EDObounds}; see Appendix~\ref{app:code} for a complete description of its capabilities, implementation, and usage. We expect the methods discussed in this work to be relevant not only for arbitrary primordial power spectra, but also for scenarios beyond inflation. For example, primordial first order phase transitions and cosmic string loop scenarios generate density perturbations that often are of isocurvature type and not necessarily Gaussian. While this modifies the transfer function and one-point statistics correspondingly, it leaves unchanged the counting problem that we discussed here at length.

\bigskip

\paragraph{Note added.}
While this work was in preparation, Ref.~\cite{Rudenko:2026rgl} appeared on the arXiv, which also calculates UCMH and PBH abundances for a given power spectrum. Its UCMH abundance follows the original (single-scale) prescription of Ref.~\cite{Bringmann:2011ut}. Our treatment goes beyond this by comparing the available counting prescriptions as well as evaluating the abundance both at horizon entry and at collapse. Moreover, our \texttt{ucmhcalc} confronts the predicted UCMH mass distributions directly with observational bounds through integration with \texttt{EDOBounds}.

\acknowledgments

The authors thank R. Sheth for helpful discussions. DC is supported by the STFC under Grant No.~ST/X000745/1 and ST/X003167/1. SSM is supported by funds provided by the Center for Particle Cosmology at the University of Pennsylvania. TB gratefully acknowledges support through a FRIPRO grant of the Norwegian Research Council (project ID 353561 `DarkTurns'). TB further thanks the University of Canterbury for hospitality and support in the form of a Visiting Erskine Fellowship. The authors acknowledge the use of ChatGPT (Astra) and Claude (Opus) for assistance with code development/review, plotting, and suggestions for improving the clarity of the manuscript.

\appendix

\section{Collapse frameworks}
\label{app:collapse}

In this Appendix, we review the main approaches to calculate the abundance of gravitationally collapsed objects from an initial spectrum of curvature perturbations, in the form in which they are implemented in our numerical computations and \texttt{ucmhcalc}. We first review our notation for the smoothed density field. All expressions are written such that they hold for both evaluation schemes described in Sec.~\ref{subsec:collapse_thresholds}: at collapse time, which we advocate and which is the default in \texttt{ucmhcalc}, and at horizon entry, which has been the common choice in the literature.

\paragraph{Smoothing window.}
The smoothed density contrast is $\delta_{X,R}(\mathbf x)=\int d^3x'\,W_R(|\mathbf x-\mathbf x'|)\,\delta_X(\mathbf x')$, with $X=\chi$ for CDM and $X=r$ for radiation, where the real-space window $W_R(r)$ is normalised to $\int d^3x\,W_R(|\mathbf x|)=1$. With the Fourier convention of Eq.~\eqref{eq:powerspectrumdef}, smoothing is a product in Fourier space, $\delta_{X,R}(\mathbf k)=W(kR)\,\delta_X(\mathbf k)$, with $W(kR)=\int d^3x\,e^{-i\mathbf k\cdot\mathbf x}\,W_R(|\mathbf x|)$ and $W(0)=1$; this gives Eq.~\eqref{eq:spectral_moments_general}. Most of the time, we will be concerned with smoothened density contrast of the DM fluid, and thus often use $\delta_R\equiv\delta_{\chi,R}$ for ease of notation. The two most commonly adopted choices are the Gaussian and the real-space top hat, $W_R(r)=e^{-r^2/R^2}/(\pi^{3/2}R^3)$ and $W_R(r)=3\,\Theta(R-r)/(4\pi R^3)$, for which
\begin{align}
  W_{\rm G}(x)
  &=
  \exp\left(-\frac{x^2}{4}\right),
  \label{eq:gaussian_window}
  \\
  W_{\rm TH}(x)
  &=
  3\frac{\sin x - x\cos x}{x^3}.
  \label{eq:tophat_window}
\end{align}
The Gaussian filter is convenient for peaks theory, which needs the higher moments $\sigma_1$ and $\sigma_2$: its exponential fall-off keeps these finite for any power spectrum, whereas the variance $\sigma_0$ is finite for either window. The real-space top-hat filter is more closely tied to the theory of spherical collapse of a region of uniform density in real space, which is what we assume in this work. Although its relatively slow Fourier-space fall-off can render the higher spectral moments UV sensitive for sufficiently broad spectra, for the lognormal power spectra adopted here all moments entering the peaks calculation are finite. The choice affects the variance, the correlations between neighbouring smoothing scales, and the inferred abundance (see e.g.~Ref.~\cite{Young:2019osy} and Sec.~\ref{subsec:smoothing}).

\paragraph{Transfer kernels.}
The {\it transfer kernel} $\mathcal{K}_X(k,z)$ for a species $X$ is by definition determined through the relation between its density contrast and the primordial curvature perturbations. During radiation domination, and adopting total matter gauge, this relation takes the form~\cite{Bringmann:2011ut}
\begin{equation}
 \mathcal{K}_X(k,z) \equiv  \delta_X(\mathbf{k},z)/\mathcal R(\mathbf{k}) =N_X\theta^2T_X(\theta)\,,
  \label{eq:radiation_density_transfer}
\end{equation}
where $\theta={k}/{(\sqrt{3}\,aH)}$, $N_r=4/3$ for radiation and $N_\chi=1$ for cold DM (which follows from adiabaticity, $N_\chi=\tfrac34N_r$). In practice, $N_\chi$ drops out of all UCMH statistics, since the smoothed field and the collapse barrier below are both proportional to it. The corresponding transfer functions are given by
\begin{equation}
  T_r(\theta)=\frac{3}{\theta}j_1(\theta),\qquad T_\chi(\theta)=\frac{6}{\theta^2}\left[\ln\theta+\gamma_{\rm E}-\frac{1}{2}-\operatorname{Ci}(\theta)+\frac{1}{2}j_0(\theta)\right].
  \label{eq:radiation_era_transfer_functions}
\end{equation}
Here, $\gamma_E$ is the Euler-Mascheroni constant, Ci is the cosine integral function and $j_{0,1}$ are spherical Bessel functions of the first kind. At horizon entry of the scale $R$, $a(z_R)H(z_R)=1/R$, the corresponding density transfer kernel is therefore
\begin{equation}
  \mathcal{K}_{X,H}(k;R)\equiv\mathcal{K}_X(k,z_R)=\frac{N_X}{3}(kR)^2T_X\left(\frac{kR}{\sqrt{3}}\right).
  \label{eq:horizon_density_kernel}
\end{equation}

At collapse time, every mode is instead grown linearly from its horizon entry to the common redshift $z_c$, so one also needs to take into account how the transfer kernel changes through the transition into matter domination. A mode $k$ reaches the spherical-collapse threshold $\delta_c\simeq1.68$ of Eq.~\eqref{eq:1.68} by $z_c$ if its horizon-entry amplitude exceeds
{\begin{equation}
\begin{split}
\delta_{\chi,\min}(k,z_c)
&=
\frac{\delta_c\,T_\chi(1/\sqrt3)}
{18\left[\left(\ln\dfrac{\sqrt{2/3}\,k}{k_{\rm eq}}+\gamma_E-\dfrac12+C\right)D_1(y_c)-D_2(y_c)\right]}\,, \\ & \text{where }
y_c \equiv\frac{a(z_c)}{a_{\rm eq}}=\frac{1+z_{\rm eq}}{1+z_c}\,.
\end{split}
\label{eq:dmin}
\end{equation}
The numerator is the horizon-entry amplitude per unit $\mathcal R$ of the radiation-era solution, $\theta^2T_\chi(\theta)$ at $\theta=1/\sqrt3$, times $\delta_c$. Deep inside the horizon this solution grows as $\theta^2T_\chi(\theta)\to6\,[\ln\theta+\gamma_E-1/2]$, and the denominator continues it through equality with the solutions of the M\'esz\'aros equation for non-clustering baryons~\cite{Hu:1995en},
\begin{equation}
\begin{split}
D_1(y)&={}_2F_1\!\left(a_+,a_-;1;-y\right), \qquad \text{with } a_\pm=\frac{1\pm\sqrt{1+24 \Omega_{\rm CDM}/\Omega_m }}{4},\\
D_2(y)&=D_1(y)\int_y^\infty\frac{\mathrm{d}u}{u\sqrt{1+u}\,D_1^2(u)}, \\
C &=-2\gamma_E-\psi(a_+)-\psi(1-a_-),
\end{split}
\end{equation}
so that $D_2\to-\ln y+C$ for $y\to0$ is the decaying mode, and $k_{\rm eq}=a_{\rm eq}H_{\rm eq}$. On UCMH scales the baryons do not cluster before decoupling, nor after it below their Jeans scale. Therefore, the growing mode is $D_1\propto y^{0.90}$ after equality for $\Omega_{\rm CDM}/\Omega_m=0.84$, rather than $D_1=1+3y/2$ for $\Omega_{\rm CDM}/\Omega_m=1$. Eq.~\eqref{eq:dmin} holds for $k\gg k_{\rm eq}$.}\footnote{For $\Omega_{\rm CDM}/\Omega_m=1$ and $z_c\ll z_{\rm eq}$ it agrees to within a few per cent with the expression of Ref.~\cite{Bringmann:2011ut}, $\delta_{\chi,\min}=(a/t)^2|_{z_c}\,\tfrac29(3\pi/2)^{2/3}\,T_\chi(1/\sqrt3)/[k^2{\cal T}(\kappa)]$, if $t$ is the matter-dominated time $2/(3H)$; with $t$ from the full background including radiation, that expression underestimates the growth by 15\% at $z_c=200$ and by 48\% at $z_c=1000$.} Eq.~\eqref{eq:dmin} is Eq.~\eqref{eq:dmin_ratio} of the main text, with $\mathcal{K}_{\chi,H}$ from Eq.~\eqref{eq:horizon_density_kernel} at $kR=1$. Turning this equation around, the linear transfer from $\mathcal R$ to the CDM density contrast at $z_c$ is
\begin{equation}
  \mathcal{K}_\chi(k,z_c)
  =\delta_c\,\frac{\mathcal{K}_{\chi,H}(k;1/k)}{\delta_{\chi,\min}(k,z_c)}
  =6N_\chi\left[\left(\ln\frac{\sqrt{2/3}\,k}{k_{\rm eq}}+\gamma_E-\frac12+C\right)D_1(y_c)-D_2(y_c)\right],
  \label{eq:collapse_density_kernel}
\end{equation}
{which does not depend on $\delta_c$. For $z_c\le1000$ the decaying mode $D_2$ changes it by less than a percent, so $\mathcal{K}_\chi$ depends on $z_c$ only through the overall factor $D_1(y_c)$.}

\paragraph{Smoothed field and barrier.}
The smoothed CDM density contrast on which collapse is tested, $\delta_R\equiv\delta_{\chi,R}$, is linear in the curvature perturbation, $\delta_R(\mathbf k)=K(k,R)\,\mathcal R(\mathbf k)$. Its transfer kernel, $K$, is related to that of the un-smoothened field, $\mathcal K$, by
\begin{equation}
  K(k,R)=W(kR)\times
  \begin{cases}
    \mathcal{K}_\chi(k,z_c) & \text{for collapse time evaluation}\,,\\[2pt]
    \mathcal{K}_{\chi,H}(k;R) & \text{for horizon entry evaluation}\,.
  \end{cases}
  \label{eq:kernel_general}
\end{equation}
It enters in the spectral moments as
\begin{equation}
  \sigma_j^2(R)=\int d\ln k\,k^{2j}\,K^2(k,R)\,\mathcal P_{\mathcal R}(k)\,,\qquad j=0,1,2.
  \label{eq:horizon_spectral_moments}
\end{equation}
which evaluate to $\sigma^2_{\chi,j}(R,z_c)$ and $\sigma^2_{\chi,H,j}(R)\equiv\sigma^2_{\chi,j}(R,z_R)$ of Eq.~\eqref{eq:spectral_moments_general}, respectively. Collapse is tested against the barrier
\begin{equation}
  \delta_{\chi,\min}(R)\equiv
  \begin{cases}
    \delta_c & \text{for collapse time evaluation}\,,\\[2pt]
    \delta_{\chi,\min}(k=1/R,\,z_c) & \text{for horizon entry evaluation}\,,
  \end{cases}
  \label{eq:barrier_general}
\end{equation}
and we write $\nu_R\equiv\delta_{\chi,\min}(R)/\sigma_0(R)$ for the peak height (evaluated at the respective reference time). At collapse time, all smoothing scales are evaluated on the common time slice $z_c$, $K$ depends on $R$ only through the window, the barrier is constant, and only the ratio $\delta_R/\delta_c$ is physical. At horizon entry, each scale is evaluated at its own horizon-entry time, $z_c$ enters only through the barrier, and the transfer kernel also depends on $R$, which makes $\sigma_0^2(R)$ non-monotonic.

\subsection{Press-Schechter}
\label{app:PS}

The Press-Schechter prescription~\cite{Press:1973iz} uses only the one-point probability distribution of the smoothed density contrast, rather than its spatial structure or correlations between smoothing scales.  It estimates the fraction of regions associated with the scale $R$ that satisfy the collapse criterion, $\delta_R\geq\delta_{\chi,\min}(R)$. For perturbations following Gaussian statistics,
\begin{equation}
  \beta(R)
  =
  \int_{\delta_{\chi,\min}(R)}^\infty
  d\delta\,
  \frac{1}{\sqrt{2\pi}\,\sigma_0(R)}
  \exp\left[
    -\frac{\delta^2}{2\sigma_0^2(R)}
  \right]
  =\frac12\operatorname{erfc}\left(\frac{\nu_R}{\sqrt2}\right).
\label{eq:beta_definition}
\end{equation}
Regions that instead collapse into PBHs at horizon entry can be excluded by an additional upper threshold on the horizon-entry field, $\delta_{H,R}<\delta_{\chi,\max}$, so as not to count the same perturbation once as a PBH and again as a UCMH. As shown in the main text, cf.~section~\ref{sec:pbh_ucmh}, this changes $f_{\rm UCMH}$ by a relative amount $\lesssim\beta_{\rm PBH}$ wherever PBHs are not overproduced. We therefore do not impose such an upper threshold by default, and instead treat PBH overproduction as a separate constraint (see App.~\ref{app:critcollapse}).\footnote{At horizon entry, where the veto acts on the same field, it would give
\begin{equation}
  \beta(R)
  =
  \frac{1}{2}
  \left\{
  \operatorname{erfc}
  \left[
    \frac{\delta_{\chi,\min}(R)}
    {\sqrt{2}\,\sigma_{0}(R)}
  \right]
  -
  \operatorname{erfc}
  \left[
    \frac{\delta_{\chi,\max}}
    {\sqrt{2}\,\sigma_{0}(R)}
  \right]
  \right\},
  \label{eq:beta_ucmh}
\end{equation}
while at collapse time it requires the joint Gaussian distribution of $\delta_R$ and $\delta_{H,R}$. For the crossing statistics introduced further down in this Appendix, the veto needs to be imposed at the crossing scale. }

As also stressed in the main text, $\beta(R)$ is a scale-dependent tail probability, not yet a differential mass function. Converting it into one requires a prescription for perturbations that satisfy the collapse condition on several smoothing scales (the cloud-in-cloud problem). A simple prescription is
\begin{equation}
  \frac{df}{d\ln M}=c\left|\frac{d\beta}{d\ln M}\right|,
  \label{eq:ps_factor_two}
\end{equation}
with $c=2$ providing the exact prescription for Markovian walks and a constant barrier (App.~\ref{app:ES}): reflecting a walk about the barrier after its first crossing maps the walks that lie above the barrier on scale $R$ onto those that crossed on a larger scale and lie below it on $R$, so that both sets are equally probable~\cite{Bond:1990iw,Kushwaha:2025zpz}. At collapse time $\beta(R)$ increases towards small $R$ and we use $c=2$ for the cloud-in-cloud correction factor. At horizon entry $\beta(R)$ is single-peaked, so that $|d\beta/d\ln M|$ counts both of its flanks, and we use $c=1$.\footnote{At horizon entry each scale is evaluated on its own time slice. This implies that the walk is then non-Markovian even for a sharp-$k$ filter, and the reflection argument does not apply~\cite{Kushwaha:2025zpz,Auclair:2026kwf}.} In both cases the total abundance asymptotes to 1 at large amplitude $\sigma_0$.

Applying the Press-Schechter formalism to compute $f(M)$ also requires an explicit assignment $M=M(R)$. For UCMHs, a region of Lagrangian radius $R$ is assigned the CDM mass it encloses, possibly multiplied by a factor describing accretion after collapse :
\begin{equation}
  M_{\rm UCMH}(R)
  =
  f_{\rm acc}\,
  \max\!\left[1,\frac{1+z_c^{\rm min}}{1+z_{\rm stop}}\right]
  M_{\rm seed}(R),
  \qquad
  M_{\rm seed}(R)=\frac{4\pi}{3}\,\bar\rho_\chi R^3.
  \label{eq:ucmh_mass_mapping}
\end{equation}
Here $f_{\rm acc}$ parameterises the efficiency of accretion after collapse and $z_{\rm stop}$ the redshift at which it ends (which is distinct from the collapse redshift $z_c^{\rm min}$, which defines the population). Every region in the population has collapsed by $z_c^{\rm min}$, so the growth is counted from there, a lower limit for regions that collapse earlier; counting it from $z_{\rm eq}$ would repeat the linear growth up to $z_c^{\rm min}$ that the collapse threshold already contains. Refs.~\cite{Ricotti:2009bs,Bringmann:2011ut} count it from $z_{\rm eq}$ instead. By default we include no accretion.

PBHs instead form almost promptly at horizon re-entry, so the relevant mass scale is the horizon mass at that time, which during radiation domination scales as $R^2$. Following \texttt{pbhstat}, we write
\begin{equation}
  M_H(R)
  =
  M_{\rm eq}
  \left(
    \frac{R}{r_{\rm eq}}
  \right)^2,
  \label{eq:pbh_mass_mapping}
\end{equation}
with $M_{\rm eq}=2.8\times10^{17}M_\odot$ and $r_{\rm eq}=1/k_{\rm eq}$,\footnote{Since $M_H\propto R^2$ holds only deep in radiation domination, its normalisation is not exactly the horizon mass at equality: with $r_{\rm eq}=1/(a_{\rm eq}H_{\rm eq})$ and $M_{\rm eq}$ the total horizon mass at equality, the radiation-era horizon mass is $M_H=(M_{\rm eq}/\sqrt2)(R/r_{\rm eq})^2$. } and the PBH mass then follows from critical collapse as in Eq.~\eqref{eq:pbh_critical_scaling}.

\subsubsection{Upcrossing Press-Schechter}
\label{app:uPS}
Musso and Sheth~\cite{Musso:2012qk} constructed a minimal extension to Press-Schechter. This {\it upcrossing approximation} retains, at each smoothing scale, the joint statistics of the trajectory and its slope in scale. It requires only two additional spectral moments beyond $\sigma_0$, yet it yields a manifestly non-negative differential mass distribution, accommodates a scale-dependent barrier without modification, and requires no cloud-in-cloud correction factor.

One can parametrise the smoothing hierarchy by
\begin{equation}
  \lambda \equiv -\ln R \,,
  \qquad
  u(\lambda) \equiv \frac{\mathrm{d}\delta_{R}}{\mathrm{d}\lambda} \equiv \dot{\delta}_{R} \,,
  \label{eq:upcrossing_lambda}
\end{equation}
so that $\lambda$ increases as the smoothing scale is reduced, in direct analogy with the Markovian construction of the excursion set theory, as we will see in App.~\ref{app:ES}. The slope $u(\lambda)$ is again linear in $\mathcal R$, with kernel
\begin{equation}
  \dot K(k,R)\equiv
  \frac{\mathrm d K}{\mathrm d \lambda}
  =
  \begin{cases}
    -W'(kR)\,\mathcal{K}_\chi(k,z_c) & \text{for collapse time evaluation},\\[4pt]
    -\dfrac{\mathrm d}{\mathrm d\ln x}\Big[W(x)\,\mathcal{K}_{\chi,H}(x)\Big]_{x=kR} & \text{for horizon entry evaluation},
  \end{cases}
  \label{eq:upcrossing_kernel}
\end{equation}
where $W'\equiv\mathrm dW/\mathrm d\ln x$, and we used that $\mathcal{K}_{\chi,H}(k;R)$ depends on $k$ and $R$ only through $x\equiv kR$. In both evaluation schemes $K$ depends on $R$ only through $x$, so that on a log-uniform grid all moments below are discrete correlations with a fixed kernel (as implemented in \texttt{ucmhcalc}, see App.~\ref{app:code}). The two moments needed in addition to $\sigma_0$ are
\begin{align}
  \Sigma_{\delta u}(R) &\equiv \langle \delta_{R}\, u \rangle
    = \int\! \mathrm{d}\ln k \; \mathcal{P}_\mathcal{R}(k)\,
      K(k,R)\,\dot K(k,R) = \frac{1}{2}\,
             \frac{\mathrm{d}\sigma^2_{0}}{\mathrm{d}\lambda}\,,
  \label{eq:upcrossing_moments} \\
  \Sigma_{uu}(R) &\equiv \langle u^2 \rangle
    = \int\! \mathrm{d}\ln k \; \mathcal{P}_\mathcal{R}(k)\,
      \dot K^2(k,R)\,.
  \nonumber
\end{align}
At horizon entry, $\dot K$ contains the $R$-dependence of the transfer kernel as well as that of the window function. This is a direct consequence of evaluating each smoothing scale at its own horizon-entry time, which is also what renders the walk strongly non-Markovian and $\sigma^2_{0}(R)$ non-monotonic. At collapse time, only the window depends on $R$. We note that $\Sigma_{uu}$ diverges for a sharp-$k$ filter: the upcrossing construction presupposes a trajectory that is differentiable in $\lambda$, and is therefore defined only for the smooth, physically motivated filters of Eqs.~(\ref{eq:gaussian_window},~\ref{eq:tophat_window}).  The Markovian sharp-$k$ walk of App.~\ref{app:ES}, for which the Press-Schechter factor of two in Eq.~\eqref{eq:ps_factor_two} is exact, sits at the opposite extreme.

An upcrossing occurs when $\delta_{R}=\delta_{\chi,\min}(R)$ with $u>\dot\delta_{\chi,\min}\equiv\mathrm d\delta_{\chi,\min}/\mathrm d\lambda$, which vanishes in the collapse evaluation (the barrier is a constant) and is negative in horizon evaluation. The rate at which trajectories enter the collapse domain per unit $\lambda$ is the flux of the joint distribution through the barrier,
\begin{equation}
  \frac{\mathrm{d}f_{\rm up}}{\mathrm{d}\lambda}
   = \int_{\dot\delta_{\chi,\min}}^{\infty}\!\mathrm{d}u \;
     \big(u - \dot\delta_{\chi,\min}\big)\,
     p\big(\delta_{R} = \delta_{\chi,\min},\, u\big) \,,
  \label{eq:upcrossing_flux}
\end{equation}
where $p(\delta,u)$ is the bivariate Gaussian specified by $\sigma^2_{0}$ and Eq.~\eqref{eq:upcrossing_moments}. Introducing the scale-correlation parameter
\begin{equation}
  \gamma_u(R) \equiv
    \frac{\Sigma_{\delta u}}{\sigma_{0}\sqrt{\Sigma_{uu}}}
    \in [-1,1] \,,
\end{equation}
the conditional distribution $p(u\,|\,\delta_{\chi,\min})$ of $u$ at $\delta_{R}=\delta_{\chi,\min}$ is Gaussian with mean and variance
\begin{equation}
  \mu = \gamma_u \sqrt{\Sigma_{uu}}\;\nu ,
  \qquad
  \sigma_{u | \delta}^2 = \Sigma_{uu} \left(1 - \gamma_u^2\right) ,
\end{equation}
and Eq.~\eqref{eq:upcrossing_flux} can be evaluated in closed form (using here the parametrisation of \cite{Musso:2019zmr}),
\begin{equation}
  \frac{\mathrm{d}f_{\rm up}}{\mathrm{d}\lambda}
   = \frac{e^{-\nu^2/2}}{\sqrt{2\pi}\;\sigma_{0}}\;
     \sigma_{u | \delta}  \Big[\, e^{-y^2/2}/\sqrt{2\pi} - y\,  \tfrac{1}{2}\operatorname{erfc}(y/\sqrt{2}) \,\Big] ,
  \qquad
  y \equiv \frac{\dot\delta_{\chi,\min} - \mu}{\sigma_{u | \delta}} \,.
  \label{eq:upcrossing_rate}
\end{equation}
The bracket is positive definite and monotonically decreasing in $y$; in the deterministic limit $\sigma_{u | \delta} \to 0$ it reduces to $(\mu - \dot\delta_{\chi,\min})^{+}/\sigma_{u | \delta}$, so that Eq.~\eqref{eq:upcrossing_rate} correctly returns a flux only where the mean trajectory climbs faster than the barrier.\footnote{When the variance $s(R)\equiv\sigma^2_{0}(R)$ is a monotonic function of smoothing scale (as is typically the case at collapse time) the result may equivalently be written in the form of Eq.~(5) of Musso and Sheth~\cite{Musso:2012qk}. Defining
\begin{equation}
 \beta(s)=\frac{\delta_{\chi,\min}}{\sqrt{s}},
 \qquad
 \beta_*(s)
 =-\beta\,\frac{\mathrm d\ln\beta}{\mathrm d\ln\sqrt{s}},
 \qquad
 \Gamma_{\rm MS}^2=\frac{\gamma_u^2}{1-\gamma_u^2},
\end{equation}
one obtains
\begin{equation}
 \frac{\mathrm df_{\rm up}}{\mathrm d\lambda}
 =
 \frac{\mathrm d\ln s}{\mathrm d\lambda}
 \frac{e^{-\beta^2/2}}{2\sqrt{2\pi}}\,
 \beta_*
 \left[
 \frac{1+\operatorname{erf}(\Gamma_{\rm MS}\beta_*/\sqrt{2})}{2}
 +
 \frac{e^{-\Gamma_{\rm MS}^2\beta_*^2/2}}
 {\sqrt{2\pi}\Gamma_{\rm MS}\beta_*}
 \right].
\end{equation}}

Using the scale-to-mass relation of Eq.~\eqref{eq:ucmh_mass_mapping}, the differential collapsed fraction is~\cite{Musso:2012qk}
\begin{equation}
  \frac{\mathrm{d}f_{\rm up}}{\mathrm{d}\ln M}
   = \left| \frac{\mathrm{d}\lambda}{\mathrm{d}\ln M} \right|
     \frac{\mathrm{d}f_{\rm up}}{\mathrm{d}\lambda}
   = \frac{1}{3}\,\frac{\mathrm{d}f_{\rm up}}{\mathrm{d}\lambda}\,.
  \label{eq:upcrossing_mass_function}
\end{equation}
The Jacobian is exactly $1/3$ (at least when neglecting accretion) because $M_{\rm UCMH}\propto R^3$ at fixed $f_{\rm acc}$ and $z_{\rm stop}$. If instead one were to assign each region the mass at its own collapse redshift, Eq.~\eqref{eq:ucmh_collapse_redshift}, the Jacobian would be modified accordingly.

In contrast to Ref.~\cite{Musso:2012qk}, we formulate the upcrossing rate in terms of the smoothing scale $R$ rather than the variance $\sigma_0^2(R)$. The two are equivalent where $\sigma_0^2(R)$ is monotonic, as is typically the case at collapse time. At horizon entry it is not: where $\mathrm d\sigma_0/\mathrm dR$ changes sign, an upcrossing defined with respect to increasing $\sigma_0$ corresponds to a downcrossing as $R$ is decreased. Working directly with $R$ preserves the physical ordering of the smoothing hierarchy.

\subsubsection{First crossing Press-Schechter}
\label{app:fcPS}

The upcrossing prescription of App.~\ref{app:uPS} counts every upcrossing of the collapse barrier, including those of trajectories that have previously crossed it. Musso and Sheth~\cite{Musso:2013pha} developed an improved approximation that accounts for these repeated crossings through an integral equation, without requiring the generation of complete excursion-set trajectories.

For Gaussian fluctuations, the probability of exceeding the barrier at a given scale is
\begin{equation}
  \beta_{>}(\lambda)
  \equiv
  {\rm P}\!\left[\delta_{R}\geq \delta_{\chi,\min}(R)\right]
  =
  \frac{1}{2}\operatorname{erfc}
  \left(\frac{\nu_\lambda}{\sqrt{2}}\right),
\end{equation}
i.e.\ $\beta(R)$ of Eq.~\eqref{eq:beta_definition}. Every trajectory that lies above the barrier at $\lambda$ must have crossed it for the first time at some $\Lambda\leq\lambda$, so
\begin{equation}
  \beta_{>}(\lambda)
  =
  \int_{\lambda_0}^{\lambda}\mathrm{d}\Lambda\,
  \frac{\mathrm{d}f_{\rm fc}}{\mathrm{d}\Lambda}
  Q_{\rm fc}(\lambda,\Lambda)\,,
  \label{eq:fc_integral}
\end{equation}
where ${\mathrm{d}f_{\rm fc}}/{\mathrm{d}\Lambda}$ is the first-crossing probability density per unit $\Lambda$, which we will reconstruct iteratively in the following. In \eqref{eq:fc_integral}, $\lambda_0$ is chosen sufficiently far into the large-scale regime that the probability of an earlier crossing is negligible, and
\begin{equation}
  Q_{\rm fc}(\lambda,\Lambda)
  \equiv
  {\rm P}\!\left[
  \delta_{R_\lambda}\geq \delta_{\chi,\min}(R_\lambda)
  \,\middle|\,
  \text{first crossing at }\Lambda
  \right],
\end{equation}
with $R_\lambda\equiv e^{-\lambda}$. Equation~\eqref{eq:fc_integral} is exact, but evaluating $Q_{\rm fc}$ generally requires knowledge of the full trajectory history.

Following Musso and Sheth~\cite{Musso:2013pha}, we approximate this conditional probability by requiring an upcrossing, rather than a first crossing, at the earlier scale $\Lambda$:
\begin{equation}
  Q_{\rm fc}(\lambda,\Lambda)
  \simeq Q_{\rm up}(\lambda,\Lambda)\,.
\end{equation}
The latter is obtained by conditioning on $\delta_{R_\Lambda}=\delta_{\chi,\min}(R_\Lambda)$ and weighting the distribution of slopes by their positive flux through the barrier,
\begin{align}
  Q_{\rm up}(\lambda,\Lambda)
  =
  \frac{
  \displaystyle
  \int_{\dot \delta_{\chi,\min}(R_\Lambda)}^\infty\!\mathrm{d}u\,
  [u-\dot \delta_{\chi,\min}(R_\Lambda)]\,
  p(u\,|\, \delta_{\chi,\min}(R_\Lambda))\,
  {\cal Q}(\lambda\,|\,\Lambda,u)
  }{
  \displaystyle
  \int_{\dot \delta_{\chi,\min}(R_\Lambda)}^\infty\!\mathrm{d}u\,
  [u-\dot \delta_{\chi,\min}(R_\Lambda)]\,
  p(u\,|\, \delta_{\chi,\min}(R_\Lambda))
  }\,,
  \label{eq:fc_upcross_kernel}
\end{align}
with
\begin{equation}
  {\cal Q}(\lambda\,|\,\Lambda,u)
  \equiv
  {\rm P}\!\left[
  \delta_{R_\lambda}\geq \delta_{\chi,\min}(R_\lambda)
  \,\middle|\,
  \delta_{R_\Lambda}=\delta_{\chi,\min}(R_\Lambda),\,
  u(\Lambda)=u
  \right].
\end{equation}

Here $p(u\,|\, \delta_{\chi,\min}(R_\Lambda))$ is the Gaussian conditional slope distribution already specified in App.~\ref{app:uPS} with mean $\mu$ and variance $\sigma_{u|\delta}^2$ evaluated at $R_\Lambda$. The additional information required is therefore the correlation between the density contrast at $\lambda$ and its height and slope at the earlier scale $\Lambda$.

The two-scale covariances are
\begin{align}
  C(\lambda,\Lambda)
  &\equiv
  \left\langle
    \delta_{R_\lambda}
    \delta_{R_\Lambda}
  \right\rangle
  =
  \int\mathrm{d}\ln k\,
  \mathcal P_{\mathcal R}(k)\,
  K(k,R_\lambda)\,K(k,R_\Lambda)\,,
  \nonumber\\
  D(\lambda,\Lambda)
  &\equiv
  \left\langle
    \delta_{R_\lambda}u(\Lambda)
  \right\rangle
  =
  \int\mathrm{d}\ln k\,
  \mathcal P_{\mathcal R}(k)\,
  K(k,R_\lambda)\,\dot K(k,R_\Lambda)\,,
  \label{eq:fc_covariances}
\end{align}
with the kernels of Eqs.~\eqref{eq:kernel_general} and~\eqref{eq:upcrossing_kernel}. At equal scales, these reduce to $C(\Lambda,\Lambda)=\sigma_{0}^2$ and $D(\Lambda,\Lambda)=\Sigma_{\delta u}$.

Since the three variables $\delta_{R_\lambda}$, $\delta_{R_\Lambda}$, and $u(\Lambda)$ are jointly Gaussian, the conditional probability ${\cal Q}$ is again a Gaussian upper tail. Defining
\begin{equation}
  \mathbf S_\Lambda =
  \begin{pmatrix}
    \sigma_{0}^2(R_\Lambda)
      & \Sigma_{\delta u}(R_\Lambda)\\
    \Sigma_{\delta u}(R_\Lambda)
      & \Sigma_{uu}(R_\Lambda)
  \end{pmatrix},
  \qquad
  \mathbf c_{\lambda\Lambda} =
  \begin{pmatrix}
    C(\lambda,\Lambda)\\
    D(\lambda,\Lambda)
  \end{pmatrix},
\end{equation}
the conditional mean and variance are
\begin{align}
  \bar\delta_{\lambda|\Lambda,u}
  &=
  \mathbf c_{\lambda\Lambda}^{T}
  \mathbf S_\Lambda^{-1}
  \begin{pmatrix}\delta_{\chi,\min}(R_\Lambda)\\u\end{pmatrix},
  \\
  \sigma_{\lambda|\Lambda}^2
  &=
  \sigma_{0}^2(R_\lambda)
  -
  \mathbf c_{\lambda\Lambda}^{T}
  \mathbf S_\Lambda^{-1}
  \mathbf c_{\lambda\Lambda}\,.
\end{align}
Thus,
\begin{equation}
  {\cal Q}(\lambda\,|\,\Lambda,u)
  =
  \frac12\operatorname{erfc}
  \left[
    \frac{
      \delta_{\chi,\min}(R_\lambda)-\bar\delta_{\lambda|\Lambda,u}
    }{
      \sqrt{2}\,\sigma_{\lambda|\Lambda}
    }
  \right].
  \label{eq:fc_conditional_probability}
\end{equation}
Equations~\eqref{eq:fc_upcross_kernel} and \eqref{eq:fc_conditional_probability} specify the approximate kernel entirely in terms of the one- and two-scale covariances of the linear density field.

Finally, inserting $Q_{\rm up}$ into Eq.~\eqref{eq:fc_integral} and using the analytical $\beta_{>}$ from the Gaussian one-point distribution gives an integral equation for the first-crossing distribution. It can be solved numerically by discretising the smoothing hierarchy into increasing values of $\lambda$ and applying back-substitution: at each scale, the contribution of trajectories assigned to earlier first crossings is subtracted from the probability $\beta_{>}(\lambda)$.\footnote{We impose $Q_{\rm up}(\lambda,\lambda)=1$ in the coincident-scale limit and enforce non-negativity and a total collapsed fraction not exceeding unity in the numerical solution. } The result is converted into $\mathrm df_{\rm fc}/\mathrm d\ln M$ with the Jacobian of Eq.~\eqref{eq:upcrossing_mass_function}.

\subsection{Peaks theory}
\label{app:PT}
Whereas the Press-Schechter prescription uses only the one-point distribution of the smoothed density contrast, peaks theory~\cite{bardeen1986statistics} also uses its spatial derivatives to identify local maxima of the density field.  For a Gaussian field smoothed on scale $R$, the BBKS differential number density of peaks of height $\nu=\delta_R/\sigma_0(R)$ in the smoothed field is
\begin{equation}
  \frac{dn_{\rm pk}}{d\nu}(R,\nu)
  =
  \frac{1}{(2\pi)^2 R_\star^3}
  \exp\left(-\frac{\nu^2}{2}\right)
  G(\gamma,\gamma\nu)\,,
  \label{eq:bbks_peak_abundance}
\end{equation}
where
\begin{equation}
  \gamma
  \equiv
  \frac{\sigma_{1}^2(R)}
       {\sigma_{0}(R)\sigma_{2}(R)}\,,
  \qquad
  R_\star
  \equiv
  \sqrt{3}\,
  \frac{\sigma_{1}(R)}{\sigma_{2}(R)}\,,
  \label{eq:bbks_definitions_prescriptions}
\end{equation}
with the moments $\sigma_i$ defined in Eq.~\eqref{eq:horizon_spectral_moments}. For the mixed window motivated in the main text, section~\ref{subsec:smoothing}, $\sigma_1$, $\sigma_2$ and $R_\star$ are those of the Gaussian-smoothed peak field, and $\gamma$ is replaced by $\gamma_\times$ of Eq.~\eqref{eq:gamma_mixed}. The function $G(\gamma,\gamma\nu)=\int_0^\infty\mathrm dx\,f(x)\,p(x\,|\,\nu)$ is the BBKS curvature function, obtained by integrating over the Hessian eigenvalues subject to the condition that the stationary point is a local maximum. Here $x\equiv-\nabla^2\delta_R/\sigma_2$, $p(x\,|\,\nu)$ is Gaussian with mean $\gamma\nu$ and variance $1-\gamma^2$, and $f(x)$ is given in Eq.~(A15) of Ref.~\cite{bardeen1986statistics}. We use the fit of Eqs.~(4.4)--(4.5) of Ref.~\cite{bardeen1986statistics} for $\gamma>0$, and evaluate the integral directly otherwise ($\gamma_\times$ can be negative). Thus, unlike the Press-Schechter tail probability, Eq.~\eqref{eq:bbks_peak_abundance} counts distinct maxima in space at a fixed smoothing scale.

The comoving number density of peaks above the barrier is
\begin{equation}
  n_{\rm pk}^{\mathcal C}(R)
  =
  \int_{\nu_c}^{\infty}
  d\nu\,
  \frac{dn_{\rm pk}}{d\nu}(R,\nu)\,,
  \qquad
  \nu_c(R)=\frac{\delta_{\chi,\min}(R)}{\sigma_0(R)}\,,
  \label{eq:npk_above_threshold}
\end{equation}
with upper limit $\nu<\delta_{\chi,\max}/\sigma_0$ if the PBH veto is imposed at horizon entry. This is a number density of selected peaks at fixed $R$, rather than a mass fraction or a differential mass function. Assigning every selected peak the seed mass of its filter gives the mass fraction $\beta_{\rm pk}(R)=M_{\rm seed}(R)\,n^{\mathcal C}_{\rm pk}(R)/\bar\rho_\chi$, Eq.~\eqref{eq:beta_pk}. Since a single physical peak can remain above threshold over a range of smoothing scales, $\beta_{\rm pk}(R)$ is not cumulative in $R$ (as discussed in the main text). This implies a choice needs to be made to determine the resulting abundance; as discussed in the main text, for the standard peaks theory calculation we use $\mathrm df/\mathrm d\ln M=|\mathrm d\beta_{\rm pk}/\mathrm d\ln M|$, to be contrasted with the method based on upcrossing peaks discussed next.

\subsubsection{Upcrossing peaks theory}
\label{sec:ucpeaks}
A computationally tractable resolution to the problem of finding a population resulting from $\beta_{\rm pk}$ is provided by the \emph{upcrossing-peaks} approximation, which combines the spatial peak constraint with the additional excursion-set requirement (see App.~\ref{app:ES} below) that the smoothed field crosses into the collapse domain as $R$ is reduced~\cite{Musso:2012qk,Paranjape:2012ks,Paranjape:2012jt}. Introducing
\begin{equation}
g(\lambda)
\equiv
\delta_{R}- \delta_{\chi,\min}(R)\,,
\qquad
\dot g
\equiv
\frac{\mathrm{d}g}{\mathrm{d}\lambda}\,,
\end{equation}
an upcrossing occurs when $g=0$ and $\dot g>0$. If $\mathrm{d}^2n_{\rm pk}/(\mathrm{d}g\,\mathrm{d}\dot g)$ denotes the joint number density of spatial peaks with specified $g$ and $\dot g$, their upcrossing rate is
\begin{equation}
\frac{\mathrm{d}n_{\rm up}}{\mathrm{d}\lambda}
=
\int_0^\infty
\mathrm{d}\dot g\,
\dot g
\left.
\frac{\mathrm{d}^2n_{\rm pk}}
{\mathrm{d}g\,\mathrm{d}\dot g}
\right|_{g=0}.
\label{eq:peak_upcrossing_rate}
\end{equation}
The factor $\dot g$ represents the flux of peak trajectories through the barrier: during an interval $\mathrm{d}\lambda$, a trajectory with slope $\dot g$ crosses a range $\mathrm{d}g=\dot g\,\mathrm{d}\lambda$. Equation~\eqref{eq:peak_upcrossing_rate} therefore counts peaks entering the collapse domain, rather than all peaks lying within it at a given smoothing scale. For a Gaussian field, height, curvature and slope at a peak are jointly Gaussian, and Eq.~\eqref{eq:peak_upcrossing_rate} becomes
\begin{equation}
  \frac{\mathrm dn_{\rm up}}{\mathrm d\lambda}
  =\frac{e^{-\nu^2/2}}{(2\pi)^2R_\star^3\,\sigma_0}
  \int_0^\infty\mathrm dx\,f(x)\,p(x\,|\,\nu)\,
  \Big\langle\big(u-\dot\delta_{\chi,\min}\big)^{+}\,\Big|\,\nu,x\Big\rangle \,,
  \label{eq:peak_upcrossing_closed}
\end{equation}
with $(y)^+\equiv y\,\Theta(y)$. The conditional mean and variance of $u$ follow from $\Sigma_{uu}$, $\Sigma_{\delta u}$ and $\langle(-\nabla^2\delta_{\rm pk})\,u\rangle=\int\mathrm d\ln k\,k^2\,\mathcal P_{\mathcal R}\,K_{\rm pk}\dot K$, where $K_{\rm pk}$ is the kernel of the field whose peaks are counted. Of course, an upcrossing condition is not identical to a first-crossing condition: Eq.~\eqref{eq:peak_upcrossing_rate} also counts trajectories that crossed the barrier previously and later recross it. However, for smooth, strongly correlated trajectories, recrossings are suppressed and the upcrossing result provides a good approximation in the rare-peak regime~\cite{Musso:2012qk}. Each peak is assigned the seed mass of its crossing scale, so that the fraction of DM in UCMHs per logarithmic mass is
\begin{equation}
\frac{\mathrm{d}f_{\rm up}}{\mathrm{d}\ln M}
=
\frac{M_{\rm seed}(R)}{\bar\rho_\chi}
\left|
\frac{\mathrm{d}\lambda}{\mathrm{d}\ln M}
\right|
\frac{\mathrm{d}n_{\rm up}}{\mathrm{d}\lambda}
=\frac{M_{\rm seed}(R)}{3\,\bar\rho_\chi}\,\frac{\mathrm{d}n_{\rm up}}{\mathrm{d}\lambda}\,.
\label{eq:peak_upcrossing_mass_function}
\end{equation}
With the (optional) PBH veto, the flux is in addition weighted by the conditional probability that $\delta_{H,R}<\delta_{\chi,\max}$ at the crossing scale.

\subsection{Excursion-set formalism}
\label{app:ES}
Press-Schechter and peaks theory suffer from cloud-in-cloud and peak-in-peak ambiguities because they apply the collapse criterion separately at each smoothing scale.  The excursion-set formalism~\cite{Musso:2012qk} instead considers the entire hierarchy of smoothing scales simultaneously.  The purpose is to assign each collapsing region a single characteristic scale and thereby avoid counting the same perturbation repeatedly at neighbouring values of $R$.

To construct the statistical ensemble, consider a randomly chosen (Lagrangian, see section \ref{sec:collapsediffs} and in particular footnote~\ref{foot:lagrangian}) position $\mathbf{x}$ and evaluate the smoothed density contrast $\delta_R(\mathbf{x})$ over a sequence of progressively smaller smoothing scales $R$.  As $R$ is decreased, the value of $\delta_R$ traces out a stochastic trajectory, whose statistics (for Gaussian initial conditions) are fixed by the covariance of $\delta_R$ between different smoothing scales. Starting from large $R$, the first scale at which this trajectory crosses the collapse threshold is assigned to that position.  Repeating this construction over an ensemble of positions or realisations gives the distribution of first-crossing scales, from which the mass function can be constructed. Numerically, this can be done through a Monte-Carlo simulation with the number of trajectories above the inverse DM fraction one expects to probe.

For a discrete set of smoothing scales relevant for a numerical implementation, a trajectory is represented by
\begin{equation}
  \boldsymbol{\delta}
  =
  \left(
    \delta_{R_1},
    \delta_{R_2},
    \ldots,
    \delta_{R_N}
  \right).
\end{equation}
For Gaussian initial conditions, the ensemble of trajectories is a multivariate Gaussian,
\begin{equation}
  \boldsymbol{\delta}
  \sim
  \mathcal N(\mathbf{0},\mathbf{C})\,,
\end{equation}
whose covariance matrix is
\begin{equation}
  C_{ij}
  =
  \int d\ln k\,
  \mathcal P_{\mathcal R}(k)\,
  K(k,R_i)\,K(k,R_j)\,,
  \label{eq:es_covariance}
\end{equation}
with the kernel of Eq.~\eqref{eq:kernel_general}. Its diagonal elements give the variance at each smoothing scale,
\begin{equation}
  S(R_i)
  \equiv
  \sigma_0^2(R_i)
  =
  C_{ii}\,.
  \label{eq:excursion_variance}
\end{equation}
When $S(R)$ increases monotonically as $R$ decreases (typically the case at collapse time, but not at horizon entry), it is convenient to use $S$ as the parameter along the trajectory and to write the walk as $\delta(S)$.

Collapse is represented by the barrier $\delta_{\chi,\min}$, Eq.~\eqref{eq:barrier_general}, with a crossing occurring when
\begin{equation}
\delta(S)\geq \delta_{\chi,\min}(S)\,.
\end{equation}
The first-crossing distribution $\mathcal F(S)$ is defined such that $\mathcal F(S)\,dS$ is the fraction of trajectories that cross the barrier for the first time between $S$ and $S+dS$. For a constant barrier, such as $\delta_c$ at collapse time, and a Markovian walk, the first-crossing distribution is
\begin{equation}\label{markov_first_crossing}
\mathcal F(S)=\frac{\delta_{\chi,\min}}{\sqrt{2\pi} \,S^{3/2}}\exp\left(-\frac{\delta_{\chi,\min}^2}{2S}\right).
\end{equation}
After specifying the relation $M=M(R)$ of Eq.~\eqref{eq:ucmh_mass_mapping}, the first-crossing distribution gives the differential collapsed fraction,
\begin{equation}\label{first_crossing_mass_function}
\frac{df_{\rm coll}}{d\ln M}=\mathcal F(S)\left|\frac{dS}{d\ln M}\right|.
\end{equation}
The comoving number density of UCMHs is then
\begin{equation}
  \frac{dn}{d\ln M}
  =
  \frac{\bar\rho_\chi}{M_{\rm seed}}
  \frac{df_{\rm coll}}{d\ln M}.
  \label{eq:excursion_number_density}
\end{equation}

For a (physically less motivated) sharp-$k$ filter,
\begin{equation}
  W_{\rm sharp\text{-}k}(kR)
  =
  \Theta(1-kR),
\end{equation}
with all smoothing scales evaluated on a common time slice (collapse-time evaluation), each reduction in $R$ adds an independent shell of Fourier modes. The increments of $\delta(S)$ are in that case statistically independent, with
\begin{equation}
  C_{ij}
  =
  \min(S_i,S_j).
  \label{eq:markov_covariance}
\end{equation}
Only in this case, a trajectory can then be generated as a simple random walk with independent Gaussian increments,
\begin{equation}\label{markov_increment}
\Delta\delta_i=\delta_i-\delta_{i-1}=\sqrt{S_i-S_{i-1}} \,G_i,
\end{equation}
with $S_0=0$ and $G_i$ independent Gaussian random variables of unit variance.

Two features of the physical problem invalidate this simple picture. First, Gaussian and real-space top-hat filters reweight modes that already contributed at larger smoothing scales. The resulting walks are correlated and non-Markovian even when $S(R)$ is monotonic, and their statistics depend on the full covariance matrix rather than on $S(R)$ alone.\footnote{The Markovian result for a sharp-$k$ filter assumes that all smoothing scales are evaluated on the same time slice. If each scale is instead evaluated at its own horizon-entry time, the density transfer kernel also changes with $R$, and the resulting walk need not be Markovian. Collapse-time evaluation places all scales on the common time slice $z_c$, so that a sharp-$k$ walk is then Markovian. } Second, at horizon entry $S(R)$ need not increase monotonically as $R$ decreases. Different smoothing scales can then correspond to the same value of $S$, and a first crossing in $S$ can differ from the first crossing encountered as the smoothing scale $R$ is decreased. For a generic power spectrum and filter, we therefore generate trajectories directly on an ordered set of smoothing scales $R_i$, drawing $\boldsymbol\delta$ from the multivariate Gaussian with the full covariance of Eq.~\eqref{eq:es_covariance}, for instance as
\begin{equation}\label{generic_cholesky_trajectory}
\boldsymbol{\delta}=\boldsymbol{L}\boldsymbol{G},\qquad \mathbf C=\boldsymbol L\boldsymbol L^{T},
\end{equation}
with $\boldsymbol L$ the Cholesky factor of $\mathbf C$ and $\boldsymbol G$ a vector of independent unit Gaussian variables ($\langle \mathbf G\mathbf G^T\rangle = \mathbf 1$).\footnote{Since the variances $C_{ii}$ can span many orders of magnitude, \texttt{ucmhcalc} draws from the correlation matrix $C_{ij}/\sqrt{C_{ii}C_{jj}}$ and rescales by $\sqrt{C_{ii}}$.} This implies that $\langle\boldsymbol\delta\boldsymbol\delta^T\rangle = \mathbf L\langle\mathbf G\mathbf G^T\rangle\mathbf L^T = \mathbf L\mathbf L^T = \mathbf C$. We traverse each trajectory from large to small $R$ and identify the first scale satisfying
\begin{equation}
\delta(R_i)\geq\delta_{\chi,\min}(R_i).
\end{equation}
In this way, the first-crossing condition is defined directly with respect to the physical smoothing hierarchy and does not require $S(R)$ to be monotonic. When the PBH veto is imposed at collapse time, $\delta_R$ and the horizon-entry field $\delta_{H,R}$ are drawn jointly, and trajectories with $\delta_{H,R}\geq\delta_{\chi,\max}$ on any scale are classified as PBHs.

The first-crossing condition ensures that each trajectory is assigned to only one smoothing scale, providing a solution to the repeated-counting problem within the assumptions of the excursion-set construction.  The resulting mass function nevertheless remains sensitive to the smoothing filter, collapse barrier, and mapping between smoothing scale and object mass. For non-Markovian walks or if $\delta_{\chi,\min}$ is not just a constant, the first-crossing distribution cannot be inferred from the one-point tail probability and must instead be calculated from the correlated ensemble of trajectories. This can be done either by Monte Carlo as above or with semi-analytic approximations such as the first-crossing closure of App.~\ref{app:fcPS} in Ref.~\cite{Musso:2013pha}, which we validate against the Monte Carlo result we compute.

The connection with Press-Schechter is clearest for Gaussian Markov trajectories and a constant barrier. In this limit,
\begin{equation}
\beta(S)
=
\frac{1}{2}
\operatorname{erfc}\left(
\frac{\delta_{\chi,\min}}{\sqrt{2S}}
\right),
\qquad
f_{\rm first}(S) = \int_{0}^{S}\mathrm dS'\, \mathcal{F}(S')
= 2\beta(S),
\end{equation}
where $f_{\rm first}$ is the cumulative fraction of trajectories that have crossed by $S$, and hence
\begin{equation}
\frac{df_{\rm first}}{d\ln M}
=
-2\frac{d\beta}{d\ln M}.
\label{eq:press_schechter_first_crossing_limit}
\end{equation}
Thus the conventional Press-Schechter factor of two exactly reproduces the excursion-set first-crossing result in this specific limit, which motivates $c=2$ in Eq.~\eqref{eq:ps_factor_two}.

\subsection{Compaction of PBHs}
\label{app:critcollapse}
The collapse criterion for PBHs differs qualitatively from the collapse-redshift criterion used for UCMHs. For UCMHs, collapse is treated as ordinary gravitational collapse of non-relativistic matter, and may therefore be expressed in terms of a linearly evolved, smoothed density contrast exceeding an appropriately defined collapse threshold at some redshift $z_c$. PBHs instead form from order-unity perturbations close to horizon entry during radiation domination. At this stage pressure gradients are important, the relation between the primordial curvature perturbation and the density perturbation is nonlinear, and the collapse dynamics are intrinsically relativistic. A linear density contrast alone is therefore not an adequate measure of whether a perturbation will collapse. A useful nonlinear measure of its gravitational strength is the compaction function~\cite{Shibata:1999zs}
\begin{equation}
{\cal C}(r)
\equiv
\frac{2G \,\delta M(r)}
{R_{\rm ar}(r)}\,,
\label{eq:compaction_definition}
\end{equation}
where $r$ is a comoving radial coordinate centred on the perturbation, $\delta M$ is the excess Misner--Sharp mass within $r$ relative to the homogeneous background, and $R_{\rm ar}$ is the physical areal radius of that sphere, i.e.\ its area is $4\pi R_{\rm ar}^2$. On super- horizon scales and in comoving slicing,\footnote{Here $\zeta$ is the curvature perturbation in the spatial metric $a^2e^{2\zeta}\mathrm d\mathbf x^2$, which on super-horizon scales coincides with $\mathcal R$ up to a sign convention. }
\begin{equation}
R_{\rm ar}(r)
\simeq
a\,e^{\zeta(r)}\,r \,,
\end{equation}
and ${\cal C}$ is time independent at leading order in the gradient expansion. Writing $\delta M=\frac{4\pi}{3}\bar\rho\,\overline{\delta}\,R_{\rm ar}^3$, with $\overline{\delta}$ the comoving-slicing density contrast averaged over the areal volume within the sphere,
\begin{equation}
{\cal C}
=
(H R_{\rm ar})^2\,\overline{\delta}\,.
\label{eq:compactiondelta}
\end{equation}
Here ${\cal C}$ is dimensionless: it measures the excess mass inside a sphere relative to its radius, i.e.\ the compactness of the overdense region. Outside the horizon, $\overline\delta$ grows as $(HR_{\rm ar})^{-2}$ in comoving slicing, and the factor $(HR_{\rm ar})^2$ turns it into a conserved quantity. At horizon entry, $HR_{\rm ar}\simeq1$, ${\cal C}$ is the averaged overdensity.

In terms of the curvature perturbation, ${\cal C}={\cal C}_\ell-\tfrac38{\cal C}_\ell^2$, with the linear compaction ${\cal C}_\ell=-\tfrac43\,r\,\zeta'(r)$~\cite{Young:2019yug}. ${\cal C}_\ell$ is linear in $\mathcal R$; in \texttt{pbhstat}, its variance when smoothed on the scale $R$ is \cite{Cole:2025tel}
\begin{equation}
\sigma^2_{{\cal C}_\ell}(R)=\frac{16}{81}\int\mathrm d\ln k\,(kR)^4\,W^2(kR)\,\mathcal P_{\mathcal R}(k)\,,
\label{eq:compaction_variance}
\end{equation}
where $16/81=(N_r/3)^2$, cf.\ Eq.~\eqref{eq:sigma_pbh_ng}. The maximum of the compaction profile,
\begin{equation}
    \left.
    \frac{\partial {\cal C}}{\partial r}
    \right|_{r=r_m}
    =0\,,
    \qquad
    {\cal C}_m\equiv{\cal C}(r_m)\,,
    \label{eq:compaction_maximum}
\end{equation}
defines the comoving radius $r_m$ of the overdense region that undergoes relativistic collapse. For a sufficiently narrow spectrum peaked around $k_\star$, one generically finds
\begin{equation}
r_m \sim {\cal O}(1)\,k_\star^{-1}\,,
\end{equation}
with the precise numerical coefficient depending on the perturbation profile. In \texttt{pbhstat}, the smoothing scale $R$ plays the role of $r_m$. The region enters the horizon when
\begin{equation}
R_{\rm ar}(r_m)
\simeq
H^{-1}\,,
\end{equation}
and the corresponding horizon mass,
\begin{equation}
M_H(r_m)
=
\frac{4\pi}{3}
\rho\,H^{-3}\,,
\label{eq:horizon_mass_rm}
\end{equation}
given by Eq.~\eqref{eq:pbh_mass_mapping} with $R=r_m$, sets the mass scale of the resulting PBH.

A perturbation with ${\cal C}_m$ below a critical value ${\cal C}_{m,\rm crit}$ is prevented from collapsing by pressure gradients and re-expands, whereas a perturbation above it forms an apparent horizon. The threshold depends on the profile of the perturbation, ${\cal C}_{m,\rm crit}\simeq0.4$--$2/3$. Near the threshold, the dynamics approach a type-II critical solution with one unstable mode, and the PBH mass obeys the scaling relation
\begin{equation}
M_{\rm PBH}
=
K \,
M_H(r_m)
\left(
{\cal C}_m-{\cal C}_{m,\rm crit}
\right)^{\gamma_{\rm PBH}},
\qquad \gamma_{\rm PBH}\simeq0.36\,,
\label{eq:pbh_critical_scaling}
\end{equation}
for a radiation fluid, $p=\rho/3$~\cite{Niemeyer:1997mt,Musco:2008hv}. The coefficient $K$ is not universal: it depends on the family of profiles and on the amplitude variable used in the scaling relation, and is calibrated on simulations. \texttt{pbhstat} uses $K=4$ for the top-hat and $K=10$ for the Gaussian window \cite{Cole:2025tel}.

The important point is that the PBH mass depends both on the characteristic perturbation scale, through $M_H(r_m)$, and on the distance (in $\delta_R$) above the relativistic collapse threshold. Even when the primordial power spectrum is sufficiently narrow such that $r_m$, and hence $M_H(r_m)$, are sharply localised, different collapsing regions have different values of ${\cal C}_m-{\cal C}_{m,\rm crit}$. Critical collapse therefore produces an extended PBH mass distribution, typically with a low-mass tail, from perturbations associated with approximately the same horizon-entry scale~\cite{Niemeyer:1997mt}. For sufficiently narrow peaks in the primordial power spectrum, the mass function approaches a characteristic asymmetric form controlled mainly by the critical scaling relation and the statistical distribution of amplitudes above threshold. For broader primordial peaks, the spread in horizon-entry masses again becomes important and the PBH mass function retains greater sensitivity to the detailed shape of the primordial power spectrum~\cite{Green:1999xm,Gow:2020cou}.

\section{First collapse: Monte Carlo and semi-analytic calculation}
\label{app:first_collapse}

Computing the first-collapse population of Sec.~\ref{subsec:first_collapse} requires two numbers for every mass element: when it first collapses, and the mass of its halo one dynamical time later. Both follow from its trajectory $\delta_\lambda\equiv\delta_\chi(R,z_c^{\rm min})$, where $\lambda=-\ln R$. The first is set by the height of the maximum, $h=\max_\lambda\delta_\lambda$, through Eq.~\eqref{eq:first_collapse_z}. The second is the seed mass of the largest scale on which the trajectory exceeds the threshold at $z_{\rm f}^+$,
\begin{equation}
  h_+\equiv\delta_c\,\frac{D(z_c^{\rm min})}{D(z_{\rm f}^+)}=\max\left[\frac{h}{1.17},\,\delta_c\right],
  \label{eq:first_halo_level}
\end{equation}
which lies below $h$, so that the first halo extends from the maximum out to where $\delta_\lambda$ has fallen to $h_+$. With the Monte Carlo trajectories described in App.~\ref{app:ES}, both numbers are read off directly: an element is counted if $h\geq\delta_c$, and $M_{\rm f}$ is the seed mass at the largest $R$ at which its trajectory reaches $h_+$.

Without Monte-Carlo realisations, we use the factorisation of Eq.~\eqref{eq:first_collapse_factorisation}. The first term in the product is the rate of first collapses, which depends on the counting prescription. For example, the rate of first collapses in the Press Schechter approximation is the first-crossing fraction of App.~\ref{app:fcPS}, evaluated at every $z$ by rescaling the variance, Eq.~\eqref{eq:amplitude_identity}. The second term in the product is the mass distribution of the first halos, which requires knowing where the maxima of $\delta_\lambda$ lie and how $\delta_\lambda$ falls off around them. It follows from the Gaussian statistics of $\delta_\lambda$ alone, so it can equally be combined with the rates of Press-Schechter or upcrossing Press-Schechter. However, it does not strictly apply to peaks, for which no single $\delta_\lambda$ follows a peak across scales. A maximum is a point where the slope $u\equiv{\rm d}\delta_\lambda/{\rm d}\lambda$ vanishes and the curvature $\dot u\equiv{\rm d}u/{\rm d}\lambda$ is negative. For a Gaussian process, the density of such points at height $h$, per unit $\lambda$ and $\dot u$, is~\cite{rice1945mathematical}
\begin{equation}
  n(\lambda,\dot u\,|\,h)\propto
  p\big(\delta_\lambda=h,\,u_\lambda=0\big)\;|\dot u|\;
  p\big(\dot u\,\big|\,\delta_\lambda=h,\,u_\lambda=0\big)\,.
  \label{eq:rice_maxima}
\end{equation}
The first term in this product, $p\big(\delta_\lambda=h,\,u_\lambda=0\big)$, says how likely $\delta_{\lambda}$ is to sit at $h$ and be flat there. Then, $|\dot u|$ is a Jacobian which turns this into the number of zeros per unit $\lambda$. Finally, $p\big(\dot u\,\big|\,\delta_\lambda=h,\,u_\lambda=0\big)$ is the distribution of the curvature, given height $h$ and zero slope. The three variables are jointly Gaussian, with covariances of the same form as $\sigma_0^2$, Eq.~\eqref{eq:horizon_spectral_moments}, with the kernel $K$ replaced by its first and second derivatives in $\lambda$. We distribute the newly collapsed fraction at each height over the maxima at that height, i.e.\ we normalise Eq.~\eqref{eq:rice_maxima} at each $h$, which treats every maximum at height $h$ as the global one.

The size of the first halo then follows from the mean trajectory around such a maximum. Given a maximum of height $h$ and curvature $\dot u$ at $\lambda$, the mean trajectory on larger scales $\lambda'<\lambda$ is linear in $h$ and $\dot u$,
\begin{equation}
  \bar\delta_{\lambda'}=\alpha_{\lambda'\lambda}\,h+\beta_{\lambda'\lambda}\,\dot u\,,
  \label{eq:conditional_profile}
\end{equation}
with coefficients that follow from Gaussian conditioning on the covariances of $\delta_{\lambda'}$ with $(\delta_\lambda,u_\lambda,\dot u_\lambda)$ and of these three among themselves.\footnote{$(\alpha,\,\cdot\,,\beta)_{\lambda'\lambda}=\mathbf c_{\lambda'\lambda}^{T}\mathbf S_\lambda^{-1}$, with $\mathbf S_\lambda$ the covariance of $(\delta_\lambda,u_\lambda,\dot u_\lambda)$ and $\mathbf c_{\lambda'\lambda}=\big(C(\lambda',\lambda),D(\lambda',\lambda),\langle\delta_{\lambda'}\dot u_\lambda \rangle\big)$, where $C$ and $D$ are those of Eq.~\eqref{eq:fc_covariances}.} This mean profile plays the role of the peak profile of Eq.~\eqref{eq:peak_profile}, now for the excursion-set trajectory: the first halo extends to the largest scale on which $\bar\delta_{\lambda'}$ reaches $h_+$, which gives $M_{\rm f}$.

In both calculations the trajectories are resolved down to the scale at which $\sigma_0^2$ saturates. Where $\delta_\lambda$ is still rising at that scale, its maximum lies there; we include this as a boundary term with density $p(\delta_\lambda=h)\,P(u_\lambda>0\,|\,\delta_\lambda=h)$, with the mean trajectory conditioned on $(h,u_\lambda)$. For the real-space top hat, ${\rm d}W/{\rm d}\lambda=3\,j_2(x)$ and ${\rm d}^2W/{\rm d}\lambda^2=-3\big[x\,j_1(x)-3\,j_2(x)\big]$, with $x=kR$. The latter does not decay at large $x$, so that, as for $\sigma_2$, $\langle\dot u^2\rangle$ is finite only if $\mathcal P_\mathcal R$ falls off at large $k$, which holds for the log-normal spectra considered here.

\section{\texttt{ucmhcalc} }
\label{app:code}

The UCMH abundances in this paper are computed with \texttt{ucmhcalc}, a new Python code written for this work. The code is available at \url{https://github.com/DjunaCroon/ucmhcalc}. Its user-facing structure is modelled on \texttt{pbhstat}~\cite{Cole:2025tel}, from which it takes the power-spectrum interface, the smoothing windows and the horizon-mass convention $M_H = M_{\rm eq}(R/r_{\rm eq})^2$, so that UCMH and PBH abundances can be computed for the same input spectrum.

The UCMH calculation itself is substantially different and typically more involved. The smoothed field is the DM density contrast weighted by the radiation-era transfer function $T_\chi$~\cite{Bringmann:2011ut}. It can be evaluated either at horizon entry, against the redshift-dependent barrier $\delta_{\chi, \rm min}(k,z_c)$, or after evolving every mode to the collapse redshift $z_c$, against a constant $\delta_c$. Each scale is assigned the DM mass it encloses, with optional accretion growth. Most importantly, the counting of collapsed regions cannot be simplified as it can for PBHs. PBHs form from rare fluctuations, $\nu = \mathcal{C}_c/\sigma \gg 1$, where the peak number density reduces to its high-peak limit, $n_{\rm pk} \propto (\sigma_1/\sigma_0)^3 \nu^3 e^{-\nu^2/2}$, and Press-Schechter and peak theory differ only by a prefactor, as \texttt{pbhstat} uses. UCMHs instead form at $\nu \sim \mathcal{O}(1)$, where the full BBKS peak density $G(\gamma,y)$ is required, the two fixed-scale statistics disagree, and the treatment of nested collapsed regions becomes a leading-order effect. \texttt{ucmhcalc} therefore implements, alongside Press-Schechter and BBKS peaks, the upcrossing and peaks-upcrossing rates, the first-crossing distribution of correlated random walks~\cite{Musso:2013pha}, and a Monte Carlo excursion-set calculation that validates them. PBH abundances themselves are still computed with \texttt{pbhstat}, through an interface that uses the same spectrum.

\subsection*{Input power spectrum}
The input is the dimensionless curvature power spectrum $\mathcal{P}_\mathcal{R}(k)$, passed as any callable of $k$ (in ${\rm Mpc}^{-1}$; lengths are in Mpc and masses in $M_\odot$ throughout). The class \texttt{PowerSpectrum} provides a log-normal peak $A\exp[-\ln^2(k/k_*)/2\sigma_{\ln}^2]$ (\texttt{"lognormal"}; as in \cite{Cole:2025tel} an effective delta-spectrum can be simulated through choosing a small $\sigma_{\ln} \leq 10^{-3}$), a broken power law $A(k/k_*)^{n_g}$ for $k\le k_*$ and $A(k/k_*)^{-n_d}$ above, floored at the CMB value $2\times10^{-9}$ (\texttt{"piecewise"}), a top hat in $k$ between $k_{\rm min}$ and $k_{\rm max}$ (\texttt{"flat"}), and a tabulated spectrum interpolated in $\ln\mathcal{P}_\mathcal{R}$ against $\ln k$ and set to zero outside the table (\texttt{"custom"}). A user-supplied grid, preferably log-uniform, fixes the smoothing radii $R = 1/k$ and the largest $k$ included. Below its smallest $k$ the integrals are extended automatically (to $10^{-2}k_{\rm min}$, and at collapse time to $10^{-2} k_{\rm eq}$), and moments are not extrapolated beyond $1/k_{\rm max} \leq R \leq 1/k_{\rm min}$.

\subsection*{The smoothed field and its covariances}
The smoothed field $\delta_R$ is linear in the curvature perturbation, so all its statistics follow from a per-mode kernel $K(k,R)$, e.g.\ $\sigma_0^2(R)\equiv\langle\delta_R^2\rangle=\int\mathrm{d}\ln k\,\mathcal{P}_\mathcal{R}(k)\,K^2(k,R)$, with
\begin{equation}
K(k,R)=W(kR)\times
\begin{cases}
\dfrac{(kR)^2}{3}\,T_\chi\!\left(\dfrac{kR}{\sqrt3}\right) & \text{horizon entry,}\\[2.5ex]
\mathcal{K}_c(k,z_c)\equiv\dfrac{\delta_c\,T_\chi(1/\sqrt3)}{3\,\delta_{\chi, \rm min}(k,z_c)} & \text{collapse time.}
\end{cases}
\label{eq:code_kernel}
\end{equation}
At horizon entry each scale is evaluated as it enters the horizon, Eq.~(B19) of Ref.~\cite{Bringmann:2011ut}. At collapse time (the default, with $z_c=200$) every mode is grown to $z_c$ with the same single-mode linear growth that defines $\delta_{\chi, \rm min}$, so the two evaluations coincide for a monochromatic spectrum at $R=1/k_*$. The spherical-collapse value $\delta_{c} = 1.686$ in $\mathcal{K}_{c}$ is assumed by $\delta_{\chi}^{\rm min}$; the collapse threshold $\delta_{c}$ can be varied separately without changing the field. The window is either the real-space top hat $W(x)=3(\sin x-x\cos x)/x^3$ or the Gaussian $W(x)=e^{-x^2/4}$.

The peak statistics also need the derivatives of the field. Peaks are identified in a field $\delta_{\rm pk}$ whose kernel $K_{\rm pk}$ is Eq.~\eqref{eq:code_kernel} with $W$ replaced by a window $W_{\rm pk}$, which may differ from the one defining collapse (e.g.\ a top-hat $\delta_R$ with Gaussian-filtered peaks; by default $W_{\rm pk}=W$). The code computes
\begin{align}
\sigma_1^2 &\equiv \langle|\nabla\delta_{\rm pk}|^2\rangle = \int\!\mathrm{d}\ln k\;k^{2}\,\mathcal{P}_\mathcal{R}\,K_{\rm pk}^2, \nonumber\\
\sigma_2^2 &\equiv \langle(\nabla^2\delta_{\rm pk})^2\rangle = \int\!\mathrm{d}\ln k\;k^{4}\,\mathcal{P}_\mathcal{R}\,K_{\rm pk}^2, \\
\gamma\,\sigma_0\sigma_2 &\equiv \langle\delta_R\,(-\nabla^2\delta_{\rm pk})\rangle = \int\!\mathrm{d}\ln k\;k^{2}\,\mathcal{P}_\mathcal{R}\,K\,K_{\rm pk}, \nonumber
\end{align}
and $R_*\equiv\sqrt3\,\sigma_1/\sigma_2$. Here $\gamma$ correlates the height of the collapse field with the curvature of the peak field; for $W_{\rm pk}=W$ it reduces to the usual BBKS parameter $\sigma_1^2/(\sigma_0\sigma_2)$.

The upcrossing statistics also need the slope $u\equiv\mathrm{d}\delta_R/\mathrm{d}\lambda$ along the smoothing hierarchy, $\lambda\equiv-\ln R$, with kernel $\dot K\equiv\partial K/\partial\lambda$, through $\Sigma_{uu}=\langle u^2\rangle$, $\Sigma_{\delta u}=\langle\delta_R u\rangle=\tfrac12\,\mathrm{d}\sigma_0^2/\mathrm{d}\lambda$ and $\langle(-\nabla^2\delta_{\rm pk})\,u\rangle$, all integrals of the same form. Since $K$ depends on $R$ only through $x=kR$, on a log-uniform grid each of these is a discrete correlation with a fixed kernel, evaluated by FFT or, where the kernel spans too many decades for FFT round-off, by direct summation. The first crossing and the Monte Carlo use in addition the two-scale covariances $C_{ij}=\langle\delta_{R_i}\delta_{R_j}\rangle$ and $D_{ij}=\langle\delta_{R_i}u_{R_j}\rangle$, computed as dense matrix products on an arbitrary grid of radii.

\subsection*{Collapse barrier}
At horizon entry the threshold is $\delta_{\chi, \rm min}(k,z_c)$ of Eq.~\eqref{eq:ucmh_threshold}, the smallest horizon-entry CDM overdensity of a mode $k$ that collapses by $z_c$, provided as a function of $k$ by
\begin{quote}
    \texttt{build\_delta\_chi\_min(z\_c)}
\end{quote} and evaluated at $k=1/R$.
It continues the radiation-era track of \cite{Bringmann:2011ut} through equality with the solution of the Meszaros equation for non-clustering baryons \cite{Hu:1995en},
\begin{equation}
    \delta_\chi(k,z_c)
    =
    6\mathcal{R}_k
    \left[
        \left(
            \ln\left(\sqrt{\frac{2}{3}}\frac{k}{k_{\rm eq}}\right)
            + \gamma_{\rm E} - \frac{1}{2} + C
        \right) D_1(y_c)
        - D_2(y_c)
    \right],
\end{equation}
where $y \equiv a/a_{\rm eq}$, with $z_{\rm eq} = 3400$ and $k_{\rm eq} = a_{\rm eq} H_{\rm eq} = 0.0104\,{\rm Mpc}^{-1}$. Below $300 k_{\rm eq}$ it follows the $k$-dependence of $\mathcal{T}(\kappa)$.

At collapse time the threshold is the constant $\delta_c=1.686$. The collapse redshift $z_c$, which decides what counts as collapsed, is kept distinct from the redshift $z_{\rm stop}$ at which accretion ends and the mass is evaluated (accretion is turned off by default).

\subsection*{Counting statistics}
Below, $\delta_{\chi, \rm min}$ denotes the threshold on $\delta_R$ in either evaluation ($\delta_c$ at collapse time), $\nu\equiv\delta_{\chi, \rm min}/\sigma_0$, a dot is $\mathrm{d}/\mathrm{d}\lambda$ and $(y)_+\equiv y\,\Theta(y)$. Every statistic returns the fraction of DM in UCMHs per logarithmic mass, $\mathrm{d}f/\mathrm{d}\ln M$, with $|\mathrm{d}\lambda/\mathrm{d}\ln M|=1/3$ for $M\propto R^3$. It is selected by the same string in \texttt{UCMHVariance} and \texttt{UCMHMassFunction}:
\begin{description}
\item[\texttt{press}:] the fixed-scale fraction $\beta(R)=c\,P(\delta_R\geq\delta_{\chi, \rm min})=\tfrac{c}{2}\,{\rm erfc}(\nu/\sqrt2)$ gives $\mathrm{d}f/\mathrm{d}\ln M=|\mathrm{d}\beta/\mathrm{d}\ln M|$. At collapse time $\beta(R)$ is monotonic and $c=2$; at horizon entry it has a single maximum, both flanks are counted, and $c=1$. In both cases $f\to1$ at large amplitude.
\item[\texttt{peaks}:] $\beta_{\rm pk}(R)=M_{\rm seed}(R)\,n_{\rm pk}(R)/\bar\rho_\chi$, with $n_{\rm pk}=(2\pi)^{-2}R_*^{-3}\int_\nu^\infty\mathrm{d}\nu'\,e^{-\nu'^2/2}\,G(\gamma,\gamma\nu')$ and the BBKS fit for $G$, and $\mathrm{d}f/\mathrm{d}\ln M=|\mathrm{d}\beta_{\rm pk}/\mathrm{d}\ln M|$.
\item[\texttt{upcrossing}:] the rate at which the walks cross the barrier from below,
\begin{equation*}
\frac{\mathrm{d}f}{\mathrm{d}\lambda}=\frac{e^{-\nu^2/2}}{\sqrt{2\pi}\,\sigma_0}\,\Big\langle\big(u-\dot\delta_{\chi, \rm min}\big)_+\,\Big|\,\delta_R=\delta_{\chi, \rm min}\Big\rangle,
\end{equation*}
a Gaussian average in closed form, with conditional mean $\Sigma_{\delta u}\delta_{\chi, \rm min}/\sigma_0^2$ and variance $\Sigma_{uu}-\Sigma_{\delta u}^2/\sigma_0^2$. Its integral is the mean number of upcrossings per walk: an upper bound on the first-crossing fraction, which exceeds unity at small $\nu$.
\item[\texttt{peaks\_upcrossing}:] the same flux restricted to peaks,
\begin{equation*}
\frac{\mathrm{d}n}{\mathrm{d}\lambda}=\frac{e^{-\nu^2/2}}{(2\pi)^2R_*^3\,\sigma_0}\int_0^\infty\!\mathrm{d}x\,f(x)\,p(x|\nu)\,\Big\langle\big(u-\dot\delta_{\chi, \rm min}\big)_+\,\Big|\,\nu,x\Big\rangle,
\end{equation*}
with $x=-\nabla^2\delta_{\rm pk}/\sigma_2$, $p(x|\nu)$ Gaussian of mean $\gamma\nu$ and variance $1-\gamma^2$, $f(x)$ from Eq.~(A15) of Ref.~\cite{bardeen1986statistics}, and $\mathrm{d}f/\mathrm{d}\ln M=M_{\rm seed}\,(\mathrm{d}n/\mathrm{d}\lambda)/(3\bar\rho_\chi)$.
\item[\texttt{first\_crossing}:] the first-crossing distribution $f_{\rm fc}$ of the correlated walks, from the back-substitution closure of Ref.~\cite{Musso:2013pha},
\begin{equation*}
P\big(\delta_{\lambda}\geq\delta_{\chi, \rm min}(\lambda)\big)=\int^{\lambda}\!\mathrm{d}\Lambda\; \mathrm{d} f_{\rm fc} /\mathrm{d}\Lambda\;P\big(\delta_{\lambda}\geq\delta_{\chi, \rm min}(\lambda)\,\big|\,\text{upcrossing at }\Lambda\big),
\end{equation*}
where the kernel follows from Gaussian conditioning on $C_{ij}$ and $D_{ij}$, averaged over the slope at $\Lambda$ with the upcrossing weight. The Volterra equation is solved by forward substitution on 400 log-spaced radii. Each walk is counted once, at the largest scale at which it crosses; the result reduces to Press-Schechter (with $c=2$) for Markovian walks and to the upcrossing rate at large $\nu$. Where the closure overshoots at small $\nu$, the running total is capped at unity.
\item[Monte Carlo:] \texttt{UCMHExcursionSetMassFunction} draws walks $\{\delta_{R_i}\}$ from a Gaussian with covariance $C_{ij}$ on a grid of radii and assigns each to the largest $R_i$ at which $\delta_{R_i}\geq\delta_{\chi, \rm min}(R_i)$. A Markovian variant with independent increments in $\sigma_0^2$ is also available; it is meaningful only at collapse time, where $\sigma_0^2(R)$ is monotonic. The first-crossing result agrees with the Monte Carlo closely at collapse time as well as at horizon entry, see the main text.
\end{description}

\subsection*{Mass assignment and total abundance}
A region identified on scale $R$ is assigned the dark matter mass it encloses,
\begin{equation}
M_{\rm seed}(R)=\frac{4\pi}{3}\,\bar\rho_\chi R^3,\qquad \bar\rho_\chi=\Omega_{\rm CDM}\,\rho_c,
\end{equation}
with $\Omega_{\rm CDM}=0.264$ and $\rho_c=2.775\times10^{11}h^2\,M_\odot\,{\rm Mpc}^{-3}$, $h=0.674$ (not the horizon mass $M_H$). If an accretion end redshift $z_{\rm stop}$ is given, the mass grows linearly in the scale factor after collapse,
\begin{equation}
M_{\rm UCMH}=f_{\rm acc}\,\max\!\left[1,\frac{1+z_c}{1+z_{\rm stop}}\right]M_{\rm seed},
\end{equation}
a factor of 18 for $z_c=200$ and $z_{\rm stop}=10$, in both evaluations; by default there is no growth. The peak statistics convert number densities into fractions with $M_{\rm seed}$, so in every statistic accretion relabels the mass axis but leaves $\mathrm{d}f$ unchanged. The code does not enforce the dark matter budget: with accretion, the accreted mass exceeds the available DM once $f\gtrsim(1+z_{\rm stop})/(1+z_c)$. \texttt{UCMHMassFunction.evaluate} returns $M_{\rm UCMH}(R)$ and $\mathrm{d}f/\mathrm{d}\ln M$ on $R=1/k$, and \texttt{f\_ucmh\_total} returns $f_{\rm UCMH}=\int\mathrm{d}\ln M\,\mathrm{d}f/\mathrm{d}\ln M$.

\subsection*{First collapse}
\texttt{FirstCollapse} computes the first-collapse population of Sec.~\ref{subsec:first_collapse} for a \texttt{UCMHVariance} in collapse mode, whose $z_c$ is the latest collapse redshift $z_c^{\rm min}$. Every element is counted once, if its first collapse is at $z_{\rm f}\geq z_c^{\rm min}$, and evaluated at $z_{\rm f}^+$, Eq.~\eqref{eq:zfplus} (\texttt{dynamical\_factor=1.17}), with the mass of its halo then. With \texttt{method='excursion\_set'} it uses the Monte Carlo walks of \texttt{UCMHExcursionSetMassFunction}, with first collapse at the maximum of each whole walk and its halo on the radii down to where $\sigma_{0}^{2}$ has saturated (a halo that forms only below them is assigned to the smallest). With \texttt{method='first\_crossing'} it takes the rate of first collapses from the first-crossing fraction at every $z$, by rescaling the variance with Eq.~\eqref{eq:amplitude_identity}, and the first-halo mass from the conditioned mean trajectory of App.~\ref{app:first_collapse}. \texttt{evaluate} returns the fraction of DM in cells of redshift and mass, on a grid from $z_{\rm eq}$ to $z_c^{\rm min}$ in steps of $0.02$ in $\ln(1+z)$ and on the seed masses of the $R$ grid; the cells sum to $f_{\rm UCMH}$ at $z_c^{\rm min}$. Passing \texttt{amplitudes} returns the population for several amplitudes of the same spectral shape from one set of walks or covariances.

\subsection*{PBHs}
The module \texttt{ucmhcalc.pbhstat\_bridge} calls \texttt{pbhstat} for the same $\mathcal{P}_\mathcal{R}$, with \texttt{pbhstat}'s own constants: the same $M_{\rm eq}=2.8\times10^{17}\,M_\odot$ (the horizon mass at equality) but $k_{\rm eq} = 0.0102 \rm Mpc^{-1}$ and $\Omega_{\rm CDM} = 0.26$. Its \texttt{pbh\_mass\_function} returns $f_{\rm PBH}(M)=\Omega_{\rm CDM}^{-1}\,\mathrm{d}\Omega_{\rm PBH}/\mathrm{d}\ln M$ and its integral $f_{\rm PBH}$. It defaults to \texttt{pbhstat}'s non-linear statistics of the compaction function with a top-hat window; for Press-Schechter and peaks it uses \texttt{pbhstat}'s recommended critical-collapse parameters, $(K,g_c)=(4,0.77)$ for the top hat and $(10,0.28)$ for the Gaussian, with $\gamma=0.36$. \texttt{amplitude\_for\_fpbh} finds the rescaling of a fixed spectral shape at which $f_{\rm PBH}$ reaches a target value.

It should be noted that the \texttt{pbhstat} call takes of order a minute per spectrum, against seconds for all UCMH calculations. We recommend that this is used only for spectra close to the PBH-formation threshold, since $f_{\rm PBH}$ grows exponentially with the amplitude of $\mathcal{P}_\mathcal{R}$. At the much smaller amplitudes probed by UCMHs, PBHs are negligible: the particle-DM factor $1-f_{\rm PBH}$ equals unity and the PBH step can be omitted.

\subsection*{Minimal use example}
\texttt{ucmhcalc} requires NumPy ($\geq2$) and SciPy; \texttt{pbhstat} is needed only for PBHs.

The following computes the UCMH mass function for a log-normal spectrum in both evaluations, the Monte Carlo check, and the PBH abundance for the same spectrum: {\small
\begin{verbatim}
import numpy as np
import ucmhcalc as u
from ucmhcalc import pbhstat_bridge as pb
 
k  = np.logspace(1, 9, 2000)                 # log-uniform grid [1/Mpc]
ps = u.PowerSpectrum(shape="lognormal", amplitude=1e-2,
                     k_star=1e5, sigma_ln=0.877)
 
# horizon entry: threshold delta_chi^min(k, z_c)
mv = u.UCMHVariance("realtophat", ps, statistics="first_crossing",
                    evaluation="horizon")
mf = u.UCMHMassFunction(mv, "first_crossing", z_stop=10,
                        delta_chi_min=u.build_delta_chi_min(z_c=200))
M, dFdlnM = mf.evaluate(k)                   # M_UCMH(R), dF/dlnM on R = 1/k
f_ucmh = mf.f_ucmh_total(dFdlnM, M)
 
# collapse time: every mode evolved to z_c, threshold delta_c
mv_c = u.UCMHVariance("realtophat", ps, statistics="first_crossing",
                      evaluation="collapse", z_c=200)
mf_c = u.UCMHMassFunction(mv_c, "first_crossing", z_stop=10)
M_c, dFdlnM_c = mf_c.evaluate(k)
 
# Monte Carlo excursion set for the same field
es = u.UCMHExcursionSetMassFunction(mv_c, z_stop=10)
M_es, dFdlnM_es, info = es.evaluate(k, n_traj=20000)
f_es = info["frac_ucmh"]

# first collapse: each element evaluated one dynamical time after it first collapses
from ucmhcalc.bounds import get_bound
fc = u.FirstCollapse(mv_c, method="first_crossing")    # or "excursion_set"
z, M_fc, f_fc = fc.evaluate(k)                         # DM fraction in cells (z_i, M_j)
I = fc.bound_integral(z, M_fc, f_fc, get_bound("Icarus"))   # excluded if I > 1
 
# PBHs for the same spectrum, through pbhstat
M_pbh, fM_pbh, f_pbh = pb.pbh_mass_function(ps, k)
\end{verbatim}
} \noindent The other statistics are selected by the same string in both constructors; \texttt{peaks} and \texttt{peaks\_upcrossing} accept \texttt{peaks\_window="gaussian"} for mixed windows. Each UCMH evaluation above takes about a second, the first-collapse population a few seconds; the non-linear PBH statistics take a few minutes.

\subsection*{UCMH constraints and \texttt{EDOBounds} integration}

UCMHs can affect a variety of astrophysical and cosmological observables, allowing their abundance to be constrained by existing data. Given the predicted mass distribution and radii of the collapsed objects, these bounds can in turn be translated into constraints on features in the primordial power spectrum. \texttt{ucmhcalc} includes the routines required to compare a population of UCMHs collapsed by a redshift $z_c$ against existing observational bounds as provided by \texttt{EDOBounds}~\cite{Sevi2024EDObounds,Croon:2024jhd}. This is done through the three functions \texttt{get\_bound}, \texttt{get\_hit\_curve}, and \texttt{bound\_check}, defined in the \texttt{bounds.py} file. We describe their role in what follows.

First, \texttt{get\_bound} takes as inputs the assumed density-profile shape of the object, with ``UCMH32'' as the default choice corresponding to $\alpha=3/2$ in Eq.~\eqref{eq:rho alpha}, the name of the bound to import from \texttt{EDOBounds}, and optionally the local path to the repository. If no path is provided, \texttt{ucmhcalc} downloads the corresponding bound directly from the online repository. Keeping a local copy is nevertheless useful when repeatedly scanning large regions of parameter space. The output is the constraint surface expressed as a set of points $\{R_{90},M,f_{\rm UCMH}\}$.

\begin{figure}[t]
    \centering
    \includegraphics[width=1\linewidth]{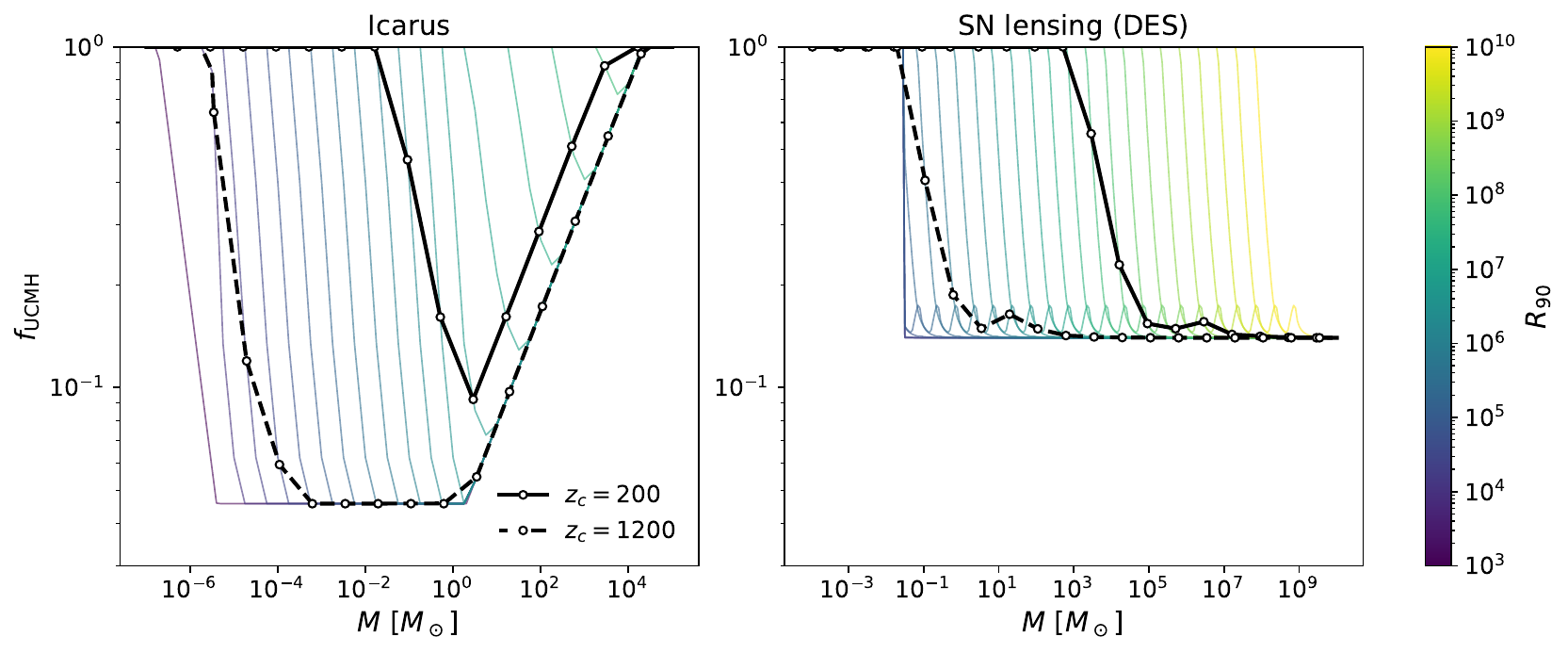}
    \caption{Constraints on extended DM objects from Icarus lensing, left, and DES supernova lensing, right. The coloured curves show the corresponding \texttt{EDOBounds} limits for fixed object radii $R_{90}$, while the black curves show the intersections with the UCMH mass-radius relation for collapse redshifts $z_c^{\rm min}=200$ and $z_c^{\rm min}=1200$. These intersections define the one-dimensional UCMH constraints $f_{\rm UCMH}^{\max}(M)$ returned by \texttt{get\_hit\_curve}.}
    \label{fig:hitcurve}
\end{figure}

Once a bound has been loaded, it can be passed to \texttt{get\_hit\_curve} together with a collapse redshift $z_c^{\rm min}$. This function selects the points satisfying the UCMH mass-radius relation
\begin{equation}
    R_{90}(M,z_c)\simeq17.9(1+z_c)^{-1}\left(\frac{M}{M_\odot}\right)^{1/3}\,{\rm pc}.
\end{equation}
This restricts the generic two-dimensional $(M,R_{90})$ parameter space of extended DM objects to the one-dimensional trajectory appropriate for UCMHs formed by self-collapse, as inferred from simulations~\cite{Ricotti:2007au}. The resulting constraint is therefore a curve $\{M,f_{\rm UCMH}^{\max}(M)\}$, where the radius associated with each mass is fixed by the assumed collapse redshift. This routine is illustrated in Figure~\ref{fig:hitcurve} for Icarus~\cite{Croon:2025yfj} and DES supernova-lensing bounds, for two representative collapse redshifts. This is the monochromatic UCMH bound that can subsequently be compared with the predicted mass distribution.

Since the UCMH population need not be monochromatic, these bounds must be extended to a continuous mass distribution following Ref.~\cite{Carr:2017jsz}, as reviewed in Section~\ref{sec:constraints}. Given a differential UCMH abundance by $\psi(M)$ and the $i$th monochromatic constraint returned by \texttt{get\_hit\_curve} by $f_{\max}^{(i)}(M)$, one evaluates
\begin{equation}
    {\cal I}_i = \int d\ln M\,\frac{\psi(M)}{f_{\max}^{(i)}(M)}.
\end{equation}
The mass distribution is excluded by the $i$th observable whenever ${\cal I}_i>1$. This calculation is implemented in \texttt{bound\_check}. Its inputs are the masses and differential dark matter fractions defining the predicted UCMH distribution, followed by the masses and upper limits defining the observational bound. The function returns ${\cal I}_i$, the total UCMH fraction $f_{\rm tot}$ obtained by integrating the mass distribution, and a Boolean indicating whether the distribution satisfies the bound. Together, these three routines provide a direct interface between the UCMH populations predicted by \texttt{ucmhcalc} and the observational constraints collected in \texttt{EDOBounds},  completing the connection between a primordial power spectrum and its observable consequences.

For the first-collapse population, \texttt{FirstCollapse.bound\_integral} evaluates Eq.~\eqref{eq:I_star}: it computes the hit curve with \texttt{get\_hit\_curve} at every redshift of the grid, and compares each element with the bound at the redshift $z_{\rm f}^+$ of its first halo. Masses outside the hit curve, and redshifts without one, contribute nothing, as in \texttt{bound\_check}. A function $f_{\max}(M,z)$ can be passed instead of the \texttt{EDOBounds} data.

\bibliographystyle{JHEP_improved}
\bibliography{bibliography}

\end{document}